\documentclass[11pt,a4paper]{article}

\usepackage[width=149mm,height=237mm,top=28mm,footskip=12mm]{geometry}
\usepackage{amsmath,amssymb,amsthm,graphicx,tikz,microtype}
\usetikzlibrary{decorations.pathreplacing}
\usepackage[colorlinks=true,linkcolor=blue!32!black,citecolor=green!30!black,urlcolor=blue!48!black,bookmarksnumbered=true]{hyperref}
\hypersetup{pdftitle={The Optimality of the Straight-Jacket Auction},pdfauthor={Joseph Basford and Daniele Condorelli}}
\newcommand{\R}{\mathbb{R}}
\newcommand{\dd}{\mathrm{d}}

\newcommand{\one}{\mathbf{1}}
\newcommand{\abs}[1]{\lvert #1\rvert}
\newcommand{\vol}[1]{\lvert #1\rvert}

\newcommand{\Perm}{\Pi}
\newcommand{\bx}{\bar x}
\newcommand{\Zl}{Z^{\flat}}
\newcommand{\Zu}{Z^{\sharp}}
\newcommand{\Tu}{\Theta^{\sharp}}
\newcommand{\vn}{\hat v}

\newcommand{\step}[1]{\smallskip\noindent\emph{#1}}
\allowdisplaybreaks[2]
\makeatletter
\renewcommand{\section}{\@startsection{section}{1}{0pt}
 {-2.6ex plus -.3ex minus -.2ex}{1.65ex plus .2ex}
 {\centering\normalfont\Large\bfseries}}
\makeatother
\newtheorem{theorem}{Theorem}
\newtheorem{lemma}{Lemma}
\newtheorem{proposition}{Proposition}
\newtheorem{corollary}{Corollary}
\theoremstyle{definition}
\newtheorem{definition}{Definition}
\newtheorem{example}{Example}

\DeclareMathSizes{10}{10}{8}{6}
\DeclareMathSizes{9}{9}{8}{6}
\newcommand{\src}[2]{\hyperlink{bib:#1}{#2}}
\newcommand{\entry}[1]{\par\addvspace{.5em}\noindent\hangindent=1.6em\hypertarget{bib:#1}{}}
\begin{document}

\begin{center}
\vspace*{9mm}
\begingroup
\renewcommand{\thefootnote}{\fnsymbol{footnote}}
{\LARGE\bfseries The Optimality of the Straight-Jacket Auction\footnote[2]{In September 2026
we reduced the conjecture to a single
geometric inequality (Theorem~\ref{thm:corner}). 
We completed the analytic proof in December. 
A Lean~4 formalisation is available at
\urlstyle{same}\url{https://github.com/dcond/SJA-lean}. \\[5pt] \textbf{AI disclosure.} The mathematical results were obtained
using large language models developed by OpenAI and Anthropic, including
GPT-6.3~Astra and Claude Fable~5.2. We also used these models to draft and
revise the manuscript. The authors have reviewed the manuscript in full,
verified the proofs and take full responsibility for the content.}\par}
\endgroup
\vspace{8mm}
\begin{minipage}[t]{.49\linewidth}\centering
{\large Joseph Basford}\\[3pt]
\small London School of Economics\\
j.j.basford@lse.ac.uk
\end{minipage}\hfill
\begin{minipage}[t]{.49\linewidth}\centering
{\large Daniele Condorelli}\\[3pt]
\small University of Warwick\\
d.condorelli@warwick.ac.uk
\end{minipage}
\par\vspace{7mm}
19 December 2026
\end{center}
\vspace{8mm}

\begin{abstract}
A monopolist sells several goods to a single buyer with additive preferences
and independent values uniformly distributed on the unit interval. We prove
the conjecture of Giannakopoulos and Koutsoupias (2018) that the
Straight-Jacket Auction maximises expected revenue for any finite number of
goods, even when the seller can offer lotteries. The buyer chooses which
goods to purchase and pays a posted price that depends only on how many she
takes. Effective marginal prices decrease strictly while positive and are
zero thereafter. We show that the optimal mechanism is unique almost
everywhere. Consequently, the seller incurs no first-order revenue loss
from retaining the original prices under small perturbations of the joint
density of values. Our~proof~is~entirely~analytic.
\end{abstract}

\begin{center}
\begin{minipage}{.83\linewidth}
\end{minipage}
\end{center}

\clearpage

\begingroup
\linespread{1.075}\selectfont
\section{Introduction}

A monopolist sells $m$ goods to a single buyer. The buyer's values for the
individual goods are private, independent and uniform on the unit interval, and
a bundle is worth the sum of the values of the goods in it. Manelli and Vincent
(2006) solved this problem for two and three goods. In both cases the optimal
mechanism offers a menu of posted prices that depend only on the number of goods
purchased. Giannakopoulos and Koutsoupias (2018), henceforth GK, proposed a
generalisation of these menus to any number of goods, the Straight-Jacket
Auction (SJA). The buyer chooses which goods to take and pays a recursively
computed posted price that depends only on how many she takes. GK proved that
the SJA maximises expected revenue for up to six goods and conjectured that it
does so for any number. We prove the conjecture and show that every
revenue-maximising mechanism coincides with the SJA almost everywhere.

What makes the problem hard is that a seller of bundles may gain from offering
lotteries. Suppose she sells two goods separately and as a package. A small
increase in the package price alone reduces, to first order, the rents of all
buyers who take the package by the same amount. Suppose the seller also adds a
cheaper offer that delivers the first good for sure and the second with
probability one half. Buyers who value the second good less may switch to the
lottery while those who value it more continue to pay the higher package price.
A small upward shift in the supports of both uniform distributions can make
lotteries of this kind optimal (Pavlov, 2011). In some two-good problems the
optimal mechanism requires a continuum of them (Daskalakis, Deckelbaum and
Tzamos, 2013).

Consider first a deterministic menu with a separate price for each bundle. Given
the vector $p$ of all prices, let $\Omega$ be the set of types who weakly prefer
buying a given bundle $J$ to every other option, including buying nothing. For
any subset $E$ of $\Omega$, write $|E|$ for its volume. Under uniform values,
this is the probability that the buyer's type lies in $E$. For each good $i$ in
$J$, project $E$ onto the corresponding upper face of the unit cube by raising
each buyer's value for good $i$ to one and leaving all other values unchanged.
Write $P(E)$ for the sum of the areas of these projections.

Manelli and Vincent (2006, Theorem~1) derive the first-order condition for
maximising revenue with respect to the price of $J$, holding all other prices
fixed. Indexing both $\Omega$ and $P$ by $J$, we can write it as
\[
    (m+1)|\Omega_J(p)| = P_J(\Omega_J(p)).
\]

This condition must hold for every bundle sold with positive probability. When
prices depend only on bundle size, as we assume henceforth, symmetry leaves one
distinct first-order condition for each size sold.

Now suppose also that marginal prices are weakly decreasing and lie in $[0,1)$.
GK's argument establishes that the menu is optimal even among randomised
mechanisms if, for every bundle $J$ sold with positive probability, the
first-order condition holds and
\[
    (m+1)|E| \leq P_J(E)
    \qquad\mbox{for every compact }E \subseteq \Omega_J(p).
\]

The distinction between the two conditions reflects the difficulty posed by
lotteries. A change in the price of a bundle affects all buyers purchasing it
equally, to first order. A lottery can discriminate among them. The first-order
condition concerns the purchase region as a whole, whereas GK's inequality must
hold for every compact subset.

In Section~\ref{sec:iso-prices} we use our main geometric result
(Theorem~\ref{iso}) and the argument of Lemma~\ref{lem:sja-trade-balance}
to derive sufficient conditions on prices for GK's projection inequalities to hold. Its
simplest implication is that, whenever every bundle size sells with positive
probability, the first-order conditions alone suffice for optimality among all
mechanisms. More generally, if some quantities do not sell, it suffices to
supplement the first-order conditions for those that do with one additional
restriction on prices. For each quantity $r$ that does not sell, suppose the
seller withdraws $m-r$ goods without changing the prices of the remaining
bundles. The probability of buying at least one good must then be \emph{at
least} $r/(m+1)$.

Remarkably, the first-order conditions for quantities sold are jointly
equivalent to imposing the same restriction with equality for each of those
quantities. Thus, GK propose to impose equality for every quantity, including
those that ultimately do not sell. The resulting system of equations is
recursive. The first equation involves only the price of a single good, the
second the prices of a single good and a pair, and so on. Because the resulting
prices need not increase with bundle size (with five goods, for instance, the
price of four exceeds the price of five), GK cap each price at that of the grand
bundle. In the full market, this leaves purchases and payments unchanged almost
surely, since the buyer can always take all the goods. This is the
Straight-Jacket Auction in the normalised form used by GK.

As GK (2018, p.~135) observe, it is not clear that the SJA is well defined for
every number of goods. To see the difficulty, suppose that the prices of bundles
of up to $r-1$ goods have been determined. Making an additional good available
creates new bundles at prices already fixed. These alone might induce trade with
probability exceeding $r/(m+1)$, in which case no price for the bundle of all
$r$ goods could satisfy the next equation.

We prove that the system admits a unique solution for every $m$ and that the
normalised marginal prices are strictly decreasing while positive and zero
thereafter (Theorem~1). It remains to check that normalisation preserves the
required restrictions on trade probabilities. If a quantity $r<m$ sells in the
full market, its price must be strictly below that of the grand bundle. Since
normalised prices are nondecreasing, the same is true of every smaller quantity.
Hence none of the prices relevant to the market with $r$ goods has been changed.
For quantities that do not sell, normalisation can only increase the probability
of trade, which is precisely what our geometric result allows. The SJA is
therefore optimal.

Uniqueness also matters when the seller has misspecified the distribution
of values. Fix $m$ and suppose the joint density on the unit cube differs
from one by at most $\varepsilon$. The most the seller can gain by
replacing the SJA at its original prices with an optimal mechanism is
$o(\varepsilon)$, even if values are correlated or have different marginal
distributions (Corollary~\ref{cor:uniqueness-robustness}).

Thus, to assess the first-order effect of a change in demand on optimal
revenue, it suffices to know how the probability of selling each quantity
changes at the original prices. For instance, suppose that some goods become
more popular at the expense of others, leaving the distribution of quantities
purchased unchanged. Optimal revenue is then unchanged to first order, even
though the seller is free to discriminate among goods.

\subsection{Ideas of the proof}

Under uniform values, expected revenue equals the sum of average rents
on the $m$ upper faces of the cube less $(m+1)$ times average rent in
the cube. Following \src{ddt13}{Daskalakis, Deckelbaum and Tzamos
(2013}, \src{ddt17}{2017)}, we match the $m$ units of weight on the
faces to $m$ of the $m+1$ units in the cube and add up the corresponding
incentive constraints. The unmatched unit contributes at most zero by
individual rationality. Every such matching gives an upper bound on revenue,
even allowing for lotteries. We seek a matching for which
the SJA attains this bound.

Take a buyer who purchases a bundle and raise her value
for one of its goods to one. She continues to purchase the
same bundle at the same price. Her rent therefore rises by
the full increase in her value, the most that incentive
compatibility permits. GK show that it suffices to find
a matching using only such comparisons.

Fix the values of the omitted goods and measure each
purchased value by its shortfall from one, in units of
$1/(m+1)$. Each buyer's potential partners are now her
projections onto the coordinate faces of the purchase
region. The rescaling absorbs the factor $m+1$ in the
first-order conditions, so we seek a perfect matching
between the volume of the region and the areas of its
coordinate projections.

Extending GK's argument beyond six goods requires solving two
existence problems.

First, we establish existence and uniqueness of the SJA prices by a homotopy
argument (Theorem~\ref{prices}). Starting from a solution
in one lower dimension, we introduce an additional
coordinate and gradually increase the weight on its
projection from zero to one, adjusting prices to preserve
balance. We derive bounds on the rates of adjustment that
allow us to continue the solution while preserving the
ordering of marginal prices.

Second, we prove that a perfect matching exists. The first-order
conditions ensure that buyers have enough partners in aggregate.
By a continuous version of Hall's marriage theorem
(Theorem~\ref{thm:sja-hall}), it remains to show that every group of
buyers has enough partners of its own.
Equivalently, every compact subset of the purchase region
must have volume at most the sum of the areas of its
coordinate projections.

We prove this isoperimetric inequality by distributing
one unit of weight along each coordinate line meeting
the region (Theorem~\ref{iso}). The weight a set receives
is bounded by the sum of the areas of its projections. Since the average density
is one, it suffices to keep the maximum arbitrarily close to one.
We construct a convex density, allowing us to control its maximum at
the vertices.

At a vertex where $k$ purchased goods have value one, fix the other
values. The resulting face is the purchase region of the grand bundle
when only those $k$ goods are available at the same prices. By
Lemma~\ref{lem:sja-trade-balance}, the trade restriction in this
smaller market says precisely that the total weight supplied by lines
within the face cannot exceed its volume. This holds even if quantity
$k$ never sells in the full market.

Optimality now follows from GK's argument. Every matched
comparison binds under the SJA and every unmatched buyer
earns zero rent. The SJA therefore attains the revenue
bound.

\subsection{Related literature}

Beyond those already mentioned, several papers study the selling of bundles.
McAfee, McMillan and Whinston (1989) and Chen and Riordan (2013) give conditions
under which mixed bundling improves on separate sales. Hart and Nisan (2017)
derive revenue guarantees for separate sales and pure bundling. With independent
values, the better of the two guarantees a constant fraction of optimal revenue
(Babaioff, Immorlica, Lucier and Weinberg, 2020). Armstrong (1999) and Bakos and
Brynjolfsson (1999) establish conditions for pure bundling to be asymptotically
optimal as the number of goods grows. Frick, Iijima and Ishii (2026) obtain a
similar result as the seller's information becomes more precise.

Haghpanah and Hartline (2021) and Ghili (2023) give conditions for pure bundling
to be optimal. Yang (2025) does so for nested bundling and Kwak (2026) for
separate sales. Deb and Roesler (2024) and Che and Zhong (2025) study robust
optimality under uncertainty about the buyer's information and the distribution
of values, respectively. Our robustness result concerns instead the revenue
gain from adapting the mechanism to small changes in a known distribution.
Giannakopoulos (2015) establishes the optimality of
pure bundling for any number of goods with i.i.d. exponential values.
Thirumulanathan, Sundaresan and Narahari (2019) solve the two-good problem for
uniform distributions on arbitrary rectangles in the positive quadrant.
Babaioff, Nisan and Rubinstein (2018) show that, among deterministic menus,
symmetry and submodularity are without loss for two goods with i.i.d. values.
With three goods, either restriction can reduce revenue.

We use the observation of Manelli and Vincent (2006, Lemma~2) that, under
submodular prices, a buyer need only compare a bundle with its subsets and
supersets. Their equation~(11) anticipates our construction. Under uniform
values, it splits the coefficient on a buyer's rent in the revenue formula among
the goods she purchases. GK identify the polytopes underlying the purchase
regions and reduce optimality to the projection inequalities above. Joswig,
Klimm and Spitz (2022) recognise these polytopes as generalised permutohedra and
point out a gap in GK's argument for submodularity of the prices.

We use Rochet's (1985, 1987) representation of incentive compatibility in terms
of the buyer's rent and the transport relaxation of Daskalakis, Deckelbaum and
Tzamos (2013). Their 2017 characterisation of optimal finite menus exploits both
convexity and monotonicity of the change in rent within each purchase region.
Our comparison on each such region uses only monotonicity in the values of
purchased goods. GK use Hall's theorem on a finite grid to match buyers in each
purchase region to their projections. We obtain a continuous matching directly
from Strassen's theorem (1965) in the form given by Leskel\"a (2010,
Theorem~2.5).

In independent and contemporaneous work, Thelen (2026a) and Fang (2026) report
computer-as\-sisted proofs of optimality for up to 50 and 82 goods, respectively.
Thelen (2026b) subsequently reports a computer-as\-sisted proof of GK's conjecture
for every number of goods. Our proof of optimality is entirely analytic,
substantially shorter and formally verified in Lean~4.

\endgroup

\section{The monopolist's problem}\label{sec:sja-primal}

A monopolist has one unit of each of $m$ goods and faces a single buyer.
Write $[m]=\{1,\ldots,m\}$. The buyer privately observes her type
$x=(x_1,\ldots,x_m)\in X=[0,1]^m$. Her values are independent and
uniform on $[0,1]$. Preferences are additive and quasilinear. If the
buyer receives the goods in $J\subseteq[m]$ and pays $t$, her utility is
$x(J)-t$, where $x(J)=\sum_{i\in J}x_i$. She can walk away and obtain zero.

\paragraph{Mechanisms}
By the revelation principle we may restrict attention to direct
mechanisms. Upon a report $z\in X$, the seller delivers good $i$ with
probability $\alpha_i(z)$ and charges an expected payment $\pi(z)$.
The expected utility of type $x$ from making this report is
\[
 x\cdot\alpha(z)-\pi(z)=\sum_{i=1}^m x_i\alpha_i(z)-\pi(z).
\]
Only the marginal delivery probabilities matter. Any vector in
$[0,1]^m$ is feasible, for instance by drawing deliveries independently.
Thus the measurable functions $\alpha:X\to[0,1]^m$ and
$\pi:X\to\mathbb R$ allow for arbitrary lotteries.

\paragraph{Revenue maximisation}
The seller maximises expected revenue subject to truthful reporting
and voluntary participation. Formally, she solves
\begin{equation*}\tag{P}\label{eq:sja-primal}
\begin{aligned}
 \sup_{\alpha,\pi}\quad &\int_X \pi(x)\,dx\\
 \text{subject to}\quad
 &x\cdot\alpha(x)-\pi(x)\ge x\cdot\alpha(z)-\pi(z)
       &&(x,z\in X),\\
 &x\cdot\alpha(x)-\pi(x)\ge0 &&(x\in X).
\end{aligned}
\end{equation*}
The first constraint is \emph{incentive compatibility}. Each type prefers
her own offer to any offer intended for another type. The second is
\emph{individual rationality}. Each type prefers her own offer to
walking away. Both preferences may be weak. Neither
constraint requires equal treatment of the goods or a deterministic
allocation.

\paragraph{Choosing the buyer's rent}
Let $u(x)=x\cdot\alpha(x)-\pi(x)$ be the buyer's \emph{rent} from
reporting truthfully. Incentive compatibility says
\begin{equation}\label{eq:sja-ic}
 u(x)\ge u(z)+(x-z)\cdot\alpha(z)\qquad(x,z\in X).
\end{equation}
The right side is what type $x$ would get from taking type $z$'s offer.
The next lemma characterises the rent functions the seller can
induce subject to incentive compatibility and participation.

\begin{lemma}[Rochet, 1987]\label{lem:sja-rochet}
A rent function $u$ is implementable in \eqref{eq:sja-primal} if and only
if it is nonnegative, convex and satisfies
\begin{equation}\label{eq:sja-slope}
 0\le u(x+h e_i)-u(x)\le h
\end{equation}
whenever $h\ge0$ and $x,x+h e_i\in X$, where $e_i$ is the $i$th unit
vector. Almost everywhere, $\alpha(x)=\nabla u(x)$ and
$\pi(x)=x\cdot\nabla u(x)-u(x)$.
\end{lemma}

Write $\mathcal U$ for the class of implementable rents. The value of \eqref{eq:sja-primal} is then
\[
 V_P=\sup_{u\in\mathcal U} R(u),\qquad
 R(u)=\int_X \big[x\cdot\nabla u(x)-u(x)\big]\,dx .
\]
A higher delivery probability raises the value the seller provides.
It also raises the rate at which the buyer's rent grows with her
value for that good. To bound what the seller can earn, we first
express both effects in terms of rents alone.

\section{Duality and the Straight-Jacket Auction}\label{dual}
\subsection{An upper bound on revenue}

How can we bound the revenue of a seller who can offer any lottery?
We first write revenue as a difference of rents. We can then bound
each rent difference using a single incentive constraint.

\begin{lemma}[Revenue identity (\src{mv6}{Manelli and Vincent (2006)})]\label{lem:sja-revenue}
Let $M=m+1$ and $F_i=\{x\in X:x_i=1\}$. Write $x_{-i}$ for the
values other than $x_i$. For every $u\in\mathcal U$,
\begin{equation}\label{eq:sja-revenue}
 R(u)=\sum_{i=1}^m\int_{F_i}u(x)\,dx_{-i}-M\int_X u(z)\,dz .
\end{equation}
\end{lemma}

Each good contributes one copy of average rent to the deduction.
The payment formula contributes the last.
Revenue gives positive weight to rents on the upper faces and negative
weight to rents throughout the cube. Let $\mu$ be the sum of the area
measures on the $m$ faces and let $\nu$ be $M$ times volume on $X$.
Then $R(u)=\int u\,d\mu-\int u\,d\nu$. The faces enter through
integration by parts even though a buyer drawn from the prior lies on
them with probability zero.

How much larger can rent be at $x$ than at $z$? Type $z$ can always
take $x$'s offer. Hence
\begin{equation}\label{eq:sja-cost}
 u(x)-u(z)\le(x-z)\cdot\alpha(x)\le
 c(x,z)\equiv\sum_{i=1}^m\max\{x_i-z_i,0\}.
\end{equation}
We would like to use each positive weight once in a comparison of
this kind, without counting any negative weight twice.

\begin{definition}[Matching]\label{def:sja-matching}\normalfont
A matching is a nonnegative measure $\gamma$ on $X\times X$ whose
marginals satisfy $\gamma_1=\mu$ and $\gamma_2\le\nu$. For a Borel
set $A$, $\gamma_1(A)=\gamma(A\times X)$ and
$\gamma_2(A)=\gamma(X\times A)$ give its weight on each side of the
comparisons. Weight may be split among several partners.
\end{definition}

Any face type may be paired with any type in the cube. Since
$\mu(X)=m$ and $\nu(X)=m+1$, one unit of volume weight must remain
unused. The dual problem minimises the cost of these comparisons.
Formally,
\begin{equation*}\tag{D}\label{eq:sja-dual}
 V_D=\inf_{\gamma\ge0}\int_{X\times X}c(x,z)\,d\gamma(x,z)
 \quad\text{subject to}\quad\gamma_1=\mu,\quad\gamma_2\le\nu .
\end{equation*}

The following proposition adapts the weak duality and
complementary slackness arguments of Daskalakis, Deckelbaum
and Tzamos (2013, 2017) to our setting.

\begin{proposition}[Weak duality and complementary slackness]
\label{weak}
For every feasible rent function $u$ and matching $\gamma$,
\[
 R(u)\leq\int c\,d\gamma,
\]
with equality if and only if
\[
\begin{aligned}
 u(x)-u(z)&=c(x,z)
 &&\gamma\text{-almost everywhere},\\
 u(z)&=0
 &&(\nu-\gamma_2)\text{-almost everywhere}.
\end{aligned}
\]
In this case, $u$ solves (P) and $\gamma$ solves (D).
\end{proposition}

\begin{proof}
The difference between the cost of the matching and the
seller's revenue is
\[
 \int c\,d\gamma-R(u)
 =\int\!\big[c(x,z)-u(x)+u(z)\big]\,d\gamma
    +\int u\,d(\nu-\gamma_2).
\]
The first integrand is nonnegative by incentive compatibility
and the second by individual rationality. Equality holds
precisely when both vanish almost everywhere with respect
to their corresponding measures.
\end{proof}

To establish optimality of the SJA, it therefore suffices
to construct a matching in which every matched incentive
constraint binds and every unmatched buyer earns zero rent.

\paragraph{One good} We illustrate how the dual approach can help to solve the primal in the case when there is just one good, $m=1$. The top type has weight one and volume has density two. Guess the price $1/2$. Every $z\ge1/2$ satisfies $u^*(1)-u^*(z)=1-z$. These buyers supply exactly one unit of weight. Match them all to the top type. Everyone else has zero rent, and the resulting bound is $2\int_{1/2}^1(1-z)\,dz=1/4$, exactly the revenue of our guess.

\subsection{The Straight-Jacket Auction}\label{guess}

For several goods our candidate is the SJA of GK. The buyer may take any $j$ goods for $p_j$, with $p_0=0$. Write $\vert J\vert$ for the number of goods in a bundle $J$. We now formally define their SJA.

\begin{definition}[Straight-Jacket Auction, GK]\label{def:sja}
For $r=1,\ldots,m$, choose $p_r$ given the preceding prices so that
in the market with only the first $r$ goods,
\begin{equation}\label{eq:st-recursion}
 \Pr\!\left\{\max_{\emptyset\ne J\subseteq[r]}
       \big(x(J)-p_{|J|}\big)>0\right\}=\frac rM .
\end{equation}
The denominator $M=m+1$ is fixed throughout.
\end{definition}

The last restriction has an immediate interpretation in the dual.
Exactly $1/M$ of buyers purchase nothing, up to ties. Their volume
weight is one, precisely the excess $\nu(X)-\mu(X)$ that a matching
must leave unused. We will see that the earlier restrictions secure
the corresponding equality of weights separately for each bundle.

There is a distinction between the price the seller announces for
a quantity and the price the buyer effectively faces. If $p_j>p_m$,
the buyer can obtain all the goods for less. Replacing $p_j$ by
$p_m$ leaves her rent unchanged and can introduce ties only when all
omitted values are zero. We therefore use the effective prices
\[
 q_0=0,\qquad q_j=\min\{p_j,p_m\},\qquad \Delta_j=q_j-q_{j-1}.
\]
The candidate rent is
\[
 u^*(x)=\max_{J\subseteq[m]}\{x(J)-p_{|J|}\}
       =\max_{J\subseteq[m]}\{x(J)-q_{|J|}\}.
\]
Whenever the prices exist the menu implements this rent. Existence
requires proof. In the $r$-good market the buyer may purchase any
one of the smaller bundles. If these offers alone induced trade
with probability above $r/M$, no choice of $p_r$ could restore
\eqref{eq:st-recursion}.

\begin{theorem}[Existence and uniqueness of SJA prices]\label{prices}
For every finite number of goods the equations \eqref{eq:st-recursion}
have a unique solution. The effective menu exhibits quantity discounts,
\begin{equation}\label{eq:sja-discounts}
 1>\Delta_1\ge\cdots\ge\Delta_m\ge0 .
\end{equation}
The positive marginal prices decrease strictly. Once the price of the
grand bundle is reached, all further marginal prices are zero.
\end{theorem}

The proof is in Appendix~\ref{sec:auction}. The first equation gives
$p_1=1-1/M$. As long as prices rise, the remaining equations
determine successive marginal prices by a common rule. In units
of $1/M$, the discounts from one begin with $1$ and $1+\sqrt2$,
independently of $m$. We extend this sequence by gradually adding
one more coordinate. Eventually a discount may be so large that
the implied marginal price would be negative. The option to buy
the grand bundle then matters. The proof determines where the
effective prices become constant and adjusts the last positive
marginal price accordingly.

We now have a feasible candidate and know exactly which buyers we
would like to leave unmatched. Which comparisons can we use for the
buyers who trade?

\section{The geometry of purchase regions}\label{geom}

In this section, we recall GK's elegant geometric representation of the SJA. For this, we use only the fact that the seller posts a price
$q_j$ for each quantity, with $q_0=0$ and marginal prices satisfying
\eqref{eq:sja-discounts}. We write $u^*$ for the rent under this menu.
We return to the trade probabilities of the SJA in Section~\ref{verify}.

\subsection{Binding incentive constraints}

Let $\Omega_J=\{z\in X:z(J)-q_{|J|}=u^*(z)\}$ be the purchase region
of $J$. It includes buyers who are indifferent between $J$ and
another offer. For $i\in[m]$, let $T_i z$ be the type obtained by
replacing $z_i$ by one.

\begin{lemma}[Binding comparisons]\label{lem:sja-tight}
If $z\in\Omega_J$ and $i\in J$, then $T_i z\in\Omega_J$ and
\[
 u^*(T_i z)-u^*(z)=1-z_i=c(T_i z,z).
\]
\end{lemma}
\begin{proof}
Raising the value of good $i$ to one raises the utility from every
bundle containing it by $1-z_i$. The utility from every other offer
is unchanged. Thus $J$ remains optimal and the rent rises by $1-z_i$.
\end{proof}

These comparisons are particularly convenient. Each attains the
bound \eqref{eq:sja-cost}, and the two buyers purchase the same
bundle. It will therefore suffice to match the buyers of each
nonempty bundle to buyers on its own upper faces, leaving
the buyers in $\Omega_{\emptyset}$ unmatched. Other pairs may also
attain the bound. We need only find one matching that does so.

\subsection{Purchase regions and optimal pricing}

Suppose a buyer is considering buying goods one and two.
Provided she does not wish to add good three, does her decision
depend on her value for that good? Under quantity discounts
the answer is no.

To see why, suppose the buyer would neither drop any of the goods she purchases nor add the third good. Could she benefit from exchanging one of her goods for the third? Dropping a good cannot make her better off. Moreover, after dropping it, the third good becomes weakly more expensive to add. So the exchange cannot make her better off either. The same argument applies to any number of goods.

\begin{lemma}[Substitution, GK]\label{lem:sja-product}
Under \eqref{eq:sja-discounts}, a buyer chooses bundle $J$ of
size $j$, possibly in a tie, if and only if
\begin{align}
 z(I)&\ge q_j-q_{j-|I|}
 &&(I\subseteq J),\label{eq:sja-drop}\\
 z(H)&\le q_{j+|H|}-q_j
 &&(H\subseteq [m]\setminus J).\label{eq:sja-add}
\end{align}
\end{lemma}

\begin{proof}
The first condition says that dropping any set of goods costs
the buyer at least as much in value as she saves in payment.
The second says that adding any set of goods costs at least
as much as it is worth. Both are necessary.

For sufficiency, any alternative to $J$ can be obtained by
first dropping some goods $I$ and then adding some goods $H$.
The first step cannot benefit the buyer by \eqref{eq:sja-drop}.
Since marginal prices are nonincreasing,
\[
 q_{j-|I|+|H|}-q_{j-|I|}
 \ge q_{j+|H|}-q_j .
\]
The second step therefore cannot benefit her either, by
\eqref{eq:sja-add}.
\end{proof}

\paragraph{The geometry of a purchase}
The two conditions in Lemma~\ref{lem:sja-product} involve
disjoint sets of goods. The first restricts only the buyer's values for the goods she purchases. The second restricts only her values for the goods she leaves behind.

Let $B_J$ and $C_J$ be the sets of values satisfying
\eqref{eq:sja-drop} and \eqref{eq:sja-add}, respectively.
The purchase region therefore takes the simple product form
\[
 \Omega_J=B_J\times C_J.
\]
We call a nonempty bundle $J$ \emph{active} if it is purchased
with positive probability, and a size active if some bundle
of that size is active.

Recall that the comparisons in Lemma~\ref{lem:sja-tight}
raise the value of a purchased good to one, leaving all other
values unchanged. In particular, they leave the values of the
omitted goods unchanged. We can therefore solve the matching
problem once on $B_J$ and use the same matching for every
vector of omitted values in $C_J$.

For each purchased good $i\in J$, let
\[
 F_i^J=\{z_J\in B_J:z_i=1\}
\]
be the face of $B_J$ on which the buyer values good $i$ at
one. Each point in $B_J$ has one possible partner on each
of these faces, obtained by raising the corresponding value
to one. Our task is to match the volume of $B_J$, weighted
by $M$, to the area of these faces. A necessary condition is
that the two sides have equal total weight,
\begin{equation}\label{slice}
 M|B_J|=\sum_{i\in J}|F_i^J|.
\end{equation}
Here and below, $|\cdot|$ denotes volume in the relevant
dimension, with a point having mass one in dimension zero.

\paragraph{The economic meaning of balance}
There is a familiar economic interpretation of
\eqref{slice}. It is precisely the first-order condition for
the price of bundle $J$.

Suppose the seller raises the price of $J$ slightly, leaving
all other offers unchanged. To first order, the rent of every
buyer who purchases $J$ falls by the amount of the price
increase. The rents of all other buyers are unchanged.
The revenue identity \eqref{eq:sja-revenue} then gives the
following result.

\begin{lemma}[The price of a bundle]\label{lem:sja-price}
Let $R_J(\varepsilon)$ denote revenue when the seller changes
the price of $J\ne\emptyset$ alone by $\varepsilon$. Then
\begin{equation}\label{eq:sja-balance}
 R_J'(0)=M|\Omega_J|-\sum_{i\in J}|\Omega_J\cap F_i|.
\end{equation}
\end{lemma}

\begin{proof}
On $F_i$ every optimal bundle contains $i$, since adding it
costs at most $\Delta_1<1$. Ties therefore have zero area
on each upper face, as well as zero volume in the cube.
Away from ties, the derivative of the buyer's rent with
respect to the price of $J$ is $-1$ on $\Omega_J$ and zero
elsewhere. The difference quotients are bounded by one,
so the result follows by differentiating
\eqref{eq:sja-revenue} under the integral sign.
\end{proof}

For an active bundle, the product structure of the purchase
region gives
\[
 R_J'(0)=|C_J|\left(M|B_J|-\sum_{i\in J}|F_i^J|\right).
\]
Thus the seller has no first-order incentive to change the
price of $J$ precisely when there are enough partners in
aggregate to match its buyers.

The difficulty is that different buyers may compete for the
same partners. Even if the purchase region as a whole has
enough partners, some subset of its buyers may have too few.
We next develop a geometric way to address this possibility.
\subsection{A change of coordinates}

Fix an active bundle $J$. We seek a matching of $M\,dz_J$ on
$B_J$ to area measure on the disjoint union of the labelled faces
$F_i^J$, $i\in J$. A point $z_J$ may send weight only to its
projections on these faces, obtained by setting one $z_i$ to one.
We call this a \emph{coordinate matching}.

In \eqref{slice} the possible partners lie on different upper faces
and the two sides carry different densities. To see how to simplify
both features, consider what a matching would have to do along a
single coordinate line.

Let $w_i(z_J)$ be the fraction of weight at $z_J$ assigned to $T_i z$.
For fixed values of the other purchased goods on face $i$, let $b_i$
be the smallest value of good $i$ at which the buyer still takes
$J$. Raising this value preserves the purchase, so the possible
values form the interval $[b_i,1]$.

\begin{lemma}[Matching along coordinate lines]\label{lines}
A coordinate matching exists on $B_J$ if and only if
there are nonnegative measurable shares $w_i$ satisfying
\begin{equation}\label{share}
 \sum_{i\in J}w_i(z_J)=1,\qquad
 M\int_{b_i}^1 w_i(z_J)\,dz_i=1\quad(i\in J)
\end{equation}
almost everywhere in the body and on the respective faces.
\end{lemma}
\begin{proof}
The first equality assigns all the weight of each buyer. A point on
face $i$ can receive weight only from buyers on the line through it
in direction $i$. The second equality gives each such point the right
density. Formally the volume assigned in direction $i$ is dominated
by $M\,dz_J$ and hence has a density $w_i$ relative to it. Conversely,
assigning these shares gives both marginals by Fubini's theorem.
\end{proof}

\paragraph{Reflection.}
The natural reference point on each line is the buyer whose value
is one. Measure distance from that endpoint by $1-z_i$. All upper
faces now lie at zero in their respective coordinates. Moving to a
partner simply sets one shortfall to zero. Moreover, if a shortfall
vector belongs to the region, every smaller nonnegative vector does
too. A buyer who values the goods she buys more highly keeps buying
them.

\paragraph{Choice of units.}
Why multiply shortfalls by $M$? Try an arbitrary scale $s>0$ and
set $y_i=s(1-z_i)$. Writing $\widetilde w_i(y)=w_i(z_J)$, the second
equation in \eqref{share} becomes
\[
 \frac Ms\int_0^{s(1-b_i)}\widetilde w_i(y)\,dy_i=1.
\]
The unique scale that removes the coefficient is $s=M$. A length of
$1/M$ in values carries one unit of weight per unit of face area.
We have simply chosen that length as our unit.

Equivalently, for $j=|J|$, the volume and face measures underlying
the balance condition transform by the same factor.
\begin{equation}\label{units}
 M\,dz_J=M^{1-j}\,dy_J,\qquad
 dz_{J\setminus\{i\}}=M^{1-j}\,dy_{J\setminus\{i\}}.
\end{equation}
Cancelling it leaves ordinary volume and ordinary face area. With
two goods, for instance, a region of area $A$ has weight $3A$ and an
edge of length $L$ has weight $L$. Tripling lengths turns these into
area $9A$ and length $3L$. Their ratio is unchanged. The same pairs
still bind and the same fractions go to each face.

\subsection{How the prices determine the SIM body}

Measure values and marginal prices by their shortfalls from one,
\begin{equation}\label{short}
 y_i=M(1-z_i),\qquad a_k=M(1-\Delta_k),\qquad
 A_k=\sum_{\ell=1}^k a_\ell,\quad A_0=0 .
\end{equation}
Thus $0<a_1\le\cdots\le a_m\le M$ and $q_k=k-A_k/M$.
A larger $a_k$ means a lower marginal price for the $k$th good.

Suppose the buyer drops a set $I$ of $k$ goods from $J$. She gives
up value $k-y(I)/M$, where $y(I)=\sum_{i\in I}y_i$, and saves the
last $k$ marginal prices. The condition that she prefers to keep
these goods becomes
\[
 z(I)\ge q_j-q_{j-k}
 \quad\Longleftrightarrow\quad
 k-\frac{y(I)}M\ge k-\frac{A_j-A_{j-k}}M
 \quad\Longleftrightarrow\quad
 y(I)\le A_j-A_{j-k}.
\]
The right side is the sum of the $k$ largest entries of the list
$(a_1,\ldots,a_j)$. Relabel the purchased goods $1,\ldots,j$.

\begin{definition}[SIM body, GK]\label{def:sja-body}\normalfont
For $0<a_1\le\cdots\le a_j$, define
\begin{equation}\label{eq:sja-body}
 K_j=K(a_1,\ldots,a_j)=
 \{y\in\mathbb R_+^j:y(I)\le A_j-A_{j-|I|}\ \text{for all }I\subseteq[j]\}.
\end{equation}
\end{definition}
After relabelling the purchased goods, this is exactly their region in
shortfalls. The singleton constraints already give $y_i\le a_j\le M$.
\src{jks}{Joswig, Klimm and Spitz (2022)} identify these bodies as generalised
permutohedra.

\begin{lemma}[The permutohedron]\label{lem:sja-perm}
In $K_j$, buyers indifferent between $J$ and walking away form the face $y([j])=A_j$. It is the permutohedron $\Pi(a_1,\ldots,a_j)$,
the convex hull of the permutations of the list. The full body consists
of all nonnegative vectors below some point of $\Pi$ coordinatewise.
\end{lemma}
\begin{proof}
The rent from $J$ is $(A_j-y([j]))/M$. On the zero-rent face,
maximise any linear function by assigning the largest entries to
the largest coefficients in order. This attains each successive
partial-sum bound, hence the maximum by summation by parts. On the
full body the same argument sets entries with nonpositive coefficients
to zero. Equality of all linear maxima proves both claims.\end{proof}

There are two economically different boundaries here. The
permutohedron describes buyers just willing to participate. The
coordinate faces $y_i=0$ describe buyers valuing a purchased good
at one. It is to the latter that we match volume.

Choosing the marginal prices of the first $j$ goods determines the
list generating the body. The same list determines both the buyers
whose weight must be assigned and the partners available to them.
Which lists permit a matching that exhausts both sides?

\subsection{A continuous version of Hall's condition}

\src{hall}{Hall's marriage theorem (1935)} says that a finite
bipartite graph admits a matching of every left vertex to a distinct
right vertex exactly when each group on the left has at least as many
neighbours as members.

Our problem has the same structure. On one side are the buyers in
the purchase region. On the other are the buyers on its labelled
faces. The comparisons of Lemma~\ref{lem:sja-tight} give the edges.
Since weight may be divided among several partners, we compare the
weight of each group with the combined weight of its neighbours.

Fix a slice $K=K_j$ as above. In shortfalls the comparison $T_i$
sets $y_i$ to zero. All other coordinates stay fixed. Thus the possible
partners of a set $E\subseteq K$ on face $i$ are exactly its
\emph{shadow} $\operatorname{pr}_{-i}E$, obtained by deleting coordinate
$i$. This uses the fact that decreasing any coordinate preserves membership
in $K$. Each face is counted separately.

\begin{definition}[Deficiency, GK]\normalfont
For compact $E\subseteq K$, its projection sum and deficiency are
\[
 P(E)=\sum_{i=1}^j|\operatorname{pr}_{-i}E|,
 \qquad D(E)=|E|-P(E).
\]
A point has volume one in dimension zero. We call $K$ balanced if $D(K)=0$.
\end{definition}

A positive deficiency measures how much weight a group would have
left over even if it had all its possible partners to itself.
For an active bundle the link to prices is immediate.
Lemma~\ref{lem:sja-price} and \eqref{units} give
\begin{equation}\label{defprice}
 R_J'(0)=|C_J|\,M^{1-j}D(K_j).
\end{equation}
The first-order condition balances the entire body. Several buyers,
however, may compete for the same partners. Can we accommodate them
all?

\begin{theorem}[Hall's condition for the purchase region]\label{thm:sja-hall}
A matching that uses all volume of $K$ and all area of its labelled
faces, supported on pairs of points and their projections, exists
if and only if
\begin{equation}\label{eq:sja-hall}
 |K|=P(K)
 \qquad\mbox{\normalfont and}\qquad
 |E|\le P(E)\quad\mbox{\normalfont for every compact }E\subseteq K .
\end{equation}
\end{theorem}
\begin{proof}
The left side of the matching is $K$ with volume measure. The right
side is the disjoint union of the $j$ shadows of $K$, each with its
own area measure. The neighbourhood of $E$ is
\[
 N(E)=\bigcup_{i=1}^j\big(\{i\}\times\operatorname{pr}_{-i}E\big).
\]
Its mass is $P(E)$ because the labels make the union disjoint.
Every unit of $E$ must find a partner in $N(E)$, proving the inequality.
Using all of both sides requires equal total mass.

Conversely, divide both measures by this common mass. The
closed-relation form of \src{str}{Strassen's theorem} says that two probability
measures on compact metric spaces admit a joint distribution on the
allowed pairs if every compact set on the left has at most the
probability of its neighbourhood on the right (\src{les}{Leskel\"a, 2010, Theorem~2.5(ii)}). The allowed pairs form a finite union
of graphs of continuous projections, hence a closed relation.
The required inequalities are exactly \eqref{eq:sja-hall}.
Rescale the joint distribution to obtain the matching.\end{proof}

GK apply Hall's theorem to a finite grid. The closed-relation
formulation lets us work directly with the continuous purchase
regions. Before verifying the two conditions in \eqref{eq:sja-hall},
we show how a matching on each body gives an upper bound on revenue
in the original problem.

\subsection{An optimality criterion}\label{criterion}

\begin{theorem}[GK's optimality criterion]\label{thm:sja-opt}
Consider a menu with $q_0=0$ and marginal prices satisfying
\eqref{eq:sja-discounts}. Suppose that for every active size $j$,
\[
 D(K_j)=0\qquad\mbox{\normalfont and}\qquad
 D(E)\le0\quad\mbox{\normalfont for every compact }E\subseteq K_j .
\]
Then there is a feasible matching $\gamma^*$ in the original type
space for which
\[
 R(u^*)=V_P=V_D=\int_{X\times X}c(x,z)\,d\gamma^*(x,z).
\]
In particular, the menu is optimal even among randomised mechanisms.
\end{theorem}

\begin{proof}
Fix an active bundle $J$ of size $j$.
Theorem~\ref{thm:sja-hall} matches $K_j$ to its shadows. For a
pair $(y,(i,y_{-i}))$, undo the change of units to recover the
purchased values $z_J=\one-y/M$ and supply the same omitted values
to both buyers. The pair in the dual problem is $(T_i z,z)$, with
the face buyer listed first.

Multiply the matching by $M^{1-j}$ as in \eqref{units} and integrate
over the omitted values satisfying \eqref{eq:sja-add}.
Lemma~\ref{lem:sja-product} lets us use the same matching for each
such vector. Its first marginal is face area in $\Omega_J$ and its
second is $M$ times the volume of $\Omega_J$.

More explicitly, let $w_i^J$ be the shares on $B_J$ from
Lemma~\ref{lines}. For any bounded measurable test function $f$
on pairs of types define
\begin{equation}\label{lift}
 \int f\,d\gamma^*
 =M\sum_J\int_{\Omega_J}\sum_{i\in J}
 w_i^J(z_J)\,f(T_i z,z)\,dz ,
\end{equation}
where the outer sum is over active bundles. Each term records weight
on the original pair of types, with no rescaling of the cost in
\eqref{eq:sja-dual}.

Taking $f$ to depend only on $z$ gives $\gamma_2^*=\nu$ restricted
to buyers who trade, since the shares sum to one. Taking $f$ to
depend only on the face type gives $\gamma_1^*=\mu$ by the line
integrals in \eqref{share}. Indeed, almost every face buyer has a
unique preferred bundle and buys the good valued at one. This bundle
is active since a strict preference persists nearby.

The only unmatched volume is in $\Omega_{\emptyset}$, where $u^*=0$.
Lemma~\ref{lem:sja-tight} gives equality on each matched pair.
The two equality conditions in Proposition~\ref{weak} therefore hold.
\end{proof}

\begin{corollary}[Stochastic dominance]\label{cor:sja-fosd}
Under the hypotheses of Theorem~\ref{thm:sja-opt}, fix $J\ne\emptyset$
with $|\Omega_J|>0$. Draw one buyer uniformly from $\Omega_J$ and
another uniformly by area from its upper faces. The two draws can be coupled so that
the face buyer has weakly higher purchased values and identical
omitted values.
\end{corollary}
\begin{proof}
Normalise the matching for $J$ by its total mass and draw a pair
$(T_i z,z)$. Only the value of purchased good $i$ changes, and it
increases weakly.\end{proof}

Under any rival rent $u$, the change $\varphi=u-u^*$ satisfies
$\varphi(T_i z)\le\varphi(z)$ by \eqref{eq:sja-cost} and
Lemma~\ref{lem:sja-tight}. Thus the average rent gain on the faces
cannot exceed that in the region. Balance makes these averages enter
revenue with equal and opposite weights.

\subsection{Two goods}\label{two}

With two goods we can see both parts of the criterion directly.
Balance determines the prices and we can write down the matching.

\begin{proposition}[Two goods]\label{prop:sja-two}
For $m=2$ the menu $q_1=2/3$, $q_2=(4-\sqrt2)/3$ is optimal.
\end{proposition}
\begin{proof}
Here $M=3$. Seek prices at which the two single goods and the package sell.
For a single good the SIM body is $[0,a_1]$ and its only shadow is a
point. Balance gives $a_1=1$, hence $q_1=2/3$. Write $b=a_2$. A buyer
takes both goods precisely when
\[
 x_1\ge q_2-q_1,\qquad x_2\ge q_2-q_1,\qquad x_1+x_2\ge q_2 .
\]
In shortfalls these are $y_1\le b$, $y_2\le b$ and $y_1+y_2\le 1+b$.
The first two inequalities rule out switching to a single good. The
last rules out leaving the market.

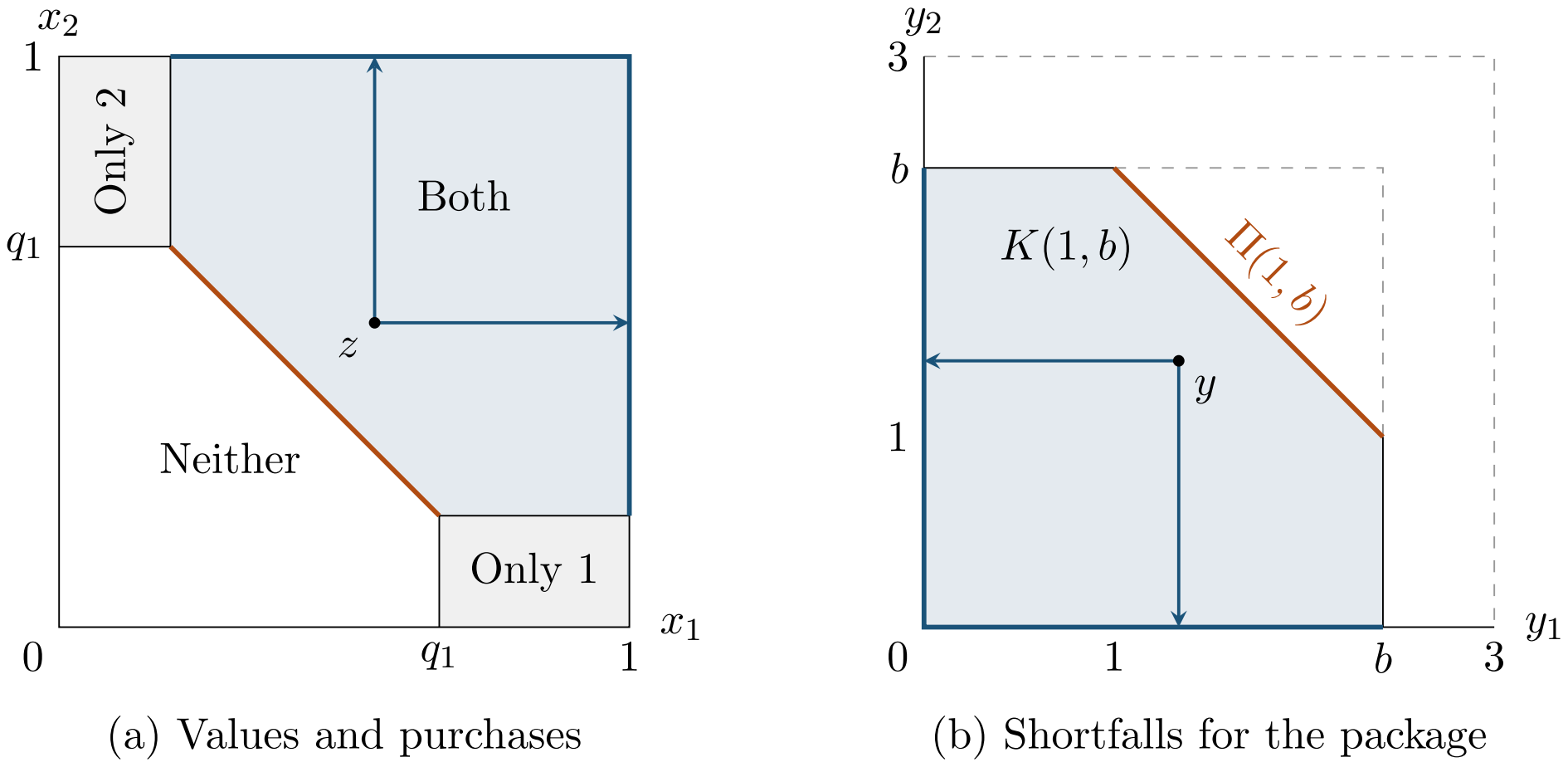
\begin{figure}[htbp]
\centering
\resizebox{.85\linewidth}{!}
{\begin{tikzpicture}[x=1.68cm,y=1.68cm,font=\normalsize,>=stealth]
 \definecolor{sjablue}{RGB}{26,83,121}
 \definecolor{sjaorange}{RGB}{177,76,18}
 \def\sjab{2.414214}
 \def\sjal{0.585786}
 \begin{scope}
  \fill[black!6] (0,0) rectangle (3,3);
  \fill[sjablue!12] (\sjal,3)--(\sjal,2)--(2,\sjal)--(3,\sjal)--(3,3)--cycle;
  \fill[white] (0,0)--(2,0)--(2,\sjal)--(\sjal,2)--(0,2)--cycle;
  \draw[thin] (0,0) rectangle (3,3);
  \draw (0,2)--(\sjal,2)--(\sjal,3) (2,0)--(2,\sjal)--(3,\sjal);
  \draw[sjaorange,very thick] (\sjal,2)--(2,\sjal);
  \draw[sjablue,very thick] (\sjal,3)--(3,3)--(3,\sjal);
  \node at (.90,.89) {Neither};
  \node at (2.13,2.27) {Both};
  \node at (2.50,.29) {Only 1};
  \node[rotate=90] at (.29,2.50) {Only 2};
  \node[below left] at (0,0) {$0$};
  \node[below] at (2,0) {$q_1$};
  \node[left] at (0,2) {$q_1$};
  \node[below] at (3,0) {$1$};
  \node[left] at (0,3) {$1$};
  \node[right] at (3.08,0) {$x_1$};
  \node[above] at (0,3.03) {$x_2$};
  \node at (1.5,-.58) {(a) Values and purchases};
  \draw[->,sjablue,thick] (1.66,1.6)--(3,1.6);
  \draw[->,sjablue,thick] (1.66,1.6)--(1.66,3);
  \fill (1.66,1.6) circle (1.45pt) node[below left] {$z$};
 \end{scope}
 \begin{scope}[shift={(4.55,0)}]
  \draw[black!40,dashed] (0,3)--(3,3)--(3,0);
  \fill[sjablue!12] (0,0)--(\sjab,0)--(\sjab,1)--(1,\sjab)--(0,\sjab)--cycle;
  \draw (0,3)--(0,0)--(3,0) (0,\sjab)--(1,\sjab) (\sjab,0)--(\sjab,1);
  \draw[black!40,dashed] (1,\sjab)--(\sjab,\sjab)--(\sjab,1);
  \draw[sjaorange,very thick] (1,\sjab)--(\sjab,1)
       node[midway,above,sloped,sjaorange] {$\Pi(1,b)$};
  \draw[sjablue,very thick] (0,\sjab)--(0,0)--(\sjab,0);
  \node at (.75,1.99) {$K(1,b)$};
  \node[below left] at (0,0) {$0$};
  \node[below] at (1,0) {$1$};
  \node[left] at (0,1) {$1$};
  \node[below] at (\sjab,0) {$b$};
  \node[left] at (0,\sjab) {$b$};
  \node[below] at (3,0) {$3$};
  \node[left] at (0,3) {$3$};
  \node[right] at (3.08,0) {$y_1$};
  \node[above] at (0,3.03) {$y_2$};
  \node at (1.5,-.58) {(b) Shortfalls for the package};
  \draw[->,sjablue,thick] (1.34,1.4)--(0,1.4);
  \draw[->,sjablue,thick] (1.34,1.4)--(1.34,0);
  \fill (1.34,1.4) circle (1.45pt) node[below right] {$y$};
 \end{scope}
\end{tikzpicture}}

\caption{The same two comparisons in values and shortfalls. The diagonal marks indifference to buying nothing. The arrows end on the faces to which weight can be assigned.}\label{figure:two}
\end{figure}

The square of side $b$ loses a triangle of legs $b-1$. Each shadow
has length $b$. Balance therefore requires
\[
 b^2-\tfrac12(b-1)^2=2b
 \quad\Longrightarrow\quad b=1+\sqrt2,\qquad
 q_2=q_1+1-\frac b3=\frac{4-\sqrt2}{3}.
\]
The discount $2q_1-q_2=\sqrt2/3$ allows a buyer with a low value for
one good to take both if her value for the other is high enough.

\paragraph{An explicit matching.}
Write $y=(s,t)$. If $s,t$ are both below one or both above one, send
half the weight left and half down. If $s\le1<t$, send a fraction
$1-(b-t)/2$ left and the rest down. Reflect this rule across the diagonal
when $t\le1<s$. For a row $t>1$, the part to the right of $s=1$ has
length $b-t$. The total sent left is $1-(b-t)/2+(b-t)/2=1$.
For $t<1$, it is $1/2+\int_1^b(b-s)/2\,ds=1$, since
$(b-1)^2=2$. By symmetry every column sends one unit down, up to null
sets. Both edges receive uniform weight.
The single-good regions match to their unique faces.
By Theorem~\ref{thm:sja-hall}, these matchings imply the balance
and projection conditions of Theorem~\ref{thm:sja-opt}, which
gives optimality.
\end{proof}

Return to the lottery in the introduction. Along the vertical arrow
in Figure~\ref{figure:two}(a), the package raises rent by $1-z_2$. If a rival delivers
good 2 with probability one half throughout that segment, it raises
rent by only $(1-z_2)/2$. Thus any rent reduction at $z$ entails an
even larger reduction at the top.

The issue in higher dimensions is how to verify the criterion without
calculating these fractions separately for every bundle size.
We now show how the price equations and a single projection
inequality do this for all $m$.

\section{Optimality of the Straight-Jacket Auction}\label{verify}

The price equations in Definition~\ref{def:sja} concern the probability
of selling \emph{something}. Theorem~\ref{thm:sja-opt} concerns the
buyers who purchase \emph{each particular bundle}. We first link the
two by looking at smaller markets and then consider groups of buyers
within a purchase region.

\subsection{The probability of trade and balance}

Consider first the market with
all $m$ goods. The probability of trade is $m/M$, so the buyers who
purchase something have weight $m$ in the revenue formula. This is
exactly the combined weight of the $m$ upper faces. For the matching
in Section~\ref{criterion} we need the same equality separately for each bundle.

The remaining $m-1$ restrictions do this work. There is one complication.
The price at which the seller offers all $m$ goods may be lower than
the price she announced for some smaller bundle. When we remove goods
from the market, should we keep the announced prices or the prices
the buyer effectively faces in the full market?

\paragraph{The two price lists}
For $r=1,\ldots,m$, offer the first $r$ goods at the effective prices
$q_j=\min\{p_j,p_m\}$, $1\le j\le r$. Write
\[
 t_r=\Pr\!\left\{\max_{\emptyset\ne J\subseteq[r]}
                  \big(z(J)-q_{|J|}\big)>0\right\}.
\]
Throughout, $M=m+1$ is fixed. Since $q_j\le p_j$, Definition~\ref{def:sja}
gives $t_r\ge r/M$. For $r=m$ we have equality. A buyer can already
take all the goods for $p_m$, so reducing a higher price to $p_m$
leaves her rent unchanged.

For $r<m$, if $q_r<p_m$, Theorem~\ref{prices} gives $q_k\le q_r<p_m$ for
every $k\le r$. Thus $q_k=p_k$ for all these sizes and again
$t_r=r/M$. In particular, this equality holds for every active size
$r$. Indeed, if $r<m$ and $q_r=p_m$, a buyer taking $r$ goods can
obtain the rest for free. Almost every buyer strictly prefers to do so.

\begin{lemma}[Trade and balance]\label{lem:sja-trade-balance}
Let $p_1,\ldots,p_m$ be the SJA prices of Theorem~\ref{prices}.
For $1\le r\le m$, let $K_r=K(a_1,\ldots,a_r)$, with
$a_j=M(1-\Delta_j)$ computed from the effective SJA prices
$q_j=\min\{p_j,p_m\}$ in the full market. Then
\begin{equation}\label{eq:sja-trade-balance}
 D(K_r)=M^r\left(t_r-\frac rM\right),\qquad r=1,\ldots,m .
\end{equation}
Consequently $D(K_r)\ge0$ for every $r$, with equality for every
active size.
\end{lemma}

\begin{proof}
We proceed by induction on $r$. In the market with $r$ goods, let
$\Omega_J^r$ be the purchase region of $J$ at the prices $q_1,\ldots,q_r$
and let $F_i^r$ be the face on which $z_i=1$. Every buyer on this
face takes good $i$. Indeed, by Theorem~\ref{prices} the cost of adding it is at
most $q_1\le p_1=1-1/M<1$.

Summing over the nonempty purchase regions therefore gives
\begin{equation}\label{eq:sja-total-weight}
 Mt_r-r
 =\sum_{\emptyset\ne J\subseteq[r]}
       \left(M|\Omega_J^r|-\sum_{i\in J}|\Omega_J^r\cap F_i^r|\right).
\end{equation}
Ties have zero volume and zero area on each upper face. For $j=|J|$
let $C_J^r$ be the set of omitted values satisfying \eqref{eq:sja-add} in this
market. By Lemma~\ref{lem:sja-product} and \eqref{units}, the contribution of $J$ to the sum is
\[
 |C_J^r|\,M^{1-j}D(K_j).
\]
The body $K_j$ is the same in every market with at least $j$ goods.
The decision to drop goods from $J$ depends only on $q_1,\ldots,q_j$.
Changing the number of goods available to add affects only $C_J^r$.

For $r=1$ the only contribution is that of the grand bundle, so
\eqref{eq:sja-trade-balance} follows immediately. Now suppose the identity holds for all
smaller markets. If a proper bundle $J$ is bought with positive
probability in the $r$-good market, then $q_j<q_r\le p_m$. Otherwise
the buyer could take all $r$ goods for the same price. Hence
$t_j=j/M$ and by induction $D(K_j)=0$. If $J$ is bought with
probability zero, its contribution is also zero, since a strict
preference on a face persists in a neighbourhood.

Only the grand bundle remains in \eqref{eq:sja-total-weight}. There are no omitted goods,
so $|C_{[r]}^r|=1$ and $Mt_r-r=M^{1-r}D(K_r)$. This proves
\eqref{eq:sja-trade-balance}. The signs follow from the comparison of the two price lists
above.\end{proof}

By \eqref{defprice}, changing the price of an active bundle has
zero first-order effect on revenue. We have established the first
condition of Theorem~\ref{thm:sja-opt} and next turn to verifying the second. 

\subsection{An isoperimetric inequality for SIM bodies}\label{sec:iso-prices}

A group of buyers can have too few partners even when its entire
purchase region is balanced. Our next
result gives a finite set of sufficient conditions for an inequality
that must hold for every compact subset of a body.

\begin{theorem}[An isoperimetric inequality for SIM bodies]\label{iso}
Let $0<a_1\le\cdots\le a_j$ and put $K_k=K(a_1,\ldots,a_k)$
for $1\le k\le j$. Suppose that
\[
 D(K_k)\ge0\quad (1\le k<j),\qquad D(K_j)=0 .
\]
Then every compact $E\subseteq K_j$ satisfies
\[
 |E|\le\sum_{i=1}^j|\operatorname{pr}_{-i}E|.
\]
\end{theorem}

The inequality is sharp. Among all compact subsets of positive
volume, the entire body minimises the ratio of the sum of the
shadows to volume,
\[
 \inf_{\substack{E\subseteq K_j\ \mathrm{compact}\\ |E|>0}}
       \frac{P(E)}{|E|}=\frac{P(K_j)}{|K_j|}=1 .
\]
A quantity that disappears from demand has no buyers whose weight
we must match. But the list defining a larger purchase can have a
prefix of precisely that length. For this shorter list the theorem
requires only nonnegative deficiency, exactly what
Lemma~\ref{lem:sja-trade-balance} supplies.

To understand why Theorem 4 is true, imagine distributing one unit of weight along each coordinate line meeting
the body, for each direction separately. A line missing $E$ must
put its full unit outside $E$. If the combined density can be
kept below $1+\varepsilon$, it follows that
\[
 P(K_j)-P(E)\le(1+\varepsilon)\big(|K_j|-|E|\big).
\]
Balance and passage to the limit give the result. Appendix~\ref{sec:charges}
constructs such densities. Their convexity reduces the bound to a
test at the vertices, where the deficiencies of the shorter lists
enter the argument.

\paragraph{When do the first-order conditions suffice?}
Consider any menu satisfying \eqref{eq:sja-discounts}, with $q_0=0$.
Let $t_r$ be the probability of trade when only $r$ goods
are available and prices $q_1,\ldots,q_r$ are unchanged. The
first-order conditions for all active bundles hold if and only
if $t_r=r/M$ for every active size $r$. If, in addition,
$t_r\ge r/M$ for every inactive size, the menu is optimal among
all mechanisms.

To see this, a size $j<m$ is active precisely when $q_{j+1}>q_j$.
At equality almost every buyer taking $j$ goods would prefer to
add another for free. With a strict increase, values close to one
for the chosen goods and close to zero for the others make the
bundle strictly optimal. The grand bundle is always active.
Thus every proper bundle sold in a smaller market has a size
active in the full market, since $q_j<q_r$ implies
$q_j<q_{j+1}$ by \eqref{eq:sja-discounts}.

By \eqref{defprice}, the pricing conditions are exactly
$D(K_j)=0$ at active sizes. In the decomposition
\eqref{eq:sja-total-weight}, whenever all smaller active sizes
are balanced, only the grand bundle can contribute. Hence
\[
    Mt_r-r=M^{1-r}D(K_r).
\]
This proves the equivalence by induction on $r$. The same
identity gives $D(K_r)\ge0$ at the remaining sizes under the
additional inequalities. Theorems~\ref{iso} and~\ref{thm:sja-opt}
then give optimality.

\begin{corollary}[Matching under the SJA]\label{sjacouple}
For every active size $j$, the SJA admits a matching of the entire
volume of $K_j$ to the entire area of its labelled coordinate faces,
supported on pairs of points and their projections.
\end{corollary}
\begin{proof}
Lemma~\ref{lem:sja-trade-balance} gives $D(K_j)=0$ and $D(K_k)\ge0$
for every $k<j$. Theorem~\ref{iso} gives $D(E)\le0$ for every compact
$E\subseteq K_j$. These are the two conditions of
Theorem~\ref{thm:sja-hall}.
\end{proof}

\subsection{Global optimality}

We can now verify the SJA is optimal for any finite number of goods.

\begin{theorem}[Optimality of the SJA]\label{optimal}
For any finite number of goods with independent values uniform on
$[0,1]$, the Straight-Jacket Auction maximises expected revenue
among all truthful, individually rational mechanisms. There is
a matching $\gamma^*$ feasible in \eqref{eq:sja-dual} such that
\[
 R(u^*)=V_P=V_D=\int_{X\times X}c(x,z)\,d\gamma^*(x,z).
\]
\end{theorem}
\begin{proof}
Theorem~\ref{prices} gives the prices and quantity discounts.
Corollary~\ref{sjacouple} and Theorem~\ref{thm:sja-hall} give
the balance and projection conditions on every active body.
Theorem~\ref{thm:sja-opt} now gives the claim, with $\gamma^*$
as in \eqref{lift}.
\end{proof}

Theorem~\ref{optimal} establishes that the seller can maximise revenue using a
deterministic menu. In fact, every optimal mechanism must implement
the same outcome almost everywhere. This uniqueness property also
implies that the SJA is robust to small departures from the uniform
distribution. Even when such departures make a more complex mechanism
optimal, the seller incurs no first-order revenue loss from retaining
the original SJA prices.

\begin{corollary}[Uniqueness and local robustness]\label{cor:uniqueness-robustness}
The SJA has the following properties.
\begin{enumerate}
\item[(i)] \emph{Uniqueness.}
Every revenue-maximising mechanism induces the SJA rent at every type
and the SJA allocation and expected payment at almost every type.
In particular, any feasible mechanism that assigns a non-degenerate lottery
over bundles to a set of buyer types of positive measure earns strictly
less revenue than the SJA.

\item[(ii)] \emph{Local robustness.}
Let $f$ be a joint density on $X$ and write
\[
 R_f(u)=\int_X \bigl[x\cdot\nabla u(x)-u(x)\bigr]f(x)\,dx.
\]
For fixed $m$, as $\varepsilon=\|f-1\|_\infty\to0$, the allocation
and expected payment under any optimal mechanism converge in $L^1(X)$
to those of the SJA.\footnote{For convergence of allocations and payments
it suffices that $\|f-1\|_1\to0$, since
$|R_f(u)-R(u)|\le m\|f-1\|_1$ for every feasible rent with $u(0)=0$.}
Moreover,
\[
 \sup_{u\in\mathcal U} R_f(u)-R_f(u^*)=o(\varepsilon).
\]
The perturbation need not preserve independence or symmetry.
\end{enumerate}
\end{corollary}
\begin{proof}
\emph{(i)} Let $u$ be any optimal rent. By Proposition~\ref{weak}, both complementary
slackness conditions hold for $u$ and the matching $\gamma^*$ in~\eqref{lift}.
Thus $u$ vanishes almost everywhere on the unmatched region
$\Omega_\emptyset$. Since this region is convex with nonempty interior,
continuity gives $u=0$ throughout it.

Fix an active bundle $J$ of size $j$. By Lemmas~\ref{lem:sja-product}
and~\ref{lem:sja-perm}, from any $x\in\Omega_J$ we can lower only the
values of purchased goods to reach $y\in\Omega_J\cap\Omega_\emptyset$.
In shortfalls this amounts to increasing coordinates to reach the
permutohedron. Applying~\eqref{eq:sja-slope} gives
\[
 u(x)\le u(y)+x(J)-y(J)=x(J)-q_j=u^*(x).
\]
Thus $g=u^*-u$ is nonnegative on $\Omega_J$. It is concave there
because $u^*$ is affine on $\Omega_J$. By~\eqref{eq:sja-slope}, $g$ is
nondecreasing in each purchased value.

Under~\eqref{lift}, almost every $x\in\Omega_J$ is matched to at least
one $T_i x$, $i\in J$, for which the comparison binds under both rents. Hence
\[
 \min_{i\in J}g(T_i x)=g(x).
\]
Both sides are continuous and $\Omega_J$ is the closure of its interior,
so the equality holds throughout $\Omega_J$.

Choose $z\in(0,1)^m$ at which only $J$ and the outside option tie for
best. Set $z_i=q_j/j$ for $i\in J$ and give all omitted goods sufficiently
small positive values. Theorem~\ref{prices} gives $q_k/k>q_j/j$ for
$1\le k<j$, and activity gives $q_{j+1}>q_j$ if $j<m$.

For some $i\in J$ we have $g(T_i z)=g(z)=0$. By monotonicity, $g$
vanishes throughout $[z,T_i z]$. Every point of the open segment lies
in the interior of $\Omega_J$, since raising $z_i$ breaks the tie with
the outside option and preserves all strict comparisons. A nonnegative
concave function that vanishes at an interior point vanishes identically.
Thus $u=u^*$ on $\Omega_J$.

The active regions and $\Omega_\emptyset$ cover almost every type, so
continuity gives $u=u^*$ on $X$. The remaining claims follow from
Lemma~\ref{lem:sja-rochet}, since the SJA allocation is deterministic
almost everywhere.

\medskip
\noindent
\emph{(ii)} Write $\pi_u(x)=x\cdot\nabla u(x)-u(x)$.
Any optimal rent satisfies $u(0)=0$, since otherwise the seller
could increase all payments by $u(0)$. By Lemma~\ref{lem:sja-rochet},
the class of normalised feasible rents is uniformly bounded,
equicontinuous and closed, hence compact in the uniform norm.

Uniform convergence of convex rents implies almost-everywhere
convergence of their gradients. Allocations lie in $[0,1]^m$.
Incentive compatibility for type zero gives $\pi_u\geq0$, and individual
rationality gives $\pi_u\leq m$ almost everywhere. Dominated convergence
therefore gives convergence of both allocations and payments in $L^1(X)$.
It also gives continuity of $R_f$ for any fixed density $f$, so an
optimal rent $u_f$ exists.

Moreover,
\[
 |R_f(u)-R(u)|\leq m\|f-1\|_\infty
\]
uniformly over normalised feasible rents. Hence every limit point
of optimal rents as $f\to1$ is optimal under the uniform distribution.
By part~(i), the only such limit is $u^*$. Thus $u_f\to u^*$ uniformly,
and the corresponding allocations and payments converge in $L^1(X)$.

Finally, optimality of the SJA under uniform values gives
\begin{align*}
 0&\leq R_f(u_f)-R_f(u^*)\\
  &\leq \int_X (f-1)(\pi_{u_f}-\pi_{u^*})\,dx\\
  &\leq \varepsilon\|\pi_{u_f}-\pi_{u^*}\|_1
    =o(\varepsilon).\qedhere
\end{align*}
\end{proof}

Thus, the entire first-order effect of a change in the distribution
on optimal revenue is captured by the change in revenue from the
original SJA, with all prices held fixed. This remains true even
when the change makes randomisation strictly profitable.

Now suppose the seller has $m$ identical units. The buyer's marginal
values \mbox{$v_1\geq\cdots\geq v_m$} are $m$ independent uniform draws
from $[0,1]$ arranged in decreasing order.

\begin{corollary}[Identical goods]\label{cor:identical-goods}
Offering each quantity $r=1,\ldots,m$ at the total SJA price
$q_r$ maximises expected revenue among all truthful, individually
rational mechanisms, including those that randomise over quantities.
\end{corollary}

\begin{proof}
By \src{bm24}{Bikhchandani and Mishra (2024, Theorem~2)}, the
two environments yield the same maximum expected revenue.
Under the SJA, a buyer taking $r$ distinct goods chooses the
$r$ she values most. In both environments she chooses $r\in\{0,\ldots,m\}$
to maximise $\sum_{i=1}^r v_i-q_r$, where $q_0=0$. The two menus therefore induce the same payment
almost surely. The result follows from Theorem~\ref{optimal}.
\end{proof}

\clearpage
\appendix
\numberwithin{equation}{section}
\linespread{1.015}\selectfont
\setlength{\parskip}{1.2pt}
\section{The projection inequality}\label{sec:charges}
We prove Theorem~\ref{iso}. Let $K$ be a SIM body whose volume equals
the sum of its coordinate projections. We want to show that every compact
subset of $K$ has volume at most the sum of its own projections, provided
the shorter lists have nonnegative deficiency.

Consider a coordinate line that meets $K$. We distribute one unit of
weight along its intersection with $K$. If the line misses a set $E$,
the whole unit falls in $K\setminus E$. It will therefore suffice to
keep the total density of weight below $1+\varepsilon$ for arbitrarily
small $\varepsilon>0$. We construct a convex density, so that we need
only control its value at the vertices. It is at this step that the
shorter lists enter the argument.

We first collect the volume formulas used in both appendices.
Appendix~\ref{sec:auction} will also use two consequences of the
construction, the convexity of the set of feasible lists and a bound
on the next entry of a calibrated list.

\subsection{Lists and volumes}\label{sec:lists}
In this appendix $a$ denotes an arbitrary list and $n$ its length.
We use $x$ for a point of a geometric body in the units of
Section~\ref{geom}. We allow zero entries in the volume formulas, since
they arise on reflecting the price lists in Appendix~\ref{sec:auction}.
Throughout the appendices $(x)_+=\max\{x,0\}$ and every terminating
decimal in a proof is an exact rational number unless marked as
approximate.
A \emph{list} is a finite sequence $a=(a_1,\dots,a_n)$ with
$0\le a_1\le\dots\le a_n$. Its partial sums are $A_0=0$ and
$A_j=a_1+\dots+a_j$. The sum of the $k$ largest entries is $A_n-A_{n-k}$,
and
\begin{equation}\label{eq:st-body}
  K(a)=\bigl\{x\in\R^n:\ x\ge0,\ x(I)\le A_n-A_{n-\abs I}
     \text{ for every }I\subseteq[n]\bigr\}.
\end{equation}
For a compact set $E\subseteq\R^n$ we write $\vol E$ for its volume and
$P(E)$ for the sum of the $(n-1)$-dimensional volumes of its $n$ coordinate
projections. A point (dimension zero) has volume $1$. Every coordinate
projection of $K(a)$ is $K(a_2,\dots,a_n)$. The constraints that survive
when one coordinate is set to zero involve only the $k$ largest entries
for $k\le n-1$. For the empty list we take $K$ to be a point, with volume $V_0=1$
and projection sum $P_0=0$. Hence, writing $V_n(a)=\vol{K(a)}$,
\begin{equation}\label{eq:st-VPD}
  P_n(a)=P(K(a))=n\,V_{n-1}(a_2,\dots,a_n),\qquad D_n(a)=V_n(a)-P_n(a),
\end{equation}
so that $P_1=1$ and $D_1(a_1)=a_1-1$. We also use these
symbols as functions of the partial sums. For a sequence
$C=(C_0,C_1,\dots,C_n)$ with $C_0=0$ and nondecreasing nonnegative
increments, $V_i(C)$, $P_i(C)$, $D_i(C)$ refer to the list of its first $i$
increments.

\begin{definition}\label{def:calibrated}
A list is \emph{feasible} if $D_j(a_1,\dots,a_j)\ge0$ for $1\le j\le n$,
and \emph{calibrated} if $D_j(a_1,\dots,a_j)=0$ for $1\le j\le n$.
\end{definition}

\begin{example}\label{ex:small}
A calibrated list has $a_1=1$. For $0\le a\le b$ the body $K(a,b)$ is the square
$[0,b]^2$ with the corner $x_1+x_2>a+b$ removed, so
$V_2(a,b)=\tfrac12(b^2+2ab-a^2)$, $P_2=2b$ and
$D_2(1,b)=\tfrac12(b^2-2b-1)$. Hence $D_2(1,1)=-1<0$, and $(1,b)$ is
calibrated exactly for $b=1+\sqrt2$.
\end{example}

\subsection{Faces and first variations}\label{sec:faces}

The facts about the bodies $K(a)$ collected in this section are elementary
and essentially
known (\src{gk}{GK}, \src{jks}{Joswig, Klimm and Spitz, 2022}). We include
short proofs.

\subsubsection{Faces}
For a list $c=(c_1,\dots,c_k)$, $k\ge1$, with partial sums $C_j$, let
\[
  \Perm(c)=\bigl\{y\in K(c):\ y_1+\dots+y_k=C_k\bigr\}
\]
be the face of $K(c)$ on which the total is as large as possible. On the
hyperplane $y_1+\dots+y_k=C_k$ any $k-1$ of the coordinates may serve as
coordinates, and two such choices differ by an affine map whose linear
part has determinant $\pm1$. We write $Q(c)$ for the $(k-1)$-dimensional volume of $\Perm(c)$ in
such coordinates. By convention $Q(c_1)=1$. For a sequence of partial sums $C$ and
$0\le i<j$ we put $Q_{ij}(C)=Q(c_{i+1},\dots,c_j)$, the list of the
increments $c_l=C_l-C_{l-1}$, $i<l\le j$.

\begin{lemma}[Faces are products]\label{lem:faces}
Let $a$ be a list of length $n$ and $I\subseteq[n]$ with $\abs I=n-i$,
$0\le i<n$. Then
\[
  K(a)\cap\{x(I)=A_n-A_i\}=\Perm(a_{i+1},\dots,a_n)\times K(a_1,\dots,a_i),
\]
the first factor in the coordinates $I$ and the second in the remaining
ones. Likewise, for $0<i<n$,
\[
  \Perm(a)\cap\{x(I)=A_n-A_i\}=\Perm(a_{i+1},\dots,a_n)\times\Perm(a_1,\dots,a_i).
\]
\end{lemma}

\begin{proof}
Let $x\in K(a)$ with $x(I)=A_n-A_i$. For $J\subseteq[n]\setminus I$ we get
$x(J)=x(J\cup I)-x(I)\le(A_n-A_{i-\abs J})-(A_n-A_i)=A_i-A_{i-\abs J}$, so the
coordinates outside $I$ form a point of $K(a_1,\dots,a_i)$. The coordinates
in $I$ satisfy the constraints of $K(a_{i+1},\dots,a_n)$, whose sums of
largest entries are those of $a$, and have the maximal total. Conversely, if
$y\in\Perm(a_{i+1},\dots,a_n)$ and $z\in K(a_1,\dots,a_i)$, then for
$I'\subseteq I$ and $J\subseteq[n]\setminus I$ the sum $y(I')+z(J)$ is at
most the sum of $\abs{I'}$ entries among $a_{i+1},\dots,a_n$ plus the sum of
$\abs J$ entries among $a_1,\dots,a_i$, hence at most
$A_n-A_{n-\abs{I'}-\abs J}$. The second statement follows in the same way,
since on $\Perm(a)$ the equation $x(I)=A_n-A_i$ forces the remaining
coordinates to have the total $A_i$.
\end{proof}

\begin{lemma}[Cone formulas]\label{lem:cone}
For a list $c$ of length $k\ge2$ with partial sums $C_j$,
\begin{equation}\label{eq:cone-Q}
  (k-1)\,Q(c)=\sum_{j=1}^{k-1}\binom kj\Bigl(\frac jk\,C_k-C_j\Bigr)\,
      Q(c_1,\dots,c_j)\,Q(c_{j+1},\dots,c_k),
\end{equation}
and for a list $a$ of length $n\ge1$,
\begin{equation}\label{eq:cone-V}
  n\,V_n(a)=\sum_{i=0}^{n-1}\binom ni\,(A_n-A_i)\,Q(a_{i+1},\dots,a_n)\,V_i(a_1,\dots,a_i).
\end{equation}
Consequently $Q$, $V_n$ and $P_n$ are polynomials in the entries on the set
of all lists of a given length, homogeneous of degrees $k-1$, $n$ and
$n-1$. Moreover $Q(c)>0$ if $c$ is not constant, and $Q(c)=0$ if $c$ is
constant and $k\ge2$.
\end{lemma}

\begin{proof}
If $a_n=0$, then $K(a)=\{0\}$, and if $c$ is constant, then $\Perm(c)$ is a
point. In these cases both sides of the respective formula vanish. In all
other cases the polytope has full dimension ($n$, respectively $k-1$), and
we use that a polytope of dimension $N$ that contains a point $o$ is the
union of the pyramids with apex $o$ over its facets, which overlap in null
sets, and that a pyramid of dimension $N$ has volume $1/N$ times height
times base. For $K(a)$ and $o=0$ the
facets in the coordinate hyperplanes contribute nothing, and the others lie
in the hyperplanes $x(I)=A_n-A_i$, $\abs I=n-i$. Replace one coordinate of
$I$ by $\sigma=x(I)$. This change of coordinates has determinant one. The
apex has $\sigma=0$, the base lies in $\sigma=A_n-A_i$, and by
Lemma~\ref{lem:faces} its volume in the remaining coordinates is
$Q(a_{i+1},\dots,a_n)V_i(a_1,\dots,a_i)$ (which is zero if the face is not a
facet). Summing over the $\binom ni$ sets $I$ gives \eqref{eq:cone-V}. For
$\Perm(c)$ we take as apex the constant vector with entries $C_k/k$, which
belongs to $\Perm(c)$. A facet lies in a hyperplane where a set $I$ of $k-j$
coordinates has its largest possible sum, that is, where the complementary
set $J$ has $y(J)=C_j$. Different sets $J$ give different hyperplanes,
because $c$ is not constant. Use as coordinates $\sigma=y(J)$, all but one
coordinate of $J$ and all but one of $I$. The apex has $\sigma=jC_k/k\ge
C_j$, and the base has volume $Q(c_1,\dots,c_j)Q(c_{j+1},\dots,c_k)$ by
Lemma~\ref{lem:faces}. This gives \eqref{eq:cone-Q}.

Polynomiality and homogeneity follow by induction on the length, starting
from $Q(c_1)=1$, $V_0=1$, and from $P_n(a)=nV_{n-1}(a_2,\dots,a_n)$. If $c$
is not constant, the heights $jC_k/k-C_j$ are all positive, and by
induction one term of \eqref{eq:cone-Q} is
positive. Take the term $j=1$ if $(c_2,\dots,c_k)$ is not constant or $k=2$, and
the term $j=k-1$ otherwise.
\end{proof}

\subsubsection{First variation}
\begin{lemma}[First variation]\label{lem:variation}
Let $\tau\mapsto C(\tau)$ be a continuously differentiable family of
sequences of partial sums of lists of length $n$, and $u_j=\dd C_j/\dd\tau$,
$u_0=0$. With $M_i=\binom ni\,Q_{in}(C)$ and $V_0=1$,
\begin{equation}\label{eq:var}
  \frac{\dd}{\dd\tau}V_n(C)=\sum_{i=0}^{n-1}M_i\,V_i(C)\,(u_n-u_i),\qquad
  \frac{\dd}{\dd\tau}P_n(C)=\sum_{i=1}^{n-1}M_i\,P_i(C)\,(u_n-u_i),
\end{equation}
and therefore
\begin{equation}\label{eq:var-D}
  \frac{\dd}{\dd\tau}D_n(C)=u_n\,Q_{0n}(C)+\sum_{i=1}^{n-1}M_i\,D_i(C)\,(u_n-u_i).
\end{equation}
\end{lemma}

\begin{proof}
Both sides of each formula in \eqref{eq:var} are polynomials in $C$ and
linear in $u$, so it suffices to prove them where the increments are
positive and strictly increasing. We use the caps
$\bar c_k=C_n-C_{n-k}$, $1\le k\le n$, as variables. Then
$K=\{x\ge0:\ x(I)\le\bar c_{\abs I}\}$, and $V_n$ is a polynomial in
$(\bar c_1,\dots,\bar c_n)$ near the given point. We claim that
\begin{equation}\label{eq:var-cap}
  \frac{\partial V_n}{\partial\bar c_k}=\binom nk\,g_k,\qquad
  g_k=Q_{n-k,n}(C)\,V_{n-k}(C).
\end{equation}
Let $\varepsilon>0$ be small and let $K_\sigma$ be the body with $\bar c_k$
replaced by $\sigma\in[\bar c_k,\bar c_k+\varepsilon]$. It is the body of a
list in which increment number $n-k+1$ has been raised by $\sigma-\bar c_k$
and, if $k<n$, the increment number $n-k$ lowered by the same amount. We
sort the points $x$ of $K_{\bar c_k+\varepsilon}\setminus K_{\bar c_k}$ by
the set $I$ of $k$ coordinates with the largest sum. It is unique outside
finitely many hyperplanes. If $\sigma=x(I)$ is this sum, then
$\bar c_k<\sigma\le\bar c_k+\varepsilon$, and $x$ lies on the face
$K_\sigma\cap\{x(I)=\sigma\}$ of $K_\sigma$, because every sum of $k$
coordinates of $x$ is at most $\sigma$. Conversely every point of such a
face has $I$ as a set with the largest sum. Use $\sigma=x(I)$ in place of
one coordinate of $I$, a change of coordinates of determinant one. By
Lemma~\ref{lem:faces} the face has the volume $g_k$ evaluated at the list of
$K_\sigma$, a polynomial $g_k(\sigma)$. Fubini's theorem and summation over
the $\binom nk$ sets $I$ give
\[
  \vol{K_{\bar c_k+\varepsilon}}-\vol{K_{\bar c_k}}=\binom nk\int_{\bar c_k}^{\bar c_k+\varepsilon}g_k(\sigma)\,\dd\sigma .
\]
This proves \eqref{eq:var-cap}, and the first formula of
\eqref{eq:var} follows by the chain rule, since
$\dd\bar c_k/\dd\tau=u_n-u_{n-k}$. Applying it to
$P_n(C)=nV_{n-1}(c_2,\dots,c_n)$, where $c_l=C_l-C_{l-1}$ are the
increments and the caps are $\bar c_1,\dots,\bar c_{n-1}$, we get the terms
$n\binom{n-1}{n-i}Q_{in}V_{i-1}(c_2,\dots,c_i)(u_n-u_i)$ for $1\le i<n$. This is the second formula, because $V_{i-1}(c_2,\dots,c_i)=P_i(C)/i$ and
$\frac ni\binom{n-1}{n-i}=\binom ni$.
\end{proof}

\begin{corollary}\label{cor:variation}
Let $a$ be a list of length $n$ with partial sums $A_j$, and write $V_i,P_i,D_i$,
$Q_{in}$, $M_i$ for the quantities of Lemma~\ref{lem:variation} at $C=A$.
\begin{enumerate}
\item\label{it:var-dil} \textup{(Dilation.)}
  $(n-1)P_n=\sum_{i=1}^{n-1}M_i(A_n-A_i)P_i$ and
  $nV_n-(n-1)P_n=A_nQ_{0n}+\sum_{i=1}^{n-1}M_i(A_n-A_i)D_i$.
  In particular $P_n=A_n\,Q_{0n}$ if $a$ is calibrated.
\item\label{it:var-trans} \textup{(Translation.)}
  $P_n=n\,Q_{0n}+\sum_{i=1}^{n-1}M_i\,(n-i)\,V_i$.
\item\label{it:var-list} \textup{(One entry.)} With $D_0=1$,
  \begin{equation}\label{eq:var-list}
    \frac{\partial D_n}{\partial a_i}(a)=\sum_{p=0}^{i-1}\binom np\,
      Q(a_{p+1},\dots,a_n)\,D_p(a_1,\dots,a_p)\qquad(1\le i\le n),
  \end{equation}
  and the same formula holds with $V$ in place of $D$.
\item\label{it:var-last} \textup{(The last entry.)} Let $(a_1,\dots,a_n)$ be
  calibrated and strictly increasing, and $f(c)=D_{n+1}(a_1,\dots,a_n,c)$
  for $c\ge a_n$. Then $f'(c)=Q(a_1,\dots,a_n,c)$, which is positive for
  $c>a_n$. Hence $f$ is strictly increasing. If $f(c^*)=0$ for some
  $c^*>a_n$, then $c^*$ is the only zero of $f$ and $f(a_n)<0$.
\end{enumerate}
\end{corollary}

\begin{proof}
\ref{it:var-dil} Take $C(\tau)=\tau A$ at $\tau=1$ and use the homogeneity
of $V_n$ and $P_n$. If $a$ is calibrated, then $D_i=0$ for all $i$ and
$V_n=P_n$, so the second identity reads $P_n=A_nQ_{0n}$.
\ref{it:var-trans} Adding $\eta>0$ to every entry replaces $K(a)$ by the set
of all $x\ge0$ for which the vector $y$ with coordinates
$y_j=\max(x_j-\eta,0)$ lies in $K(a)$. Indeed $y(I)=x(I')-\eta\abs{I'}$ for
the set $I'\subseteq I$ of coordinates exceeding $\eta$, and
$x(I)\le y(I)+\eta\abs I$. Sorting the points of this set by the set $S$ of
coordinates that are at most $\eta$, and using that the section $\{x_S=0\}$
of $K(a)$ is its projection along $S$, we find that its volume is the sum
over $S$ of $\eta^{\abs S}$ times the volume of that projection. The
coefficient of $\eta$ is $P_n$. On the
other hand $C_j(\eta)=A_j+j\eta$, so \eqref{eq:var} gives the derivative
$\sum_{i=0}^{n-1}M_iV_i(n-i)$.
\ref{it:var-list} Increasing $a_i$ at unit speed means $u_j=1$ for $j\ge i$
and $u_j=0$ for $j<i$ in \eqref{eq:var-D} and \eqref{eq:var}.
\ref{it:var-last} By \ref{it:var-list} for the last entry of the list
$(a_1,\dots,a_n,c)$, whose proper prefixes are calibrated, only the term
$p=0$ remains. The list is not constant for $c>a_n$, so $Q>0$ by
Lemma~\ref{lem:cone}.
\end{proof}
\subsection{Vertices}
We now assume $a_1>0$ for the remainder of this appendix. This holds
for every feasible list, since $D_1(a_1)=a_1-1\ge0$.

At a vertex some coordinates may vanish. Fixing the others leaves a
smaller body of exactly the kind we started with.
\begin{lemma}\label{lem:ch-vertices}
$K(a)$ is the convex hull of the points obtained by choosing
$q\in\{0,\dots,n\}$, placing the $q$ largest entries $a_{n-q+1},\dots,a_n$ in
some order on $q$ of the coordinates, and putting zeros elsewhere. For such
a point $w$ with set $S$ of nonzero coordinates, the section
$\{y:\ (w_S,y)\in K(a)\}$ is $K(a_1,\dots,a_{n-\abs S})$. (Here $w_S$ is the
vector of the coordinates of $w$ in $S$, and $y$ has the remaining
coordinates.)
\end{lemma}

\begin{proof}
Let $u\in\R^n$, and let $\sigma(1),\dots,\sigma(q)$ be all the coordinates in
which $u$ is positive, ordered so that
$u_{\sigma(1)}\ge\dots\ge u_{\sigma(q)}>0$. Put $u_{\sigma(q+1)}=0$. For
$x\in K(a)$ we may drop the terms of $u\cdot x$ with $u_j\le0$, since
$x\ge0$, and sum by parts to obtain
\begin{align*}
  u\cdot x&\le\sum_{l=1}^q\bigl(u_{\sigma(l)}-u_{\sigma(l+1)}\bigr)\,x(\{\sigma(1),\dots,\sigma(l)\})\\
  &\le\sum_{l=1}^q\bigl(u_{\sigma(l)}-u_{\sigma(l+1)}\bigr)(A_n-A_{n-l})=\sum_{l=1}^qu_{\sigma(l)}\,a_{n-l+1},
\end{align*}
with equality at the point that has $a_{n-l+1}$ in the coordinate
$\sigma(l)$ and zeros elsewhere, which belongs to $K(a)$. Thus every linear
function attains its maximum over $K(a)$ at a point of the stated form, and
a compact convex set with this property is the convex hull of these
points. If $S=\varnothing$ the last assertion is immediate. Otherwise
$w_S\in\Perm(a_{n-\abs S+1},\dots,a_n)$, so it follows from
Lemma~\ref{lem:faces}, including the case $\abs S=n$.
\end{proof}

\subsection{Unit charges on coordinate lines}
For $x\in K=K(a)$ and a coordinate $i$, the \emph{fibre} of $x$ in direction
$i$ is the segment of all points of $K$ that differ from $x$ in the $i$-th
coordinate only. It starts at $x_i=0$, and its length $\ell_i$ satisfies
$a_1\le\ell_i\le a_n$. If $x\in K$ and $x_i=0$, then raising $x_i$ to $a_1$
keeps every constraint, because the sum of the $k$ largest entries exceeds
the sum of the $k-1$ largest by at least $a_1$.

\begin{lemma}[Line charges]\label{lem:ch-charges}
Fix $n$ and $\tau>0$. For each list $a$ of length $n$ with $a_1>0$
there are nonnegative Borel functions $G=G_\tau(a;\cdot)$ and
$\zeta_1,\dots,\zeta_n$ on $K(a)$ with the following properties.
\begin{enumerate}
\item\label{it:ch-convex-G} $0\le G\le n/a_1$. $G$ is convex and
  nondecreasing in each coordinate, and $(a,x)\mapsto G_\tau(a;x)$ is convex
  on the convex set of all pairs with $x\in K(a)$.
\item\label{it:ch-sum} $\zeta_1+\dots+\zeta_n=G$, and the integral of
  $\zeta_i$ over every fibre in direction $i$ equals $1$.
\item\label{it:ch-ceiling} If $\zeta_i(x)>0$, then $G(x')\ge G(x)/(1+\tau)$
  for every $x'$ on the fibre of $x$ in direction $i$.
\end{enumerate}
\end{lemma}

\begin{proof}
\step{The operator.}
Fix a list $a$. Let $\mathcal C_a$ consist of the convex,
coordinatewise nondecreasing functions on $K(a)$ taking values in
$[0,n/a_1]$. It is a closed subset of the space of bounded functions
with the supremum norm, hence complete. Each such function is continuous
on the relative interior of each face of the polytope, including the
polytope itself, and is therefore Borel measurable.

For $G\in\mathcal C_a$ define $\kappa_i[G]$, constant along each
fibre in direction $i$, and the operator $\mathcal T$ by
\begin{align*}
  \kappa_i[G](x)&=\inf_{0<\rho\le\ell_i}\Bigl(\frac\tau\rho+\frac1\rho\int_0^\rho
     G(x_1,\dots,x_{i-1},\xi,x_{i+1},\dots,x_n)\,\dd\xi\Bigr),\\
  \mathcal T G&=\frac1{n+\tau}\sum_{i=1}^n\max\bigl(G,\kappa_i[G]\bigr).
\end{align*}
We first check that $\mathcal T$ maps $\mathcal C_a$ into itself.
Nonnegativity is immediate. The choice
$\rho=a_1$ gives $\kappa_i[G]\le\tau/a_1+\sup G$, so that
$G\le n/a_1$ implies $\mathcal TG\le n/a_1$. If $G$ is nondecreasing in each
coordinate, so is $\kappa_i[G]$. When a coordinate other than $x_i$
increases, the integrand increases weakly and the range of $\rho$ shrinks.

For convexity it is convenient to allow the list to vary. Suppose $G$
is jointly convex in $(a,x)$. Take two admissible pairs $(a,x)$ and
$(a',x')$ with fibre lengths allowing $\rho$ and $\rho'$, respectively.
The same convex combination of $\rho$ and $\rho'$ is admissible for
the combined pair, since the constraints in \eqref{eq:st-body} are
linear in the list and the point. The term $\tau/\rho$ is convex, and
the average in the definition of $\kappa_i$ can be written as
\[
 \int_0^1 G(a;x_1,\dots,x_{i-1},\rho u,x_{i+1},\dots,x_n)\,\dd u .
\]
This is convex in $(a,x,\rho)$. Taking the infimum over the admissible
$\rho$ preserves convexity in $(a,x)$, as do the maximum and sum in
$\mathcal T$. The same argument with the list fixed proves convexity in
$x$ for each $G\in\mathcal C_a$.

\step{The fixed point.}
Changing $G$ by at most $\varepsilon$ in the supremum norm changes every
fibre average, and hence every $\kappa_i[G]$, by at most $\varepsilon$.
Thus
\[
 \|\mathcal T G-\mathcal T G'\|_\infty
 \le \frac{n}{n+\tau}\|G-G'\|_\infty .
\]
Starting from zero, the iterates converge uniformly on each $K(a)$ to
the unique fixed point in $\mathcal C_a$. At every iteration the
functions are jointly convex in $(a,x)$. Their pointwise limit retains
this property, proving \ref{it:ch-convex-G}.

\step{The charges.}

Write $\kappa_i=\kappa_i[G]$ and $\zeta_i=(\kappa_i-G)_+/\tau$, which is
measurable, as $\kappa_i$ and $G$ are convex by the argument above. The fixed
point equation reads $(n+\tau)G=nG+\sum_i(\kappa_i-G)_+$, that is,
$\sum_i\zeta_i=G$. In particular $\kappa_i\le(1+\tau)G$ everywhere, which
gives \ref{it:ch-ceiling}, because $\zeta_i(x)>0$ means $G(x)<\kappa_i$ and
$\kappa_i$ is constant on the fibre. It remains to check its total
charge. On a fixed fibre, suppress the other coordinates. By definition,
\[
 \int_0^\rho(\kappa_i-G(\xi))\,\dd\xi\le\tau
 \qquad(0<\rho\le\ell_i).
\]
Choosing $\rho$ within $\varepsilon$ of the infimum in objective value
makes the integral at least $\tau-\varepsilon a_n$, since $\rho\le a_n$.
Its supremum is therefore $\tau$. As $\kappa_i-G$ is nonincreasing
on the fibre, this supremum is $\int_0^{\ell_i}(\kappa_i-G)_+\,\dd\xi$.
Dividing by $\tau$ proves \ref{it:ch-sum}.
\end{proof}

By \ref{it:ch-sum} and Fubini's theorem, for every compact
$E\subseteq K=K(a)$,
\begin{equation}\label{eq:ch-count}
  \int_KG=P(K),\qquad P(K)-P(E)\le\int_{K\setminus E}G ,
\end{equation}
the second because a fibre over a point outside the projection of $E$ does
not meet $E$.

\begin{lemma}\label{lem:ch-max}
Fix the length $n$. On the set of lists with $a_1>0$ the function
\[
 M_\tau(a)=\max_{x\in K(a)}G_\tau(a;x)
\]
is convex in $a$. If $a$ is feasible, then
$\limsup_{\tau\downarrow0}M_\tau(a)\le1$.
\end{lemma}

\begin{proof}
A convex function on a polytope attains its maximum at a vertex. By
Lemma~\ref{lem:ch-vertices} the vertices of $K(a)$ are among finitely many points
$w(a)$ that depend linearly on $a$, so $M_\tau(a)$ is the maximum of the
finitely many functions $a\mapsto G_\tau(a;w(a))$, each of which is convex.

Suppose now that $a$ is feasible and
$M_*=\limsup_{\tau\downarrow0}M_\tau(a)>1$.
Choose a sequence $\tau_l\downarrow0$ along which $M_{\tau_l}(a)\to M_*$.
There are finitely many vertices and $G_{\tau_l}\le n/a_1$, so after
taking a subsequence the values at all vertices converge. Among those
whose limiting value is $M_*$ choose a vertex $w$ with the fewest
nonzero coordinates.

Let $S$ be the set of these coordinates, $k=n-\abs S$, and
$B=K(a_1,\dots,a_k)$. By Lemma~\ref{lem:ch-vertices}, $(w_S,y)\in K(a)$
exactly when $y\in B$. Fix $\lambda\in(0,1)$ with $\lambda^kM_*>1$.
Write $\tau=\tau_l$ and $G=G_\tau(a;\cdot)$.

On this section $G(w_S,y)\ge G(w)$ by monotonicity. Each fibre in a
direction outside $S$ is a full fibre of $B$. By
Lemma~\ref{lem:ch-charges}\ref{it:ch-sum} and Fubini's theorem the
charges in these directions integrate over $B$ to $P(B)$. Feasibility
gives $P(B)\le\vol B$. For $k=0$ the same inequality holds with
$P(B)=0$ and $\vol B=1$. Thus for all sufficiently large $l$,
\[
  \int_{\lambda B}\sum_{i\in S}\zeta_i(w_S,y)\,\dd y
  \ \ge\ \lambda^k\vol B\,G(w)-P(B)\ \ge\ \bigl(\lambda^kG(w)-1\bigr)\vol B>0 .
\]
In particular $S\ne\varnothing$. After passing to a subsequence we
can fix $i\in S$ and choose $y_l\in B$ with
$\zeta_i(w_S,\lambda y_l)>0$ for every $l$. Let $x_l$ be the point
$(w_S,\lambda y_l)$ with coordinate $i$ set to zero. By
Lemma~\ref{lem:ch-charges}\ref{it:ch-ceiling} and monotonicity,
$G(x_l)\ge G(w)/(1+\tau)$. On the other hand, $x_l$ is a convex
combination of $w-w_ie_i$ and the point $(w_S,y_l)$ with coordinate
$i$ set to zero. Thus
\[
 \frac{G(w)}{1+\tau}\le G(x_l)
 \le (1-\lambda)G(w-w_ie_i)+\lambda M_\tau(a).
\]
Letting $l\to\infty$ gives $G_{\tau_l}(w-w_ie_i)\to M_*$.

The point $w-w_ie_i$ need not itself be a vertex. It lies, however,
in the face on which all coordinates outside $S\setminus\{i\}$ vanish.
By convexity one of the finitely many vertices of this face has value
at least $G_{\tau_l}(w-w_ie_i)$ for infinitely many $l$. Its limiting
value is $M_*$ and it has fewer nonzero coordinates than $w$, a
contradiction.
\end{proof}

\subsection{Consequences}
\begin{corollary}\label{cor:ch-consequences}
The line charges imply the following properties of lists and their bodies.
\begin{enumerate}
\item\label{it:ch-convex} The feasible lists of a given length form a convex
  set.
\item\label{it:ch-subset} If $a$ is feasible and $D_n(a)=0$, then
  $\vol E\le P(E)$ for every compact set $E\subseteq K(a)$.
\item\label{it:ch-simplex} If $a$ is calibrated, then $\vol E\le P(E)$ for
  every compact downset $E$ in the simplex
  $\{x\ge0:\ x_1+\dots+x_n\le A_n\}$ of radius $A_n$.
\item\label{it:ch-slicing} If $(a_1,\dots,a_{j+1})$ is calibrated, then
  $a_{j+1}\ge1+\sqrt{2A_j}$.
\end{enumerate}
\end{corollary}

Here a \emph{downset} is a set $E\subseteq\R^n_{\ge0}$ that contains, with
each of its points $x$, all $y$ with $0\le y\le x$ coordinatewise. Part
\ref{it:ch-slicing} is Proposition~\ref{prop:ordinary}\ref{it:ord-slicing}. With $s_j=\sqrt{2A_j}$ it gives
$s_{j+1}^2=s_j^2+2a_{j+1}\ge(s_j+1)^2+1$.

\begin{proof}
\ref{it:ch-convex} By \eqref{eq:ch-count}, $P(K(a))\le M_\tau(a)\,V_n(a)$
for every list with $a_1>0$. If $a''$ is a convex combination of feasible lists $a,a'$,
then $\limsup_{\tau\downarrow0}M_\tau(a'')\le1$ by convexity of $M_\tau$
and the upper-limit bound in Lemma~\ref{lem:ch-max} applied to the two
endpoints. Hence $D_n(a'')\ge0$. The prefixes of $a''$ are convex combinations of the
prefixes of $a$ and $a'$, to which the same argument applies.

\ref{it:ch-subset} By \eqref{eq:ch-count} and $P(K)=\vol K$,
$\vol K-P(E)\le M_\tau\,(\vol K-\vol E)$. Take the upper limit as
$\tau\to0$ and use Lemma~\ref{lem:ch-max}.

\ref{it:ch-simplex} We induct on $n$. The empty set is immediate. For $n=1$,
a nonempty $E\subseteq[0,1]$ has $P(E)=1$. Let $n\ge2$. We impose the constraints $x(I)\le A_n-A_{n-\abs I}$
of $K(a)$ on $E$ one at a time, for the proper nonempty sets $I$, and claim
that $\vol{\cdot}-P(\cdot)$ does not decrease at any step. Let $E'$ be the
set before a step, $E''$ the set after it, $I$ the set of the step,
$k=n-\abs I$, and $R=E'\setminus E''$ the part where $x(I)>A_n-A_k$.
For fixed $x_I$ each nonempty section of $R$ is a section of $E'$,
hence a compact downset. It lies in the $k$-dimensional simplex of
radius $A_n-x(I)<A_k$. By the induction hypothesis for
$(a_1,\dots,a_k)$ its volume is at most the sum of its $k$
projections. For $i\notin I$, projection along $x_i$ leaves $x(I)$
unchanged. Thus $\pi_iR=\pi_iE'\cap\{x(I)>A_n-A_k\}$ is Borel.
Integrating over $x_I$ gives $\vol R\le\sum_{i\notin I}\vol{\pi_iR}$.
For $i\notin I$ the sets
$\pi_iR$ and $\pi_iE''$ are disjoint, because $x(I)$ separates them, and
their union is $\pi_iE'$. Hence $P(E')-P(E'')\ge\vol R=\vol{E'}-\vol{E''}$.
After all steps the set is $E\cap K(a)$, to which \ref{it:ch-subset}
applies.

\ref{it:ch-slicing} Slice $K(a_1,\dots,a_{j+1})$ at $x_{j+1}=\eta$.
Write $E_\eta$ for the section and $\mathcal P(\eta)=P(E_\eta)$ for the
sum of its $j$ projections. For $0\le\eta\le1=a_1$ the section is
$E_0=K(a_2,\dots,a_{j+1})$. The volume of this first unit of height
therefore equals the area of the projection along $x_{j+1}$.

For $1<\eta\le a_{j+1}$ the section is a compact downset in the simplex
of radius $A_j+a_{j+1}-\eta$. Scaling \ref{it:ch-simplex} for the first
$j$ entries gives
\[
 \vol{E_\eta}\le\left(1+\frac{a_{j+1}-\eta}{A_j}\right)\mathcal P(\eta).
\]
The other $j$ projections of the original body have total area
$\int_0^{a_{j+1}}\mathcal P(\eta)\,\dd\eta$. Cancelling $\vol{E_0}$
against the volume of the first unit of height, we obtain
\begin{align*}
 0=D_{j+1}
 &=\int_1^{a_{j+1}}\vol{E_\eta}\,\dd\eta
    -\int_0^{a_{j+1}}\mathcal P(\eta)\,\dd\eta\\
 &\le\int_1^{a_{j+1}}\frac{a_{j+1}-\eta}{A_j}\mathcal P(\eta)\,\dd\eta
      -\mathcal P(0)\\
 &\le\left(\frac{(a_{j+1}-1)^2}{2A_j}-1\right)\mathcal P(0).
\end{align*}
The last inequality uses nesting of the sections. Since $\mathcal P(0)>0$
and $a_{j+1}\ge1$, the claim follows.
\end{proof}

\begin{corollary}[Constants of the simplex]\label{cor:simplex}
If $(a_1,\dots,a_n)$ is calibrated, then $A_n$ is the least value of
$P(E)/\vol E$ over the compact downsets $E$ of positive volume in the simplex
$\{x\ge0:\ x_1+\dots+x_n\le1\}$.
\end{corollary}

Indeed, after scaling by $A_n$,
Corollary~\ref{cor:ch-consequences}\ref{it:ch-simplex} says that
$P(E)/\vol E\ge A_n$, with equality for $K(a_1,\dots,a_n)/A_n$.

\paragraph{Proof of Theorem~\ref{iso}.}
The hypotheses make the list feasible and its full body balanced.
The conclusion is Corollary~\ref{cor:ch-consequences}\ref{it:ch-subset}.
\qed

\clearpage
\section{Existence and uniqueness of the prices}\label{sec:auction}
We prove Theorem~\ref{prices}. Recall that for each $r=1,\dots,m$ the
price $p_r$ is chosen so that
\[
 \Pr\!\left(\max_{\varnothing\ne I\subseteq[r]}\{z(I)-p_{\abs I}\}>0\right)=\frac rM,\qquad M=m+1,
\]
where the $r$ values are independent and uniform on $[0,1]$.
We establish existence, uniqueness and the ordering of the effective
marginal prices in two steps. First we construct
a sequence of discounts without imposing an upper bound on its entries.
We then fix the number of goods $m$ and impose the bound $M=m+1$ that
comes from nonnegative marginal prices.

We distinguish the two lists throughout. Write $\alpha_j$ for the
entries of the calibrated sequence and $\Lambda_j=\sum_{k=1}^j\alpha_k$,
with $\Lambda_0=0$. These numbers are independent of $m$. The list
that determines the effective prices in the market with $m$ goods is
$\nu^{(m)}$. We show in Section~\ref{sec:auc-prices} that its $j$th
entry is $M(1-\Delta_j)$, the discount in the units of Section~\ref{geom}.
When the bound binds, the last positive marginal price may have to
change as well.

\subsection{Extending the list}
\begin{theorem}[Strict corners]\label{thm:corner}
Let $n\ge1$ and let $1=\alpha_1<\alpha_2<\dots<\alpha_n$ be a calibrated list. Then
\[
  D_{n+1}(\alpha_1,\dots,\alpha_n,\alpha_n)<0 ,
\]
there is exactly one number $\alpha_{n+1}>\alpha_n$ for which $(\alpha_1,\dots,\alpha_{n+1})$ is
calibrated, and $\alpha_{n+1}-\alpha_n>0.27$.
\end{theorem}

Applied
inductively, Theorem~\ref{thm:corner} yields a unique infinite sequence $1=\alpha_1<\alpha_2<\cdots$ all of
whose prefixes are calibrated. We call it \emph{the calibrated sequence}.
For this sequence put
\begin{equation}\label{eq:st-sd}
  s_j=\sqrt{2\Lambda_j},\qquad d_j=s_j-j .
\end{equation}
To four decimal places, $\alpha_2,\dots,\alpha_6$
are $2.4142$, $3.6830$, $4.9000$, $6.0872$, $7.2543$, and $d_1,\dots,d_6$ are
$0.4142$, $0.6131$, $0.7675$, $0.8984$, $1.0140$, $1.1188$.
Moreover $\Lambda_n$ is the sharp constant in an inequality between volume and
projections for downsets in a simplex (Corollary~\ref{cor:simplex}), and
$2\Lambda_n\le n^2+n\sqrt n$, with equality only for $n=1,2$ (Section~\ref{sec:trial}).

Sections~\ref{sec:coord}--\ref{sec:upper} prove
Theorem~\ref{thm:corner}. We first derive the prices conditional on that
theorem. In the next two sections $e^q$ inside a list denotes $q$
copies of the entry $e$. An empty string contributes no entries.

\subsection{Lists with a repeated entry}\label{sec:auc-copy}
Once the effective price has reached the grand bundle price, each
remaining marginal price is zero. Each adds a copy of $M$ to the
discount list. To locate the first such price we need to know what
happens to the sign of the deficiency when we append another copy.
We begin with a property of the calibrated list.

\begin{lemma}\label{lem:auc-zeros}
Let $c$ be a feasible list of length $N$ with $D_N(c)=0$ whose partial
derivatives $\partial D_N/\partial c_l$, $1\le l\le N$, are all equal to
the same positive number. Then $c=(\alpha_1,\dots,\alpha_N)$. (The derivatives are
those of the polynomial $D_N$ of Lemma~\ref{lem:cone}.)
\end{lemma}

\begin{proof}
Let $\alpha=(\alpha_1,\dots,\alpha_N)$. By \eqref{eq:var-list} all partial derivatives of
$D_N$ at $\alpha$ equal $Q(\alpha)>0$. The lists $c(\theta)=\alpha+\theta\,(c-\alpha)$,
$0\le\theta\le1$, are feasible by
Corollary~\ref{cor:ch-consequences}\ref{it:ch-convex}, so $D_N(c(\theta))\ge0$, with
equality at both ends. Hence the derivative of $D_N(c(\theta))$ is
nonnegative at $\theta=0$ and nonpositive at $\theta=1$. Both derivatives
are positive multiples of $S_N$, where $S_p=\sum_{l\le p}(c_l-\alpha_l)$. Thus
$S_N=0$. By \eqref{eq:var-list} and summation by parts,
\[
  \frac{\dd}{\dd\theta}D_N(c(\theta))
  =-\sum_{p=1}^{N-1}\binom Np\,Q\bigl(c_{p+1}(\theta),\dots,c_N(\theta)\bigr)\,
     D_p\bigl(c_1(\theta),\dots,c_p(\theta)\bigr)\,S_p ,
\]
and $D_p(c_1(\theta),\dots,c_p(\theta))=\theta\,Q(\alpha_1,\dots,\alpha_p)\,S_p+O(\theta^2)$,
again by \eqref{eq:var-list}. So the derivative is $-\theta$ times a sum of
the $S_p^2$ with positive coefficients, up to $O(\theta^2)$. If some $S_p$
were different from zero, $D_N(c(\theta))$ would be negative for small
$\theta>0$. Hence all $S_p$ vanish and $c=\alpha$.
\end{proof}

\begin{corollary}\label{cor:auc-zeros}
Let $i\ge1$, $q\ge2$, $N=i+q$ and $\sigma<e$. A feasible list
$c=(\alpha_1,\dots,\alpha_{i-1},\sigma,e^q)$ cannot satisfy both $D_N(c)=0$ and
$D_{N-1}(c_1,\dots,c_{N-1})=0$.
\end{corollary}

\begin{proof}
In \eqref{eq:var-list} for $c$, the terms with $1\le p\le i-1$ vanish by
calibration, those with $i\le p\le N-2$ because $Q$ vanishes on the constant
list $e^{N-p}$ (Lemma~\ref{lem:cone}), and the term $p=N-1$ by the second
assumption. So all partial derivatives equal $Q(c)>0$, and
Lemma~\ref{lem:auc-zeros} would give $c=(\alpha_1,\dots,\alpha_N)$, which has no repeated
entry.
\end{proof}

\begin{lemma}[Copy rule]\label{lem:auc-copy}
Let $N\ge2$, $e\ge1$ and $w=(\alpha_1,\dots,\alpha_{i-1},\sigma,e^{N-i})$ with
$1\le i\le N-1$ and $\alpha_i\le\sigma\le e$. If $D_N(w)\le0$, then
$D_{N+1}(w,e)<0$.
\end{lemma}

\begin{proof}
Induction on $N$. For fixed $e$ the lists $w$ of the lemma form a path. It
starts at the cube $e^N$ ($i=1$, $\sigma=e$), and on its $i$-th segment
$\sigma$ decreases from $e$ to $\alpha_i$. The segments are those with
$i\le N-1$ and $\alpha_i\le e$. By \eqref{eq:var-list} the derivatives of
$D_N(w)$ and of $D_{N+1}(w,e)$ with respect to $\sigma$ are $Q(w)$ and
$Q(w,e)$, which are positive except at the cubes. So both functions
decrease strictly along the path.

If $e\le N$, then $D_{N+1}(e^{N+1})=e^N(e-N-1)<0$, and the claim holds on the
whole path. If $e>\alpha_N$, the path ends at $(\alpha_1,\dots,\alpha_{N-1},e)$, where
$D_N>0$ by Corollary~\ref{cor:variation}\ref{it:var-last}. Then $D_N>0$ on the whole
path and there is nothing to prove.

Let $N\le e\le \alpha_N$. The path starts with $D_N(e^N)=e^{N-1}(e-N)\ge0$. It
ends at a list $(\alpha_1,\dots,\alpha_{i_1},e^{N-i_1})$ with $e\le \alpha_{i_1+1}$. There
$D_{i_1+1}(\alpha_1,\dots,\alpha_{i_1},e)\le0$ by
Corollary~\ref{cor:variation}\ref{it:var-last}, and appending the remaining copies
of $e$ one at a time keeps the deficiency negative by the induction
hypothesis. No copies remain if $i_1=N-1$, in particular when $N=2$.
Hence $D_N$ has exactly one zero $w^*(e)$ on the path.

To see that $w^*$ varies continuously with $e$, take the union over
$1\le i\le N-1$ of the images of the compact parameter sets
$\{(e,\sigma):N\le e\le \alpha_N,\ \alpha_i\le\sigma\le e\}$ under the maps
$(e,\sigma)\mapsto(e,w)$. Intersect this compact union with $D_N(w)=0$.
The result is the graph of $w^*$, so $w^*$ is continuous. Its prefixes
up to and including the varying entry have nonnegative deficiency by
calibration and Corollary~\ref{cor:variation}\ref{it:var-last}
(or $D_1(\sigma)=\sigma-1$ for $i=1$). If any longer proper prefix
had nonpositive deficiency, repeated application of the induction
hypothesis would give $D_N(w^*)<0$. Thus $w^*$ is feasible.

At $e=N$ the list $w^*$ is the cube $e^N$, and
$D_{N+1}(e^{N+1})=e^N(e-N-1)<0$. For $e>N$ the
list $w^*$ is not the cube, so it can be written with $\sigma<e$. Then
$(w^*,e)$ contains at least two copies of $e$. If its deficiency were
zero, it would be feasible, since $w^*$ is feasible. This would
contradict Corollary~\ref{cor:auc-zeros}. By continuity $D_{N+1}(w^*(e),e)<0$ for
all $e\in[N,\alpha_N]$. Finally, if $D_N(w)\le0$ for a list $w$ of the path, then
$w$ comes after $w^*$ on the path and $D_{N+1}(w,e)\le D_{N+1}(w^*,e)<0$.
\end{proof}

\subsection{The prices}\label{sec:auc-prices}
The prices are read off from the zeros of the deficiencies $D_r$ on paths
of such lists. Let $L=\max\{j\le m:\ \alpha_j\le M\}$. For $r\le m$ consider the path of
lists of length $r$
\[
  w=(\alpha_1,\dots,\alpha_{i-1},\sigma,M^{\,r-i}),\qquad1\le i\le\min(r,L),\quad \alpha_i\le\sigma\le M ,
\]
from the cube $M^{\,r}$ to $(\alpha_1,\dots,\alpha_{\min(r,L)},M^{\,r-\min(r,L)})$.
As before, $D_r$ decreases strictly along it, starting from
$D_r(M^{\,r})=M^{\,r-1}(M-r)>0$.

\begin{lemma}\label{lem:auc-nu}
For every $r\le m$ the function $D_r$ has exactly one zero $\nu^{(r)}$ on
this path, and $\nu^{(r)}$ is a feasible list. If $r\le L$, then
$\nu^{(r)}=(\alpha_1,\dots,\alpha_r)$. The numbers
\[
  p_r=\sum_{j=1}^r\Bigl(1-\frac{\nu^{(r)}_j}{M}\Bigr)
\]
are nondecreasing through $L$ and nonincreasing thereafter. For all
$1\le j\le r\le m$,
\[
 \sum_{k=1}^j\left(1-\frac{\nu_k^{(r)}}{M}\right)=\min\{p_j,p_r\}.
\]
\end{lemma}

\begin{proof}
If $r\le L$ the path ends at the calibrated list $(\alpha_1,\dots,\alpha_r)$. If
$r>L$ it ends at $(\alpha_1,\dots,\alpha_L,M^{\,r-L})$. Here
$D_{L+1}(\alpha_1,\dots,\alpha_L,M)<0$ because $M<\alpha_{L+1}$, and the
remaining copies keep the deficiency negative by Lemma~\ref{lem:auc-copy}. So
there is exactly one zero. To check feasibility, write it in the
form displayed above. Prefixes ending before $\sigma$ are calibrated.
The prefix ending at $\sigma$ has nonnegative deficiency since
$\sigma\ge \alpha_i$. Any longer proper prefix with nonpositive deficiency
would, by Lemma~\ref{lem:auc-copy}, force the full deficiency to be
negative.

Write $p^\circ_j=\sum_{l\le j}(1-\alpha_l/M)$, so that $p_r=p^\circ_r$ for
$r\le L$. These numbers are nondecreasing, proving the partial-sum
identity for $r\le L$. Let $r>L$ and
$\nu^{(r)}=(\alpha_1,\dots,\alpha_{i-1},\sigma,M^{\,r-i})$. Deleting the last
entry $M$ gives a list on the path of length $r-1$ with the same value
of $\sum_j(1-w_j/M)$ and with $D_{r-1}\ge0$, by feasibility. So it
comes no later than $\nu^{(r-1)}$ on that path. Since the sum increases along the
path, $p_r\le p_{r-1}$.

Finally the partial sums for $\nu^{(r)}$ are $p^\circ_j$ for $j<i$ and
$p_r$ for $j\ge i$. For $j<i$ we have
$p^\circ_j=p_j\le p^\circ_{i-1}\le p_r$. For $i\le j\le L$ we have
$p_j=p^\circ_j\ge p^\circ_i\ge p_r$, because $\sigma\ge \alpha_i$. And
for $L<j\le r$, $p_j\ge p_r$ by the monotonicity just proved.
\end{proof}

\begin{proof}[Proof of Theorem~\ref{prices} conditional on Theorem~\ref{thm:corner}]
\step{The no-trade region.}
Fix $1\le r\le m$. Given $p_1,\dots,p_{r-1}$, write
\[
 N_r(p)=\bigl\{z\in[0,1]^r:\ z(I)\le p_{\abs I}\ 
 \text{for every }\varnothing\ne I\subsetneq[r],\quad z([r])\le p\bigr\}.
\]
When the price of all $r$ goods is $p$, this is the complement of the
strict-trade event in \eqref{eq:st-recursion}. Thus we must show that
$\vol{N_r(p_r)}=1-r/M$.

For any list $w$ on the path of length $r$ put
$w'=(M-w_r,\dots,M-w_1)$. Take $\nu=\nu^{(r)}$. By
Lemma~\ref{lem:auc-nu}, the sum of the $k$ largest entries of $\nu'/M$
is $\min\{p_k,p_r\}$. Since values are nonnegative, $z([r])\le p_r$
already implies $z(I)\le p_r$ for every $I\subseteq[r]$. We may
therefore replace each $p_k$ in the constraints by $\min\{p_k,p_r\}$.
The singleton bounds imply $z_j\le1-1/M$ and hence
\[
 N_r(p_r)=M^{-1}K(\nu').
\]

\step{Volume.}
On the $i$th segment of the path, only $\sigma$ varies. Every entry
of $w'$ preceding $M-\sigma$ is zero. In \eqref{eq:var-list} for $V$,
the positive-length prefixes of these zeros have zero volume. In
the same formula for $D$ at $w$, the prefixes preceding $\sigma$ are
calibrated. Consequently
\[
 \frac{\dd}{\dd\sigma} V_r(w')=-Q(w'),\qquad
 \frac{\dd}{\dd\sigma} D_r(w)=Q(w).
\]
Reflection $y\mapsto M\mathbf 1-y$ takes the permutations of $w$ onto
the permutations of $w'$ and preserves volume in any $r-1$ coordinates.
It therefore takes $\Perm(w)$ onto $\Perm(w')$ and $Q(w')=Q(w)$.
Thus $V_r(w')+D_r(w)$ is constant on each segment and, by continuity,
on the whole path. At the initial cube this constant is $M^{r-1}(M-r)$.
Evaluating at $\nu$, where $D_r(\nu)=0$, gives
\[
 \vol{N_r(p_r)}=M^{-r}V_r(\nu')=1-\frac rM.
\]
Taking complements proves \eqref{eq:st-recursion}.

\step{Uniqueness.}
Proceed by induction on $r$, holding the preceding prices fixed.
The function $g_r(p)=\vol{N_r(p)}$ is nondecreasing. For $r=1$ the
claim follows from $g_1(p)=p$ on $[0,1]$. For $r\ge2$, the only
constant list on the path is the initial cube, which has strictly
positive deficiency. Thus $\nu'$ is nonconstant. For $1\le k<r$ the
average of its $k$ largest entries strictly exceeds the average of
all $r$ entries, so
\[
 \frac{k}{r}p_r<\min\{p_k,p_r\}.
\]
The point $z^*=(p_r/r,\dots,p_r/r)$ is in the open cube and satisfies
every proper-subset constraint strictly. In a ball about $z^*$ the
only restriction is $z([r])\le p$. Moving the cut slightly in either
direction changes the volume strictly. Monotonicity then gives
$g_r(p)<g_r(p_r)<g_r(p')$ whenever $p<p_r<p'$. This proves uniqueness.

\step{Quantity discounts.}
Taking $r=m$ in Lemma~\ref{lem:auc-nu} and differencing gives
\[
 q_j=\min\{p_j,p_m\}=\sum_{k=1}^j\left(1-\frac{\nu_k^{(m)}}M\right),
 \qquad M(1-\Delta_j)=\nu_j^{(m)} .
\]
The entries of $\nu^{(m)}$ below $M$ are positive and strictly
increasing. Any remaining entries equal $M$. Thus the marginal prices
are less than one, decrease strictly while positive and remain zero
once the grand bundle price is reached.
\end{proof}

For clarity, the list denoted by $(a_1,\dots,a_m)$ in the main text
when computed from the effective SJA prices is $\nu^{(m)}$. It has the
form $(\alpha_1,\dots,\alpha_{i-1},\sigma,M^{m-i})$. In particular,
a prefix of length $j<i$ is calibrated. For $i\le j<m$ the price is
already $p_m$, so such a size is inactive. The full list is balanced
and all its prefixes are feasible by Lemma~\ref{lem:auc-nu}. This
also explains why the projection inequality permits strictly positive
deficiency at a shorter prefix.

\subsection{Adding a coordinate at a variable cost}\label{sec:coord}

The construction assigns cost $t^2$ to projection along the new
coordinate. At $t=0$ the old list supplies the initial condition. At
$t=1$ each projection costs one, so the endpoint solves the original
problem in one higher dimension. We derive the equation of motion in
Section~\ref{sec:vel} and prove the extension in Section~\ref{sec:ind},
subject to two estimates proved in Sections~\ref{sec:trial}--\ref{sec:upper}.

Throughout Sections~\ref{sec:coord}--\ref{sec:ind} we fix a calibrated list
$1=\alpha_1<\alpha_2<\dots<\alpha_n$, with partial sums $\Lambda_j$ and with $s_j,d_j$ as in
\eqref{eq:st-sd}.

\subsubsection{The conditions}
The unknowns are the partial sums $B_1<\dots<B_n$ of a list above the given
one. For each $i\le n$ they describe a set with one more coordinate. Over a
cylinder of height $t^2$ with the base $K(b_1,\dots,b_i)$ we stack sections
that shrink back to the calibrated body $K(\alpha_1,\dots,\alpha_i)$. The section at
height $t^2+y$ is the body $K(C(y))$ of the list with the partial sums
$C_1(y),\dots,C_i(y)$ of \eqref{eq:co-C}.

Let $\mathcal O\subset\R^n$ be the open set of all $B=(B_1,\dots,B_n)$ whose
increments $b_j=B_j-B_{j-1}$ (with $B_0=0$) satisfy
\begin{equation}\label{eq:co-order}
  b_j>\alpha_j\quad(1\le j\le n),\qquad b_1<b_2<\dots<b_n .
\end{equation}
For $B\in\mathcal O$ put $L_j=B_j-\Lambda_j$, so that $0=L_0<L_1<\dots<L_n$, and for
$y\ge0$
\begin{equation}\label{eq:co-C}
  C_j(y)=\max\{\Lambda_j,\;B_j-y\}\qquad(0\le j\le n).
\end{equation}

\begin{lemma}\label{lem:co-lists}
Let $B\in\mathcal O$ and $L_{j-1}\le y\le L_j$. Then $C_l(y)=\Lambda_l$ for $l<j$
and $C_l(y)=B_l-y$ for $l\ge j$, and the increments of $C(y)$ are
\[
  \alpha_1,\ \dots,\ \alpha_{j-1},\ \alpha_j+L_j-y,\ b_{j+1},\ \dots,\ b_n ,
\]
a list with positive, strictly increasing entries if $L_{j-1}<y<L_j$. For
$y\ge L_i$ the first $i$ increments of $C(y)$ are $\alpha_1,\dots,\alpha_i$, so
$D_i(C(y))=0$.
\end{lemma}

\begin{proof}
Since $B_l-y>\Lambda_l$ exactly when $y<L_l$, taking differences gives the
displayed entries. The varying entry lies in $[\alpha_j,b_j]$ because
$L_j-L_{j-1}=b_j-\alpha_j$. If $j>1$ its predecessor is $\alpha_{j-1}<\alpha_j$.
If $j<n$ its successor is $b_{j+1}>b_j$. This also proves the order
at either endpoint.
\end{proof}

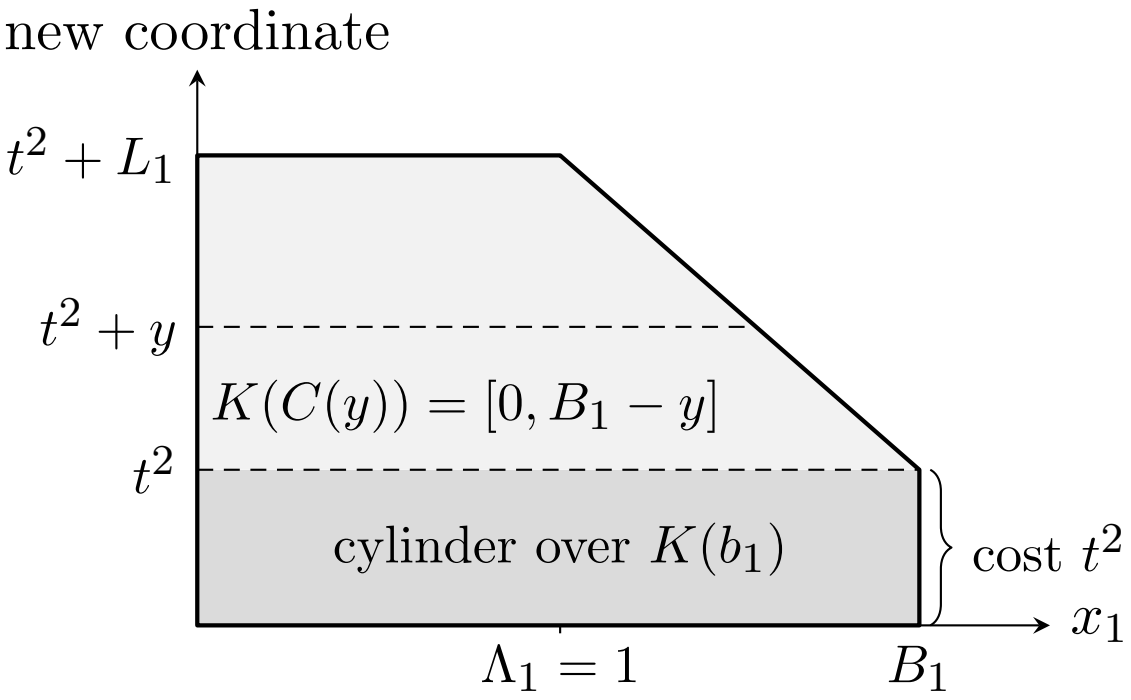
\begin{figure}[ht]
\centering
\begin{tikzpicture}[x=2.4cm,y=2.1cm,>=stealth,line join=round]
  \def\Bone{1.99}\def\tsq{0.49}\def\Lone{0.99}
  \fill[black!14] (0,0) rectangle (\Bone,\tsq);
  \fill[black!5] (0,\tsq) -- (\Bone,\tsq) -- (1,{\tsq+\Lone}) -- (0,{\tsq+\Lone}) -- cycle;
  \draw[thick] (0,0) -- (\Bone,0) -- (\Bone,\tsq) -- (1,{\tsq+\Lone}) -- (0,{\tsq+\Lone}) -- cycle;
  \draw[densely dashed] (0,\tsq) -- (\Bone,\tsq);
  \draw[densely dashed] (0,{\tsq+0.45}) -- ({\Bone-0.45},{\tsq+0.45});
  \draw[->] (0,0) -- (2.35,0) node[right] {$x_1$};
  \draw[->] (0,0) -- (0,1.75) node[above] {new coordinate};
  \node[below] at (\Bone,0) {\small$B_1$};
  \node[below] at (1,0) {\small$\Lambda_1=1$};
  \draw (1,0) -- (1,-0.025);
  \node[left] at (0,\tsq) {\small$t^2$};
  \node[left] at (0,{\tsq+0.45}) {\small$t^2+y$};
  \node[left] at (0,{\tsq+\Lone}) {\small$t^2+L_1$};
  \node at (1.0,0.24) {\small cylinder over $K(b_1)$};
  \node at (0.74,{\tsq+0.2}) {\small$K(C(y))=[0,B_1-y]$};
  \draw[decorate,decoration={brace,amplitude=4pt}] ({\Bone+0.03},\tsq) -- ({\Bone+0.03},0)
     node[midway,right=4pt] {\small cost $t^2$};
\end{tikzpicture}
\caption{The set whose weighted deficiency is $\Phi_1(t,B)$, for $t=0.7$.
The projection along the new coordinate is charged $t^2$ per unit, which
the volume of the cylinder pays exactly. What remains is the deficiency of
the sections above it minus the horizontal projections $t^2P_i(B)$ of the
cylinder.}
\label{fig:co-slices}
\end{figure}

For $t\in\R$, $B\in\mathcal O$ and $1\le i\le n$ we define
\begin{equation}\label{eq:co-Phi}
  \Phi_i(t,B)=\int_0^{L_i}D_i\bigl(C(y)\bigr)\,\dd y-t^2\,P_i(B).
\end{equation}
By Lemmas~\ref{lem:co-lists} and \ref{lem:cone} the integrand is continuous and is a
polynomial in $y$ and $B$ on each interval $[L_{j-1},L_j]$. Hence $\Phi_i$
is a polynomial in $(t,B_1,\dots,B_i)$ on $\mathcal O$. Geometrically
(Figure~\ref{fig:co-slices}), $\Phi_i(t,B)$ is the volume of the
$(i+1)$-dimensional set described above, minus its $i$ horizontal
projections, minus $t^2$ times its vertical projection. For $t=1$ and the right values of $B_1,\dots,B_{i-1}$
the set is a SIM body, as the next lemma shows.

\begin{lemma}[The conditions at $t=1$]\label{lem:co-endpoint}
Let $1\le i\le n$ and let $B\in\mathcal O$ satisfy $B_j=\Lambda_{j+1}-1$ for
$1\le j<i$. Then
\[
  \Phi_i(1,B)=D_{i+1}(\alpha_1,\dots,\alpha_i,b_i),\qquad b_i=B_i-B_{i-1}=1+L_i .
\]
\end{lemma}

\begin{proof}
Let $\hat\alpha=(\alpha_1,\dots,\alpha_i,b_i)$. It is a list because $b_i>\alpha_i$. Its
partial sums are $\Lambda_1,\dots,\Lambda_i$ and $\Lambda_i+b_i=B_i+1$. Slice $K(\hat\alpha)$ by
the last coordinate $x_{i+1}=\eta\in[0,b_i]$. The section consists of the
$x\ge0$ in $\R^i$ such that, for every set $I$ of $i-j$ coordinates
($0\le j<i$), $x(I)$ is at most the sum of the $i-j$ largest entries of
$\hat\alpha$ and at most the sum of the $i-j+1$ largest entries minus $\eta$. Thus
\[
  x(I)\le\min\bigl\{B_i+1-\Lambda_{j+1},\ B_i+1-\Lambda_j-\eta\bigr\}
      =\min\bigl\{B_i-B_j,\ B_i-\Lambda_j-(\eta-1)\bigr\},
\]
where we used $\Lambda_{j+1}-1=B_j$ (for $j=0$ this reads $\Lambda_1-1=0=B_0$). For
$\eta\le1$ the minimum is $B_i-B_j$, because $B_j\ge \Lambda_j$. Thus the section is
$K(b_1,\dots,b_i)$. For $\eta=1+y$ with $0\le y\le L_i$ the minimum is
$C_i(y)-C_j(y)$. Thus the section is the body with partial sums $C(y)$. Volumes
of projections along $x_l$, $l\le i$, are integrals over $\eta$ of the
projections of the sections, and the projection along $x_{i+1}$ is the
section at $\eta=0$. By Fubini's theorem,
\[
  D_{i+1}(\hat\alpha)=\Bigl[V_i(B)+\int_0^{L_i}V_i(C(y))\,\dd y\Bigr]
   -\Bigl[P_i(B)+\int_0^{L_i}P_i(C(y))\,\dd y\Bigr]-V_i(B),
\]
which is $\Phi_i(1,B)$.
\end{proof}

\subsubsection{Derivatives}
\begin{lemma}\label{lem:co-derivative}
Let $\tau\mapsto(t(\tau),B(\tau))\in\R\times\mathcal O$ be continuously
differentiable, $v_j=\dd B_j/\dd\tau$, and $M_i=\binom ni Q_{in}(B)$. Then
\begin{enumerate}
\item\label{it:co-Dpos} $D_n(B)=\int_0^{L_n}Q_{0n}(C(y))\,\dd y>0$. 
\item\label{it:co-dPhi}
 $\displaystyle\frac{\dd}{\dd\tau}\Phi_n(t,B)=v_n\,D_n(B)-2t\,\frac{\dd t}{\dd\tau}\,P_n(B)
   +\sum_{i=1}^{n-1}M_i\,(v_n-v_i)\,\Phi_i(t,B)$.
\end{enumerate}
In particular, if $\Phi_i(t,B)=0$ for all $i<n$, then
$\partial\Phi_n/\partial B_n=D_n(B)>0$.
\end{lemma}

\begin{proof}
Fix $y\in(0,L_n)$ different from all $L_j$. Then $\partial C_l(y)/\partial y=-1$
and $\partial C_l(y)/\partial\tau=v_l$ if $y<L_l$, and both derivatives vanish
if $y>L_l$. We apply \eqref{eq:var-D} to these two variations. In the
resulting sums, a term with $y>L_i$ vanishes because $D_i(C(y))=0$, and in a
term with $y<L_i$ the increments $i+1,\dots,n$ of $C(y)$ are those of $B$, so
its coefficient is $M_i$. This gives
\[
  -\frac{\partial}{\partial y}D_n(C(y))=Q_{0n}(C(y)),\quad
  \Bigl(\frac{\partial}{\partial\tau}+v_n\frac{\partial}{\partial y}\Bigr)D_n(C(y))
   =\sum_{i<n:\ y<L_i}M_i\,(v_n-v_i)\,D_i(C(y)).
\]
Integrating the first identity from $0$ to $L_n$ gives \ref{it:co-Dpos},
since $C(0)=B$, $D_n(C(L_n))=0$, and $Q_{0n}>0$ on lists that are not
constant (Lemma~\ref{lem:cone}, with $Q=1$ if $n=1$). For \ref{it:co-dPhi} we
differentiate \eqref{eq:co-Phi}. The integrand is continuous, piecewise
polynomial, and vanishes at the upper limit. By the second identity,
\[
  \frac{\dd}{\dd\tau}\int_0^{L_n}D_n(C(y))\,\dd y
  =v_n\,D_n(B)+\sum_{i=1}^{n-1}M_i(v_n-v_i)\int_0^{L_i}D_i(C(y))\,\dd y ,
\]
and $\int_0^{L_i}D_i(C(y))\,\dd y=\Phi_i+t^2P_i(B)$. The terms with $t^2P_i(B)$
cancel against $t^2\,\dd P_n(B)/\dd\tau$ by \eqref{eq:var}. The last
statement is \ref{it:co-dPhi} for the variation in which only $B_n$ moves.
\end{proof}

\subsubsection{The path}
\begin{definition}\label{def:path}
Let $0<T\le1$ and $1\le k\le n$. A \emph{path of length $k$ on $[0,T]$}
consists of functions $B_j(t)=\Lambda_j+t\,l_j(t)$, $1\le j\le k$, with $l_j$ real
analytic on a neighbourhood of $[0,T]$ and $l_j(0)=s_j$, such that for $0<t\le T$ the
conditions \eqref{eq:co-order} hold for $j\le k$ and
\[
  \Phi_j\bigl(t,B(t)\bigr)=0\qquad(1\le j\le k).
\]
The \emph{velocities} of the path are $v_j=B_j'$, and $B_j$ is its $j$-th
\emph{row}.
\end{definition}

For $k=1$ we have $\Phi_1=\tfrac12L_1^2-t^2$, so that $B_1(t)=1+\sqrt2\,t$
is a path of length $1$ on $[0,1]$, with $v_1=\sqrt2=s_1$ and
$B_1(1)=1+\sqrt2=\Lambda_2-1$ (Example~\ref{ex:small}).

\begin{lemma}\label{lem:co-path}
The path satisfies the following equation and extension properties.
\begin{enumerate}
\item\label{it:co-motion} Along a path of length $k$ we have
  $v_j(0)=s_j$ and, for $j\le k$ and $0<t\le T$,
  \begin{equation}\label{eq:co-motion}
    v_j\,D_j(B)=2t\,P_j(B),\qquad D_j(B)>0 .
  \end{equation}
\item\label{it:co-start} \textup{(Start.)} Let $n\ge2$. A path of length $n-1$ on
  $[0,T]$ extends to a path of length $n$ on $[0,T']$ for some
  $0<T'\le T$.
\item\label{it:co-cont} \textup{(Continuation.)} Let $B_1,\dots,B_{n-1}$ be
  a path of length $n-1$ on $[0,1]$ and let $B_n$ extend it to a path of
  length $n$ on $[0,T']$ for every $T'<T$, where $T\le1$. If $v_n$ is
  bounded on $(0,T)$ and the limit $B^*=\lim_{t\to T}B(t)$ satisfies
  \eqref{eq:co-order}, then $B_n$ extends to a path on $[0,T'']$
  for some $T<T''\le1$ if $T<1$, and to $[0,1]$ if $T=1$.
\end{enumerate}
\end{lemma}

\begin{proof}
\ref{it:co-motion} Differentiate $\Phi_j(t,B(t))=0$ using
Lemma~\ref{lem:co-derivative} with $\tau=t$ and with $j$ in place of $n$. All
$\Phi_i$ vanish. Moreover $v_j(0)=l_j(0)$.

\ref{it:co-start} Since $-\partial_yD_n(C(y))=Q_{0n}(C(y))$ and $D_n(C(L_n))=0$,
an integration by parts gives
$\int_0^{L_n}D_n(C(y))\,\dd y=\int_0^{L_n}y\,Q_{0n}(C(y))\,\dd y$. Put
$B_n=\Lambda_n+t\lambda$ and substitute $y=tx$. For small $t>0$, with the given
functions $l_1,\dots,l_{n-1}$ and $l_n=\lambda$, we obtain
\[
  \frac{\Phi_n(t,B)}{t^2}=G(t,\lambda):=\int_0^{\lambda}x\,Q_{0n}\bigl(C^t(x)\bigr)\,\dd x-P_n(B),
  \qquad C^t_j(x)=\Lambda_j+t\,\max\{l_j(t)-x,0\}.
\]
For $(t,\lambda)$ near $(0,s_n)$ the sequences $C^t(x)$ are close to $\Lambda$, so
they have strictly increasing positive increments, and $l_{n-1}(t)<\lambda$.
Splitting the integral at $l_1(t)<\dots<l_{n-1}(t)$ gives a real analytic
extension of $G$ across $t=0$ near $(0,s_n)$. By Corollary~\ref{cor:variation}\ref{it:var-dil},
$G(0,\lambda)=Q_{0n}(\Lambda)\bigl(\tfrac12\lambda^2-\Lambda_n\bigr)$, which vanishes at
$\lambda=s_n$ with derivative $s_nQ_{0n}(\Lambda)>0$. The implicit function
theorem gives an analytic function $l_n$ near $0$ with $l_n(0)=s_n$ and
$G(t,l_n(t))=0$. For small $t>0$ the conditions \eqref{eq:co-order} hold for
$j=n$ since $b_n-b_{n-1}=\alpha_n-\alpha_{n-1}+O(t)$ and $b_n-\alpha_n=t\,(l_n-l_{n-1})$ with
$l_n(0)-l_{n-1}(0)=s_n-s_{n-1}>0$.

\ref{it:co-cont} The function
$(t,B_n)\mapsto\Phi_n(t,B_1(t),\dots,B_{n-1}(t),B_n)$ is analytic near
$(T,B_n^*)$, vanishes there by continuity, and has
$\partial\Phi_n/\partial B_n=D_n(B^*)>0$ by Lemma~\ref{lem:co-derivative}. The
implicit function theorem gives an analytic solution near $t=T$ which
coincides with $B_n$ for $t<T$ and satisfies \eqref{eq:co-order} near $T$.
\end{proof}
\subsection{The equation for the velocity}\label{sec:vel}

Consider a path of length $n\ge2$ on $[0,T]$ (Definition~\ref{def:path}). At a time
$t\in(0,T]$ all bodies are evaluated at $B=B(t)$, and we write
\begin{equation}\label{eq:vel-notation}
  v=v_n,\qquad Z_i=2B_i,\qquad
  \omega_i=\frac{M_i\,P_i(B)}{P_n(B)}>0\quad(1\le i<n),\qquad M_i=\binom ni Q_{in}(B).
\end{equation}
The weights $\omega_i$ are positive because the increments of $B$ increase
strictly. They are not known explicitly, but they satisfy two linear
identities.

\begin{lemma}[Two identities]\label{lem:vel-identities}
For $0<t\le T$,
\begin{align}
  \sum_{i=1}^{n-1}\omega_i\,(Z_n-Z_i)&=2(n-1),\label{eq:vel-dil}\\
  \sum_{i=1}^{n-1}\omega_i\,(n-i)&=\frac{v}{v+2t}-\frac{2n}{Z_n}
   +\sum_{i=1}^{n-1}\omega_i\Bigl(i-\frac{nZ_i}{Z_n}\Bigr)\frac{2t\,(v-v_i)}{(v+2t)\,v_i},\label{eq:vel-trans}
\end{align}
and $i-nZ_i/Z_n\ge0$ for every $i$.
\end{lemma}

\begin{proof}
Put $r_i=D_i(B)/P_i(B)$. By \eqref{eq:co-motion}, $r_i=2t/v_i$. Dividing
the identities of Corollary~\ref{cor:variation}\ref{it:var-dil},\ref{it:var-trans}
(for the list of increments of $B$) by $P_n$ gives \eqref{eq:vel-dil} and
\[
  1+n\,r_n=\frac{B_n\,Q_{0n}}{P_n}+\sum_i\omega_i(B_n-B_i)\,r_i,\qquad
  1=\frac{n\,Q_{0n}}{P_n}+\sum_i\omega_i\,(n-i)(1+r_i).
\]
By \eqref{eq:vel-dil}, the first of these is
$1+r_n=B_nQ_{0n}/P_n+\sum_i\omega_i(B_n-B_i)(r_i-r_n)$. Eliminating
$Q_{0n}/P_n$ from the two and writing $1+r_i=(1+r_n)+(r_i-r_n)$ we get
\[
  (1+r_n)\sum_i\omega_i\,(n-i)=1-\frac n{B_n}(1+r_n)
   +\sum_i\omega_i\,(r_i-r_n)\Bigl(i-\frac{nB_i}{B_n}\Bigr).
\]
Division by $1+r_n=(v+2t)/v$ gives \eqref{eq:vel-trans}, since
$r_i-r_n=2t(v-v_i)/(v\,v_i)$. Finally $B_i/i\le B_n/n$ because the
increments of $B$ increase.
\end{proof}

Differentiating the relation $v_nD_n=2tP_n$ of \eqref{eq:co-motion} once
more gives an equation for $v_n'$, in which the smaller rows enter through
$v_i$, $Z_i$ and positive weights.

\begin{lemma}[The velocity equation]\label{lem:vel-ode}
For $0<t\le T$,
\begin{equation}\label{eq:vel-ode}
  t\,v'=v-\frac{v^2\,(v+2t)}{Z_n}+\frac{2t\,v^2}{Z_n}\,\Psi,\qquad
  \Psi=\frac12\sum_{i=1}^{n-1}\omega_i\,(v-v_i)\Bigl(\frac{Z_n}{v}-\frac{Z_i}{v_i}\Bigr),
\end{equation}
and
\begin{equation}\label{eq:vel-Psi}
  n-1+\Psi=\sum_{i=1}^{n-1}\omega_i\Bigl[Z_n\Bigl(1-\frac{v_i}{2v}\Bigr)-\frac{Z_i\,v}{2v_i}\Bigr].
\end{equation}
All quantities extend continuously to $t=0$, where
$\Psi(0)=\tfrac12\sum_i\omega_i(0)(s_n-s_i)^2$ and
\begin{equation}\label{eq:vel-zero}
  v_n'(0)=\tfrac23\,\Psi(0).
\end{equation}
\end{lemma}

\begin{proof}
By \eqref{eq:var} and \eqref{eq:var-D} along the path,
$r_n'=(D_n'-r_nP_n')/P_n=v\,Q_{0n}/P_n+\sum_i\omega_i(v-v_i)(r_i-r_n)$.
Inserting the expression for $Q_{0n}/P_n$ from the preceding proof,
\[
  r_n'=\frac v{B_n}(1+r_n)+\sum_i\omega_i\,(r_i-r_n)\Bigl(\frac{v\,B_i}{B_n}-v_i\Bigr)
      =\frac v{B_n}\bigl(1+r_n-r_n\Psi\bigr),
\]
because $r_i-r_n=r_n(v-v_i)/v_i$ and
$(vB_i/B_n-v_i)/v_i=-(v/B_n)(B_n/v-B_i/v_i)$. Now substitute $r_n=2t/v$,
$r_n'=2/v-2tv'/v^2$ and multiply by $v^2/2$. This is \eqref{eq:vel-ode}.
Subtracting \eqref{eq:vel-dil}, divided by two, from the right-hand side of
\eqref{eq:vel-Psi} leaves $\Psi$. At $t=0$ we have $B=\Lambda$, $v_i=s_i$ and
$Z_i=s_i^2$, which gives $\Psi(0)$. Both sides of \eqref{eq:vel-ode} are
analytic and vanish at $t=0$. Comparing their derivatives there, with
$Z_n'(0)=2s_n$, gives $v'(0)=-2v'(0)+2\Psi(0)$.
\end{proof}
\subsection{The interval for the velocities and the proof of the strict corner theorem}\label{sec:ind}

\subsubsection{The interval}
For $t>0$ the velocity of row $j$ will stay below $s_j+t\,d_j$, and below this bound
we allow a loss of $t\beta(t)$, hence of $J(t)$ in $Z_j=2B_j$, where
\begin{equation}\label{eq:ind-beta}
  \beta(t)=\frac{9-t}{10-6t},\qquad J(t)=2\int_0^tx\,\beta(x)\,\dd x .
\end{equation}
The choice of this fraction is explained at the end of Section~\ref{sec:lower}.
Here we need that $\beta$ increases from $9/10$ to $2$, because
$\beta'(t)=11/(5-3t)^2$, and that
\begin{equation}\label{eq:ind-gamma}
  \gamma:=\int_0^1\bigl(1-t\beta(t)\bigr)\,\dd t=1-\frac{J(1)}2>0.27 .
\end{equation}
Indeed, with $1+t^2$ in place of $\beta$ the integral is $\tfrac14$, and
\[
 1+t^2-\beta(t)=\frac{(1-t)(1-4t+6t^2)}{10-6t}
 \ge \frac{6t}{25}\,(1-t)(1-4t+6t^2),
\]
because $6t\,(10-6t)\le25$ and $1-4t+6t^2>0$. The integral of
$t^2(1-t)(1-4t+6t^2)$ over $[0,1]$ is $\tfrac1{12}$, so multiplying by $t$
and integrating adds more than $\tfrac6{25}\cdot\tfrac1{12}=\tfrac1{50}$ to
$\tfrac14$.

For a row $j$ of a path we measure the velocity from the upper end of its
interval. For $0<t\le T$,
\begin{equation}\label{eq:ind-delta}
  v_j(t)=s_j+t\,\bigl(d_j-\delta_j(t)\bigr),\qquad J_j(t)=2\int_0^tx\,\delta_j(x)\,\dd x .
\end{equation}
The function $\delta_j$ is analytic on $[0,T]$, with
$\delta_j(0)=d_j-v_j'(0)$. Since $Z_j=2B_j=s_j^2+2\int_0^tv_j$, integration
gives
\begin{equation}\label{eq:ind-Z}
  Z_j(t)=s_j^2+2t\,s_j+t^2d_j-J_j(t).
\end{equation}
Row one has $v_1=\sqrt2$, hence $\delta_1=d_1=\sqrt2-1$.

\begin{definition}\label{def:complete}
For $k\le n$, a path of length $k$ on $[0,1]$ is \emph{complete} if
$0<\delta_j(t)<\beta(t)$ for $0\le t\le1$ and $1\le j\le k$, and
$B_j(1)=\Lambda_{j+1}-1$ for every $j\le k$ with $j<n$. We say that \emph{rows
$1,\dots,k$ are complete} when such a path exists and has been fixed.
\end{definition}

The proof of Theorem~\ref{thm:corner} rests on two propositions. The first
concerns the calibrated list alone (Appendix~\ref{sec:charges} and Section~\ref{sec:trial}). The
second is the heart of the matter (Sections~\ref{sec:rows}--\ref{sec:upper}).

\begin{proposition}[Two bounds for calibrated lists]\label{prop:ordinary}
Let $1=\alpha_1<\dots<\alpha_n$ be calibrated. Then
\begin{enumerate}
\item\label{it:ord-slicing} $\alpha_{j+1}\ge1+s_j$, and hence
  $s_{j+1}^2\ge(s_j+1)^2+1$ and $d_{j+1}>d_j$, for $1\le j<n$. 
\item\label{it:ord-trial} $2\Lambda_j\le j^2+j\sqrt j$ for $1\le j\le n$, with
  equality exactly for $j=1,2$. Consequently $d_j<\tfrac12\sqrt j$ for all
  $j\le n$, and $d_j<\tfrac12\sqrt j-\tfrac1{10}$ for $4\le j\le n$.
  Where defined, $d_1=\sqrt2-1$, $0.613<d_2<0.614$ and $d_3<0.78$.
\end{enumerate}
\end{proposition}

\begin{proposition}[Contacts]\label{prop:velocity}
Let $n\ge2$, let rows $1,\dots,n-1$ be complete, and let $B_n$ extend them
to a path of length $n$ on $[0,T]$. Then
\begin{enumerate}
\item\label{it:vel-zero} $0<\delta_n(0)<\beta(0)$, that is,
  $d_n-\beta(0)<v_n'(0)<d_n$. 
\item\label{it:vel-contact} if $0<t\le T$ and $0\le\delta_n\le\beta$ on
  $[0,t]$, then
  \[
    v_n'(t)<d_n\ \mathrm{if}\,\delta_n(t)=0,\qquad
    v_n'(t)>d_n-\beta(t)-t\,\beta'(t)\ \mathrm{if}\,\delta_n(t)=\beta(t).
  \]
\end{enumerate}
\end{proposition}

At $t=0$ the two \emph{walls} $s_n+t(d_n-\beta(t))$ and
$s_n+t\,d_n$ meet at the point $s_n=v_n(0)$, and the initial slope of $v_n$
lies strictly between their slopes, so that $v_n$ enters the open interval
between the walls. Wherever $v_n$ touches a wall later, having stayed
between the walls until then, its derivative is strictly on the inner side
of the slope of that wall.

\subsubsection{Proof of \texorpdfstring{Theorem~\ref{thm:corner}}{the strict corner theorem}}
We prove $(\mathrm S_n)$ by induction on $n$, where $(\mathrm S_n)$ is the assertion that
\emph{for every calibrated list $1=\alpha_1<\dots<\alpha_n$ there is a complete path
of length $n$, and for every such path the number $\alpha_{n+1}:=b_n(1)$ makes
$(\alpha_1,\dots,\alpha_{n+1})$ calibrated with $\alpha_{n+1}-\alpha_n>\gamma$.} Given $(\mathrm S_n)$, the remaining assertions of
Theorem~\ref{thm:corner} follow from Corollary~\ref{cor:variation}\ref{it:var-last}. In
particular $\alpha_{n+1}$ does not depend on the path.

For $n=1$ the path is $B_1=1+\sqrt2\,t$, with
$0<\delta_1=\sqrt2-1<\beta$, and $b_1(1)=1+\sqrt2$ is the calibrated
continuation of $(1)$ by Example~\ref{ex:small}. Moreover $\sqrt2>\gamma$.

Let $n\ge2$ and assume $(\mathrm S_{n-1})$. Applied to the prefix
$(\alpha_1,\dots,\alpha_{n-1})$ it gives complete rows $1,\dots,n-1$ and a calibrated
continuation $b_{n-1}(1)>\alpha_{n-1}$ of this prefix. By
Corollary~\ref{cor:variation}\ref{it:var-last} the continuation is unique, so
$b_{n-1}(1)=\alpha_n$ and $B_{n-1}(1)=\Lambda_n-1$. Thus rows $1,\dots,n-1$ are
complete for the list $(\alpha_1,\dots,\alpha_n)$. By
Lemma~\ref{lem:co-path}\ref{it:co-start} there is a row $B_n$ extending them to a
path of length $n$ on some interval $[0,T']$, and by
Proposition~\ref{prop:velocity}\ref{it:vel-zero} and continuity we may assume
$0<\delta_n<\beta$ on $[0,T']$. Let $T^*$ be the supremum of all
$T'\in(0,1]$ such that $B_n$ extends to a path of length $n$ on $[0,T']$
with $0<\delta_n<\beta$ on $[0,T']$. These extensions agree on their
overlaps by uniqueness of analytic continuation, so they define a single
row on $[0,T^*)$.

\step{Order.} Let $0<t<T^*$. For $2\le j\le n$,
\[
  b_j'=v_j-v_{j-1}=(s_j-s_{j-1})+t\,(d_j-d_{j-1})-t\,(\delta_j-\delta_{j-1})>1-t\,\beta(t),
\]
by Proposition~\ref{prop:ordinary}\ref{it:ord-slicing} and $\delta_j<\beta$,
$\delta_{j-1}>0$. Also $b_1'=\sqrt2>1-t\beta(t)$. Since $1-t\beta(t)$
decreases, its mean over $[0,t]$ is at least its mean $\gamma$ over $[0,1]$.
Hence $b_j(t)-\alpha_j>\gamma t$. To compare adjacent entries, use the
endpoint of the preceding row, $b_{j-1}(1)=\alpha_j=b_j(0)$. This gives
\begin{equation}\label{eq:ind-gap}
  b_j(t)-b_{j-1}(t)=\int_0^tb_j'(x)\,\dd x+\int_t^1b_{j-1}'(x)\,\dd x>\gamma
  \qquad(2\le j\le n).
\end{equation}
Thus the conditions \eqref{eq:co-order} hold on $(0,T^*)$ with margins that
do not degenerate.

\step{Continuation.} On $(0,T^*)$ the velocity $v_n$ lies between the two
walls, so it is bounded and $B_n(t)$ has a limit as $t\to T^*$. By the
previous step the limit satisfies \eqref{eq:co-order}. By
Lemma~\ref{lem:co-path}\ref{it:co-cont} the row extends analytically beyond
$T^*$ (to $[0,1]$ if $T^*=1$), and $0\le\delta_n(T^*)\le\beta(T^*)$ by
continuity. If $\delta_n(T^*)=0$, then the function
$t\,\delta_n(t)=s_n+t\,d_n-v_n(t)$ is positive on $(0,T^*)$ and vanishes at
$T^*$, so its derivative there is at most zero, giving $v_n'(T^*)\ge d_n$. This
contradicts Proposition~\ref{prop:velocity}\ref{it:vel-contact}. In the same way
$\delta_n(T^*)=\beta(T^*)$ would give
$v_n'(T^*)\le d_n-\beta(T^*)-T^*\beta'(T^*)$, again a contradiction. Hence
$0<\delta_n(T^*)<\beta(T^*)$. If $T^*<1$, these inequalities persist beyond
$T^*$, contradicting the choice of $T^*$. Therefore $T^*=1$, and rows
$1,\dots,n$ are complete.

\step{The end point.} By Lemma~\ref{lem:co-endpoint} with $i=n$,
$0=\Phi_n(1,B(1))=D_{n+1}(\alpha_1,\dots,\alpha_n,b_n(1))$, and
$b_n(1)-\alpha_n=\int_0^1b_n'(x)\,\dd x>\gamma$, because
$b_n'(x)>1-x\beta(x)$ on $(0,1)$ by the first step. These two steps use
only that the path is complete. This proves $(\mathrm S_n)$. \qed
\subsection{The arithmetic trial}\label{sec:trial}

We prove Proposition~\ref{prop:ordinary}\ref{it:ord-trial}. By
Corollary~\ref{cor:simplex}, any compact downset of positive volume in
the unit simplex gives an upper bound on $\Lambda_n$ through its ratio of
projection sum to volume. We use an arithmetic progression of entries.
Deleting its first entry leaves another progression, which allows us
to compare the two volumes in the ratio.

Fix a calibrated list of length $n\ge3$ and put $r=\sqrt n$.
Take $0<\sigma<r/6$ and keep $b=n+\sigma$ fixed as the dimension
varies. We choose the shift $\sigma$ below to turn a comparison of
consecutive volumes into a square. The notation in this section is local.

For $u\ge0$ let $T_k(u)$ be the volume of the body of the list with entries
$j-1/2+u$, $1\le j\le k$, with $T_0(u)=1$. Put $g_k=T_k(b-k)/k!$ for
$0\le k\le n$. These numbers are positive.
The trial body is the one with $k=n$ and $u=\sigma$. It has volume
$n!g_n$ and total $n^2/2+n\sigma$. Each projection drops the first entry,
raising the shift by one, so the projection sum is
$nT_{n-1}(\sigma+1)=n!g_{n-1}$. Scaled by
$\lambda=2\Lambda_n/(n^2+2n\sigma)$, the trial body is a compact downset in the
simplex of radius $\Lambda_n$, with volume $\lambda^nn!g_n$ and projection sum
$\lambda^{n-1}n!g_{n-1}$. So
Corollary~\ref{cor:ch-consequences}\ref{it:ch-simplex} gives
$\lambda g_n\le g_{n-1}$, that is,
\begin{equation}\label{eq:tr-test}
 2\Lambda_n\le (n^2+2n\sigma)g_{n-1}/g_n .
\end{equation}

\step{A recurrence from the faces.}
Introduce the formal power series $T(u)=\sum_{k\ge0}T_k(u)z^k/k!$ and $U=\sum_{k\ge1}kQ_k z^k/k!$,
where $Q_k$ is the face volume of $k$ consecutive entries.
It is independent of the shift, which translates the face.
The heights $j(k-j)/2$ in \eqref{eq:cone-Q} give
$U-\sum_{k\ge1}Q_kz^k/k!=U^2/2$. Applying $z\,\dd/\dd z$, which turns
the sum into $U$, gives $zU'=U/(1-U)$.
For the list of length $k$ with shift $u$, translation in
Corollary~\ref{cor:variation}\ref{it:var-trans} reads
$kT_{k-1}(u+1)=\sum_{i<k}\binom ki(k-i)Q_{k-i}T_i(u)$, that is,
$UT(u)=zT(u+1)$. Hence $U^jT(u)=z^jT(u+j)$, and $u=b-k$ gives
$[z^k]U^jT(b-k)=g_{k-j}$ for $0\le j\le k\le n$.
Here $[z^k]$ denotes coefficient extraction. In particular
$zU'=U+U^2+\dots$ turns the corresponding coefficient of
$zU'T(b-k)$ into the sum of all previous $g_j$.
The largest $m$ terms of the length-$k$ list with shift $b-k$ sum to
$bm-m^2/2$. Hence \eqref{eq:cone-V}, with
$\sum_{m\ge1}m^2Q_mz^m/m!=zU'$, gives for $1\le k\le n$
\[
 k g_k=[z^k](bU-zU'/2)T(b-k)=b g_{k-1}-H_{k-1}/2,
 \qquad H_i=\sum_{j=0}^i g_j .
\]
Put $Y_k=k g_k/H_{k-1}-(n-k)$ for $1\le k\le n$, so that
$Y_1=\sigma+1/2$ and $kH_k/H_{k-1}=n+Y_k$. Dividing the recurrence for
$g_{k+1}$ by $H_k$ and using $g_k/H_k=1-k/(n+Y_k)$ gives the update for
$1\le k<n$, and the recurrence for $g_n$ gives
\[
 Y_{k+1}=F_k(Y_k),\qquad F_k(y)=\sigma+\tfrac12+\frac{k(y-\sigma)}{n+y},
 \qquad \frac{g_{n-1}}{g_n}=\frac nb\left(1+\frac1{2Y_n}\right).
\]
The update also holds for $k=0$, with any $Y_0$, since $F_0$ is the
constant $\sigma+1/2$.

\step{Choosing the shift.}
Write $c=n+2\sigma$ and, for $j\ge0$,
\[
 \chi_j=(r-2\sigma)j-2\sigma(r+1),\qquad
 \pi_j=2c+\chi_j,\qquad \ell_j=rc/\pi_j .
\]
Since $r>2\sigma$ and $(r-1)\sigma<n$, we have
$\pi_j\ge \pi_0=2n-2(r-1)\sigma>0$. The right side
of \eqref{eq:tr-test} is $nc\,(n/b)(1+1/(2Y_n))$. It decreases with $Y_n$
and equals $n^2+nr$ for $Y_n=\ell_0$, because $2rc+\pi_0=2(r+1)b$. So
$2\Lambda_n<n^2+nr$ will follow from $Y_n>\ell_0$. The numbers $\ell_j$ extend this
threshold to $j$ remaining steps, with a denominator affine in $j$ whose
slope makes the last step exact.
For $0\le k<n$ set $j=n-k-1$. Direct multiplication gives
\[
 \pi_j(rc+n\pi_{j+1})[F_k(\ell_{j+1})-\ell_j]
 =j \chi_j\bigl[\sigma \chi_j+3n\sigma+4\sigma^2-nr/2\bigr].
\]
Indeed, with $w=r-2\sigma$ we have $\pi_{j+1}=\pi_j+w$ and $c+rw=\pi_0$, and
the left side is
$(c/2+\sigma j)\pi_j\pi_{j+1}+rc(\sigma-\tfrac12-j)\pi_j-nc\pi_0$. This
vanishes for $j=0$, and subtracting its value there leaves
$j[\sigma \pi_j^2-(n\sigma+4\sigma^2+nr/2)\pi_j+ncw]$, which is the right
side because $\pi_j=\chi_j+2c$.
Choose $\sigma$ as the positive root of $3n\sigma+4\sigma^2=nr/2$, which
lies below $r/6$. This turns the right side into $j\sigma \chi_j^2$.
Both factors on the left are positive, so $F_k(\ell_{j+1})\ge \ell_j$.
The first comparison is strict since
$\chi_{n-1}=r(r+1)(r-1-2\sigma)>0$ for $r\ge\sqrt3$.

Thus $Y_1=F_0(\ell_n)>\ell_{n-1}$.
Each later map is strictly increasing on $[0,\infty)$ since
$F_k'(y)=kb/(n+y)^2$. Thus $Y_k>\ell_{n-k}$ for $1\le k\le n$.
Substitution in \eqref{eq:tr-test} gives
\begin{equation}\label{eq:tr-main}
 2\Lambda_n<nc\frac nb\left(1+\frac1{2\ell_0}\right)=n^2+n\sqrt n .
\end{equation}
For $n=1,2$ equality holds by Example~\ref{ex:small}, giving
$d_1=\sqrt2-1$ and $0.613<d_2<0.614$. Hence $d_n<r/2$ in all cases,
and $d_3<0.78$ since $9+3\sqrt3<14.2<3.78^2$. For $n\ge4$ we get $d_n<r/2-1/10$ since
$(n+r/2-1/10)^2-n^2-nr=(5r(r-2)+1)/100>0$.
Apply this to each prefix. \qed
\subsection{What the complete rows give}\label{sec:rows}

It remains to prove Proposition~\ref{prop:velocity}. The velocity
equation involves the earlier rows through a weighted sum. Although
we do not know the individual weights, we know two identities they
satisfy. We first use the endpoints of the earlier rows to control
their positions. We then give a common test for contact with either
wall. At the lower wall we bound the sum directly. At the upper wall
we combine the identities with a common multiplier to obtain a
separate inequality for each earlier row.

Let $n\ge2$ and fix a calibrated list through $n$ with complete rows
through $n-1$ as in Definition~\ref{def:complete}. We use
Proposition~\ref{prop:ordinary} throughout.
When testing a contact, assume that $B_n$ extends these rows to a
path on $[0,T]$ as in Proposition~\ref{prop:velocity}. Write $s=s_n$, $d=d_n$, $g_j=d_{j+1}-d_j$, $\hat J_i=J_i/t^2$ and
$\hat J=J/t^2$, using continuous limits at zero. Since $\beta$ increases,
$\hat J=2\int_0^1 u\beta(tu)\,\dd u\le\min(\beta(t),J(1))$, with
$J(1)<1.5$ by \eqref{eq:ind-gamma}. On every complete row $(J-J_i)^\prime=2t(\beta-\delta_i)\ge0$, hence
\begin{equation}\label{eq:rows-J}
  0\le J(t)-J_i(t)\le J(1)-J_i(1).
\end{equation}

\begin{lemma}[Gaps]\label{lem:rows-gaps}
For $1\le j<n$,
\begin{align}
 s_{j+1}^2&=(s_j+1)^2+1+d_j-J_j(1),\qquad 0<J_j(1)\le d_j,\label{eq:rows-s}\\
 g_j&=\frac{1+d_j-J_j(1)}{2s_j+2+g_j}
 =\frac{1+d_{j+1}-J_j(1)}{2s_{j+1}+1-g_j},\label{eq:rows-g}\\
 0<g_j&\le\min\left(\frac{1+d_j}{2s_j+2},\frac14\right).\label{eq:rows-gbounds}
\end{align}
\end{lemma}
\begin{proof}
Insert $Z_j(1)=s_{j+1}^2-2$ in \eqref{eq:ind-Z} and use
Proposition~\ref{prop:ordinary}\ref{it:ord-slicing}. Since $s_{j+1}=s_j+1+g_j$,
factoring the difference of squares gives \eqref{eq:rows-g}, and its first
form gives $g_j\le(1+d_j)/(2s_j+2)$. This is at most $1/4$ when
$d_j\le j-1$, which holds for $j\ge2$ since $d_j<\sqrt j/2$. Finally
$g_1=d_2-d_1<0.614-0.414$.
\end{proof}

\begin{lemma}\label{lem:rows-dlow}
Where defined, $d_2>0.613$, $d_3>0.748$, $d_4>0.85$, $d_5>0.93$, $d_6>1$.
\end{lemma}
\begin{proof}
Starting from $s_2>2.613$, apply $s_{j+1}^2\ge(s_j+1)^2+1$ four times,
rounding down at each step. We use $3.613^2+1>14.05>3.748^2$,
$4.748^2+1>23.54>4.85^2$, $5.85^2+1>35.22>5.93^2$ and $6.93^2+1>49.02>7^2$.
\end{proof}

\begin{lemma}[The first five velocities]\label{lem:rows-five}
On any path of length $j\le5$ with $\delta_i\ge0$ for $i<j$, we have
$v_j\ge s_j$ throughout, hence $\delta_j\le d_j$ and $J_j(t)\le d_jt^2$.
\end{lemma}
\begin{proof}
Induct from $v_1=s_1$. For $j\ge2$, \eqref{eq:vel-zero} gives
$v_j'(0)>0$, the weights at zero being positive by Lemma~\ref{lem:cone}.
At a first return to $v_j=s_j$ we would have
$Z_j\ge s_j(s_j+2t)$. For $i<j$, $d_i<1$ by Proposition~\ref{prop:ordinary}, so
\[
 s_i\le v_i\le s_i+td_i<s_j,\qquad
 Z_i/v_i\le s_i+2t+t^2d_i/s_i<s_j+2t\le Z_j/v_j .
\]
This gives $\Psi>0$ and $v_j'>0$ by \eqref{eq:vel-ode}, a contradiction.
\end{proof}
For $n=2,3$ this settles the lower wall since
$\delta_n\le d_n<0.78<\beta(0)\le\beta(t)$ on $[0,T]$, so
$\delta_n(0)<\beta(0)$ and $\delta_n$ never reaches $\beta$.

\subsubsection{A common test}\label{sec:both}
Use $b=1$ at the lower wall and $b=0$ at the upper wall.
For $t>0$ suppose $0\le\delta_n\le\beta$ on $[0,t]$ with
$\delta_n(t)=b\beta(t)$. At zero we use the identities by continuity, without any bound on
$\delta_n$. Write $v=s+t(d-b\beta)$, $Z=s^2+2st+t^2d-bJ$, $u_i=v_i/v$ and
\begin{equation}\label{eq:both-Theta}
 \Theta=1+\frac{v^3-Z(s+bt^2\beta')}{2t v^2},\qquad
 \mathcal A_i=Z-Z_i+(v-v_i)\Bigl(\frac Zv-\frac{Z_i}{v_i}\Bigr)
 =2Z-Zu_i-\frac{Z_i}{u_i}.
\end{equation}
Here $v$ is the velocity at contact, while $Z$ is the position obtained
by following the corresponding wall from zero. In general $Z_n$ need
not equal $Z$. Write $Z=\Zl$ on the lower wall and $Z=\Zu$ on the
upper wall. At zero both velocities equal $s$ and both positions
equal $s^2$. We interpret $\Theta$ by continuity there. By
\eqref{eq:vel-ode} and \eqref{eq:vel-Psi},
\begin{align*}
 t Z_n(v_n'-d+b\beta+bt\beta')
 &=2t v^2(\Psi-\Theta)+(Z_n-Z)(s+bt^2\beta'),\\
 2(n-1+\Psi)&=\sum_i\omega_i\mathcal A_i+(Z_n-Z)\sum_i\omega_i(2-u_i).
\end{align*}
Since $0\le J_n(t)\le J(t)$, we have $\Zl\le Z_n\le\Zu$, and
$s+bt^2\beta'>0$. So for $t>0$ it suffices to show $\Psi>\Theta$
at the lower wall and $\Psi<\Theta$ at the upper wall. If all $u_i<2$
(as shown in Sections~\ref{sec:lower} and~\ref{sec:upper}), they follow from
\begin{equation}\label{eq:both}
 \sum_i\omega_i\mathcal A_i>2(n-1+\Theta)\quad(b=1),\qquad
 \sum_i\omega_i\mathcal A_i<2(n-1+\Theta)\quad(b=0).
\end{equation}
At $t=0$, where $v_n=s$ and $Z_n=s^2$ whatever $\delta_n(0)$ is, the same
comparisons give Proposition~\ref{prop:velocity}\ref{it:vel-zero}, because
$v_n'(0)=\tfrac23\Psi(0)$ by \eqref{eq:vel-zero} and
$\Theta(0)=\tfrac32(d-b\beta(0))$.
\subsection{The lower wall}\label{sec:lower}

Take $b=1$ in Section~\ref{sec:both}, with its hypotheses, $n\ge4$ and $0\le t\le1$.
The notation of this section is local.
Write $Z=\Zl$, $\varphi=d-\beta$, $\eta=t\beta$, so $v=s+t\varphi$, and
$\ell=v/(v+2t)-2n/Z$. As $d\ge d_4>0.85$ (Lemma~\ref{lem:rows-dlow}),
$d<\sqrt n/2\le n/4$ (Proposition~\ref{prop:ordinary}), $\beta\le2$ and
$\hat J\le1.5$,
\[
 v>3s/4>3,\quad v+2t\ge s,\quad s(s+t)\le Z\le1.5s^2,\qquad
 \ell\in(0,1).
\]
Indeed $v\ge s-1.15t$ and $s>4.85$. $t(2s-1.5)\le Z-s^2\le2s+d$ with
$2s+d\le11s/5\le s^2/2$, and $v/(v+2t)\ge1-2/s>2/s\ge2n/Z$.
We shall prove
\begin{equation}\label{eq:lo-sum}
 \sum_i\omega_i\mathcal A_i\ge L\ell-\eta^2,\qquad
 L=2(s+t+sp)-\frac{t^2}4,\qquad p=\frac{d-1/2}{2s+1}.
\end{equation}

\subsubsection{The cost of an earlier velocity}
Fix $i<n$ and put $k=n-i$ and $\Delta=d-d_i$.

\step{Bounds for the gap.}
We have $k/(2s+1)\le\Delta\le k/4$. By \eqref{eq:rows-g} and
$J_j(1)\le d_j<d_{j+1}$, $g_j>1/(2s_{j+1}+1)\ge1/(2s+1)$ for
$i\le j<n$, and $g_j\le1/4$ by \eqref{eq:rows-gbounds}.
By \eqref{eq:rows-gbounds},
$(1+d_j)/\sqrt j$ decreases, as
$1+1/(2s_j+2)<1+1/(j+\sqrt{j(j+1)})=\sqrt{(j+1)/j}$.
Thus $1+d_i\ge(1+d)\sqrt{i/n}$, and $d<\sqrt n/2$ gives
\[
 2\Delta\le(2+\sqrt n)(1-\sqrt{i/n})
 =(2-\sqrt i)(1-\sqrt{i/n})+k/\sqrt n\le1+\sqrt k .
\]
The last step holds since $(2-\sqrt i)(1-\sqrt{i/n})\le1$ and $k\le n$.
Hence $\Delta^2-\Delta\le(k-1)/4$, since $\Delta^2-\Delta$ is convex,
vanishes at $\Delta=0$ and equals $(k-1)/4$ at $\Delta=(1+\sqrt k)/2$.
The bound that cancels the integral in $\mathcal A_i$ is
\begin{equation}\label{eq:lo-cancel}
 2(s+t)\Delta-(J-J_i)\ge2skp .
\end{equation}
To prove it, put $e_j=d-d_j-(n-j)p$ for $i\le j\le n$.
For $j<n$,
\[
 (2s_{j+1}+1)e_j
 =2s_{j+1}e_{j+1}+[2(s-s_{j+1})-(n-j-1)]p+g_j^2+1.5-J_j(1)
 \ge2s_{j+1}e_{j+1}+J-J_j .
\]
For the equality use $e_j=e_{j+1}+g_j-p$,
$(2s_{j+1}+1)g_j=1+d_{j+1}-J_j(1)+g_j^2$ from \eqref{eq:rows-g}, and
$(2s+1)p=d-0.5$. The inequality holds by $p>0$, $s-s_{j+1}\ge n-j-1$,
$J(1)<1.5$ and \eqref{eq:rows-J}. Descending from $e_n=0$ gives
$e_{j+1}\ge0$ and hence
$(2s_{j+1}+1)e_j\ge J-J_j\ge0$. As $s_{i+1}\le s$, also
$(2s+1)e_i\ge J-J_i$. Multiply
by $2(s+t)/(2s+1)$ and insert $e_i=\Delta-kp$. The left side of
\eqref{eq:lo-cancel} exceeds the right side by at least
$[2tk(d-0.5)-(1-2t)(J-J_i)]/(2s+1)$. This is nonnegative, since
$2tk(d-0.5)\ge t/2\ge1.5t^2(1-2t)$ and $0\le J-J_i\le J\le1.5t^2$.

\step{The expansion.}
Write $w=v_i$, $\delta=\delta_i$, $\eta_0=\beta-\delta$, $q=\eta_0-\Delta$,
$\tau=(v-w)/k$ and $\varepsilon=(w-v)_+$. Since
$v-w=k+(1+t)\Delta-t\eta_0>k-\eta$, we
have $\varepsilon\le(\eta-1)_+\le\eta^2/4$. In particular $w\le v+1<2v$, as
Section~\ref{sec:both} requires. Put
\[
 \rho=(\varphi-1)^2+d-1-\hat J,\quad
 \rho_i=(d_i-\delta-1)^2+d_i-1-\hat J_i,\quad
 R_i=\frac{q^2-\Delta}k+\tau\left(\frac{\rho_i}w-\frac\rho v\right).
\]
Then, by \eqref{eq:lo-cancel},
\begin{equation}\label{eq:lo-A}
 \mathcal A_i=2(s+t)(k+\Delta)-(J-J_i)-kt^2R_i
 \ge k[2(s+t+sp)-t^2R_i] .
\end{equation}
Indeed $Z/v=s+t(2-\varphi)+t^2\rho/v$,
and similarly for $Z_i/w$ with $d_i-\delta=\varphi+q$ in place of
$\varphi$, so
$Z/v-Z_i/w=k+\Delta+tq+t^2(\rho/v-\rho_i/w)$, while $v-w=k+\Delta-tq$
and $Z-Z_i=2(s+t)(k+\Delta)-(k+\Delta)^2+t^2\Delta-(J-J_i)$. The squares
$(k+\Delta)^2$ cancel.

\step{A uniform error bound.}
We claim $R_i\le\beta^2+1/4+6\varepsilon/v$.
First $\rho\ge-1/4$ by $\rho=\varphi(\varphi-1)+\beta-\hat J$,
and $\rho_i/w\le1/4+\delta^2/6$. Indeed $\rho_1=0$. For $2\le i\le5$,
Lemma~\ref{lem:rows-five} gives $w\ge s_i$ and $0\le d_i-\delta\le d_i<2$, so
$\rho_i\le d_i$ and $\rho_i/w\le d_i/s_i<1/4$ since $d_i<i/3$
(Proposition~\ref{prop:ordinary}). For
$i\ge6$, $d_i>1$ and
$t\delta\le2t\le1+t$ give $w=i+(1+t)d_i-t\delta>i$, and
$\rho_i=d_i^2+\delta^2-d_i-2\delta(d_i-1)-\hat J_i<i/4+\delta^2$.

If $\varepsilon>0$, then $k=1$ (as $k-\eta<v-w<0$ and $\eta\le2$) and
$q>0$ (as $v-w=k+\Delta-tq$), so
$\rho-\rho_i=2q(1-\varphi)-q^2+\Delta-(\hat J-\hat J_i)
\le(1-\varphi)_+^2+\Delta<5$ by $\hat J\ge\hat J_i$, $1-\varphi<2.15$ and
$\Delta\le1/4$.
Thus $\rho-v\rho_i/w=\rho-\rho_i+\varepsilon\rho_i/w<6$, as
$\varepsilon\le1$ and $\rho_i/w<1$. Then $\tau=-\varepsilon$ and
$\tau(\rho_i/w-\rho/v)<6\varepsilon/v$. If $\varepsilon=0$, then
$0\le\tau\le1+2\Delta/k\le3/2$ and
$\tau(\rho_i/w-\rho/v)\le\tau(1/4+\delta^2/6)+\tau/(4v)$, where
$\tau/(4v)\le(k+2\Delta)/(4vk)<9\Delta/(10k)$ by $k\le(2s+1)\Delta$ and
$2s+3<3.6v$. Using $\tau\le1+2\Delta/k$ on $1/4$, $\tau\le3/2$ on
$\delta^2/6$ and $q^2=\eta_0^2-2\eta_0\Delta+\Delta^2$ (for $\varepsilon>0$ the
left side below is less than $q^2-\Delta$), in both cases
\[
 R_i-\frac{6\varepsilon}v
 \le \frac14+\frac{\delta^2}4
  +\frac{\eta_0^2+(2/5-2\eta_0)\Delta+\Delta^2}k
 \le \frac14+\beta^2 .
\]
The middle expression is convex in $\delta\in[0,\beta]$, where
$\eta_0=\beta-\delta$. At $\delta=0$ the fraction is at most
$\beta^2/k+(k-1)/(4k)\le\beta^2$, by $\Delta^2-\Delta\le(k-1)/4$ and
$\beta\ge7/10$. At $\delta=\beta$ it is at most
$(k-1)/(4k)+7/20<3/5\le3\beta^2/4$, by $\Delta^2-\Delta\le(k-1)/4$,
$\Delta\le k/4$ and $\beta^2\ge0.81$.

\subsubsection{Translation and the comparison with \texorpdfstring{$\Theta$}{Theta}}
Set $K=L-(1+3t/v)\eta^2$, so
$0<K<3(v+2t)$. Indeed
$(1+3t/v)\eta^2<8<2s-1/4\le L$ and $L<2s+2t+d\le3s$. We claim
\begin{equation}\label{eq:lo-K}
 \sum_i\omega_i\mathcal A_i\ge K\ell\ge L\ell-\eta^2.
\end{equation}
The second inequality holds since
$v(1/\ell-1)=2t+2n(v+2t)/(\ell Z)>2t+1\ge3t$, by $\ell<1$, $v+2t\ge s$,
$Z\le1.5s^2$ and $n\ge4s/5$. For the first, let
$2\le j\le n$. By $Z_{j-1}(1)=s_j^2-2$,
\[
 Z_j-Z_{j-1}=2+2\int_0^t v_j+2\int_t^1 v_{j-1}
 \le 2s+d+2t\le 2Z_n/n,
\]
since $v_j(x)\le s+xd$ and $v_{j-1}(x)\le s-1+xd$, as
$s_{j-1}\le s_j-1$, while
$Z_n\ge s(s+t)$ and $2s^2/n\ge2s+d$. Summing over $i<j\le n$ gives
$i-nZ_i/Z_n\le k$. Move the sum in \eqref{eq:vel-trans}
to the left. The coefficient of $\omega_i$ becomes
$k-(i-nZ_i/Z_n)\,2t(v-w)/[(v+2t)w]$, which is at most
$k(1+2t\varepsilon/[(v+2t)v])$. Use $0\le i-nZ_i/Z_n\le k$, the lower
bound from Lemma~\ref{lem:vel-identities}, and $w>v$ when $\varepsilon>0$.
Multiplied by $K$ it is at most
$k(K+6t\varepsilon/v)$. On the other hand \eqref{eq:lo-A} and our bound
for $R_i$ give $\mathcal A_i\ge k[L-\eta^2-6t^2\varepsilon/v]$. This is
no smaller, as $(6t^2+6t)\varepsilon\le3t\eta^2$. Summing with the
weights, with $Z_n\ge Z$ on the right of \eqref{eq:vel-trans},
proves \eqref{eq:lo-K}, hence \eqref{eq:lo-sum}.

\step{The scalar terms.}
As $L=2s+2t+d-1/2-p-t^2/4$, we have
$L-2(v+2t)=(1-2t)d+2t(\beta-1)-1/2-p-t^2/4\le(1-2t)(d-1/2)+3/4$ by
$\beta\le2$ and $t-t^2/4\le3/4$, and
$2Z-nL-s(d+2t)=d^2+2td+n(1/2+p+t^2/4)+2t^2(d-\hat J)\ge2t^2(2d-\hat J)\ge0$.
Since $L\ell=L-2tL/(v+2t)-2nL/Z$, we bound, using
$2t(1-2t)\le1/4$,
\[
 \frac{2tL}{v+2t}\le4t+\frac{d+6t}{4s},\qquad
 \frac{2nL}{Z}\le4-\frac{4(d+2t)}{3s}.
\]
With $p<d/(2s)$, \eqref{eq:lo-sum} yields
$\sum_i\omega_i\mathcal A_i-2(n-1)>3d-2t-5/2-t^2/4-\eta^2+7(d+2t)/(12s)$.
Write $\zeta=t\beta'$. By \eqref{eq:both-Theta},
$Z=v(s+t(2-\varphi))+t^2\rho$ and
$v^2-(s+t(2-\varphi))(s+t\zeta)=tv(3\varphi-\zeta-2)-2t^2(\varphi-1)(\varphi-\zeta)$,
we get
$2\Theta=3\varphi-\zeta-2t(\varphi-1)(\varphi-\zeta)/v-t\rho(s+t\zeta)/v^2$.
Inserting $\rho=\varphi(\varphi-1)+\beta-\hat J$ and $2v-t\varphi=v+s$, and
dropping $-t(\beta-\hat J)(s+t\zeta)/v^2\le0$ gives
\[
 2\Theta\le 3\varphi-\zeta-\frac{t(\varphi-1)}{v^2}
 [(2v+s)\varphi-(v+s)\zeta]\le 3\varphi-\zeta+\frac{3t}{4s}.
\]
For $\varphi\le0$ the subtracted product is nonnegative. Otherwise $v\ge s$
and $0\le\xi=(v+s)\zeta/(2v+s)\le\tfrac23\cdot\tfrac{11}4<2$,
so $(\varphi-1)(\varphi-\xi)\ge-1/4$, while $(2v+s)s\le3v^2$.
Since $7(d+2t)-9t=7d+5t>0$, it remains to show
$3\beta+t\beta'-2t-5/2-t^2/4-\eta^2\ge0$.

\step{Choosing the width.}
With $\beta(1)=2$, this requires
$\beta(0)\ge5/6$ and $\beta'(1)\ge11/4$. The error bound used
$\beta(0)^2\ge4/5$. Interpolating from
$0.9$ to $2$ by $2-1.1(1-t)/(1-ct)$, the end slope $1.1/(1-c)$ is $11/4$
for $c=3/5$, which gives \eqref{eq:ind-beta}. On the whole interval
\[
 (10-6t)^2\bigl(3\beta+t\beta'-2t-\tfrac52-\tfrac{t^2}4-\eta^2\bigr)
 =2(1-t)(10-14t+17t^2+5t^3)\ge0.
\]
Both are $20-48t+62t^2-24t^3-10t^4$. $14^2<4\cdot10\cdot17$.
So \eqref{eq:both} holds at the lower wall.
\subsection{The upper wall}\label{sec:upper}

Take $b=0$ in Section~\ref{sec:both}. Thus $v=s+td$, $Z=\Zu=s^2+2st+t^2d$ and
\begin{equation}\label{eq:up-notation}
 \Theta=\Tu:=\frac32d-\frac{td(d-1)(\frac32s+td)}{v^2}.
\end{equation}
The notation of this section is local.
At any $t$, including zero, \eqref{eq:vel-Psi}, AM--GM and \eqref{eq:vel-dil} give
\[
 n-1+\Psi\le\sum_i\omega_i(Z_n-\sqrt{Z_nZ_i})
 \le (n-1)\frac{2\sqrt Z}{\sqrt Z+\sqrt2},
\]
since $Z_n-\sqrt{Z_nZ_i}=(Z_n-Z_i)/(1+\sqrt{Z_i/Z_n})$,
$Z_i=2B_i(t)\ge s_i^2\ge2$ and $Z_n\le Z$. For $n=2,3$ we have
$d<0.8$, hence
$Z\le s^2+2s+d<49/2$ and the last fraction is below $14/9$.
Thus $\Psi<5(n-1)/9<3d/2\le\Tu$, by Lemma~\ref{lem:rows-dlow} and $d<1$,
which suffices by Section~\ref{sec:both}.

\subsubsection{A test for each cut}
Let $n\ge4$. For $i<n$, called a cut, let $k=n-i$ and $u=u_i=v_i/v$.
We have $0<u<1$ since $v_i>0$ by \eqref{eq:co-motion} and
$v-v_i=k+(1+t)(d-d_i)+t\delta_i>0$, as $d>d_i$ and $\delta_i>0$. Put $\ell=v/(v+2t)-2n/Z$ and
\[
 T_i=k-\Bigl(i-\frac{nZ_i}Z\Bigr)\frac{2t(1-u)}{(v+2t)u}.
\]
Then $\sum_i\omega_iT_i\le\ell$. Indeed, move the sum in
\eqref{eq:vel-trans}, where $v_n=v$, to the left and replace $Z_n$ by
$Z\ge Z_n$. This lowers the coefficient of each $\omega_i$, as $u<1$,
and raises the right side. Also $\sum_i\omega_i(Z-Z_i)\ge2(n-1)$ by
\eqref{eq:vel-dil}. Hence \eqref{eq:both} holds for $b=0$ if some
numbers $F>0$ and $\theta\ge0$, the same for all $i$, satisfy
\begin{align}
 2FT_i&>\mathcal A_i+\theta(Z-Z_i)\qquad (i<n),\label{eq:up-cut}\\
 \Xi:=(1+\theta)(n-1)+\Tu-F\ell&>0.\label{eq:up-scalar}
\end{align}
Summing \eqref{eq:up-cut} with the weights gives
$\sum_i\omega_i\mathcal A_i<2F\ell-2\theta(n-1)<2(n-1+\Tu)$.

\subsubsection{Comparing the positions}\label{sec:up-sections}
Write $x=i/n$, $\bx=1-x$ and $G_i=(Z_i-x^2Z)/(i\bx)$. The natural
centre for $u$ is $x$, since $u\mathcal A_i=2Zu\bx-Z(u-x)^2-i\bx G_i$.
We bound the excess $G_i$ from below. Write
$U=2t+t^2$,
$h_j=d_j/j$, $c_j=d_j-1+2d_j h_j$, $h=h_n$, $c=c_n$ and $R=2t+Uh$.

\begin{lemma}\label{lem:up-sections}
Let $n\ge4$ and $0\le t\le1$. For every $i<n$ we have
\[
 G_i\ge R+cx+\frac{W_i}i,\qquad
 W_i=\begin{cases}1/4+t(1-3h)&i=1,2,\\U/6&i\ge3.\end{cases}
\]
\end{lemma}
\begin{proof}
Fix $i$ and put $q=J_i(t)$ and $E_n=i\bx(G_i-R-cx-W_i/i)$. By
\eqref{eq:ind-Z} and $xs=i+ih$,\[
 E_n=(i+d_i)^2-(i+ih)^2+U(d_i-ih)-q-i\bx\,cx-\bx W_i .
\]
For $i=1,2$ let $\chi=ih$. By Lemma~\ref{lem:rows-five}, $q\le t^2d_i$.
Since $cx=\chi-x+2d^2x/n\le\chi-x/2$ by $d<\sqrt n/2$, and $t^2\le t$,
\[
 E_n\ge(2i+d_i+\chi)(d_i-\chi)-i\bx(\chi-x/2)+(2d_i-3\chi)t-\bx W_i .
\]
With $h=\chi/i$ in $W_i$, the derivatives of the right side with
respect to $d_i$ and $\chi$ are respectively
\[
 2i+2d_i+2t>0,\qquad -2i-2\chi-i\bx-3t(1-\bx/i)<0.
\]
We may therefore lower $d_i$ to $(i+1)/5$ and raise $\chi$ to
$i/8+2x/5$. Indeed $d_1>0.41$ and $d_2>0.61$, while
Proposition~\ref{prop:ordinary}\ref{it:ord-trial} gives
\[
 \chi=xd<\frac{\sqrt{ix}}2-\frac{x}{10}\le\frac i8+\frac{2x}5 .
\]
The last inequality follows from $(\sqrt i-2\sqrt x)^2\ge0$. The result is
$0.569375-0.675x-0.26x^2+(0.425-1.2x)t-\bx[1/4+t(5/8-6x/5)]$ for $i=1$
and $1.1975-1.1x-0.36x^2+(0.45-1.2x)t-\bx[1/4+t(5/8-3x/5)]$ for $i=2$.
It is affine in $t$ and concave in $x$ (the coefficients of $x^2$ are
$-0.26-1.2t$ and $-0.36-0.6t$), and $x\le i/4$. Its values at
$(t,x)=(0,0),(0,i/4),(1,0),(1,i/4)$ are
$0.319,0.196,0.119,0.078$ for $i=1$ and $0.947,0.432,0.772,0.12$ for
$i=2$, rounded down.

For $i\ge3$ let the last index vary. For $i\le j\le n$ put
\[
 E_j=(i+d_i)^2-i^2\bigl[(1+h_j)^2+(j-i)c_j/j^2\bigr]
       +U\bigl[d_i-ih_j-(1-i/j)/6\bigr]-q .
\]
For $j=n$ this is the quantity above, and $E_i=-q$. We show that
$E_{j+1}\ge E_j$ for $i\le j<n$ and that $E_{i+1}\ge0$, so that
$E_n\ge E_{i+1}\ge0$. For $i\le j<n$
put $y=d_j$, $z=h_j$, $g=g_j$, $I=J_j(1)$ and
$H=y+(j-i)[(2+1/j)c_j-(1+y)/2]$. Then
\begin{align*}
 \frac{j(j+1)^2}{i^2}(E_{j+1}-E_j)
 &=H+\frac{c_j}2+jI+(j+1-i)\Bigl(\frac{1+y}2-j(c_{j+1}-c_j)\Bigr)\\
 &\quad+\frac{Uj}i\Bigl((j+1)(z-g)-\frac{j+1}{6j}\Bigr).
\end{align*}
Indeed \eqref{eq:rows-s} and $(j+1)s_j=j(s_j+1)+y$ give
$j(j+1)^2[(1+h_j)^2-(1+h_{j+1})^2]=2y+yz+jc_j+jI$, the terms with $c$
contribute $(j+1-2i-i/j)c_j-j(j+1-i)(c_{j+1}-c_j)$, and
$2y+yz=y+(1+y)/2+c_j/2$. In the last term $h_j-h_{j+1}=(z-g)/(j+1)$.

We first show that $c_j>0$, $c_j+2z\ge5/9$ and $H\ge0$. As $H$ is affine
in $i$ and equals $y$ at $i=j$, it suffices to take $i=3$. There $H$,
like $c_j$ and $z$, increases with $y$. For $3\le j\le5$ substitute the
lower bounds of Lemma~\ref{lem:rows-dlow}. This gives $c_j>0.12$,
$c_j+2z>0.61$ and $H>0.21$. For $j\ge6$ we have
$y\ge y_0:=1+(j-6)/(j+12)$. This holds at $j=6$ and for
$y>2$. Otherwise $d_m\le y\le2$ for $m\le j$, so
$g_{m-1}\ge1/(2s_m)\ge1/(2m+4)$, from
$s_m^2-(s_{m-1}+1)^2\ge1$
(Proposition~\ref{prop:ordinary}\ref{it:ord-slicing}) and
$s_{m-1}+1\le s_m\le m+2$. Sum from $7$
to $j$ and use $d_6>1$ and the harmonic mean:
$y>1+(j-6)/(j+11)\ge y_0$. Now $y^2\ge2y-1$ and $4y_0-2=6j/(j+12)$ give
$c_j\ge y-1+(4y-2)/j\ge y-y_0+j/(j+12)$. Hence $c_j>0$ and
$c_j+2z\ge j/(j+12)+2y_0/j>(j+4)/(j+12)\ge5/9$. At $i=3$, as $H$
increases with $y$, put $y=y_0$, where $c_j\ge j/(j+12)$. By
$15^2<4\cdot60$,
\[
 H\ge y_0+(j-3)\Bigl[\frac{2j+1}{j+12}-\frac{1+y_0}2\Bigr]
 =\frac{j^2-15j+60}{2(j+12)}>0 .
\]

The two large parentheses are at least $I/2$ and $5I/12$. By
\eqref{eq:rows-g}, $g(2j+2+2y+g)=1+y-I$. Cauchy's inequality
$(y+g)^2/(j+1)\le y^2/j+g^2$ gives $c_{j+1}-c_j\le g(1+2g)$, and
$2jg(1+2g)\le g(2j+2+2y+g)$ since $2jg<1+y$ by \eqref{eq:rows-gbounds}.
This is the first bound. For the second,
$2(j+1+y)(z-g)=c_j+2z+I+g^2$ likewise, and $y\le(j+1)/5$ by
the trial bound, as $d_3<0.78$ and
$\sqrt j/2\le(j+1)/5$ for $j\ge4$. Thus
$(j+1)(z-g)\ge\tfrac5{12}(c_j+2z+I)\ge(j+1)/(6j)+\tfrac5{12}I$, by
$c_j+2z\ge5/9\ge2(j+1)/(5j)$. As $c_j>0$ and $j+1-i\ge1$,
\[
 \frac{j(j+1)^2}{i^2}(E_{j+1}-E_j)
 \ge H+\Bigl(j+\frac12+\frac{5Uj}{12i}\Bigr)I\ge0 .
\]
At $j=i$ we have $H=y=d_i$ and $q\le I\le y$, as $J_i$ increases and
by \eqref{eq:rows-s}. Moreover
$U\ge3t^2\ge2q/y$ holds for $i\le5$ by $q\le t^2d_i$ (Lemma~\ref{lem:rows-five}),
and for $i\ge6$ by $q\le J(t)\le1.5t^2$, from \eqref{eq:rows-J}, and
$y\ge d_6>1$. Since $E_i=-q$ and
$(i+1)^2/i=i+2+1/i$, the step $j=i$ gives
\[
 \frac{(i+1)^2}iE_{i+1}\ge y-\Bigl(\frac32+\frac1i\Bigr)q+\frac{5Uq}{12}
 \ge(y-q)\Bigl(1-\frac{5q}{6y}\Bigr)\ge0 ;
\]
the middle difference is $q[(1/3-1/i)+\tfrac5{12}(U-2q/y)]\ge0$.
\end{proof}

\subsubsection{Choosing a common multiplier}\label{sec:up-mult}
For the last row put $r=1/n$, $\kappa=d^2/n$, $a=1+h$,
\[
 \vn=v/n=a+ht,\qquad S=Z/n^2=a^2+rR,\qquad \sigma=rc=h+2h^2-r .
\]
Thus $R=t(a+\vn)$. By Proposition~\ref{prop:ordinary}\ref{it:ord-trial},
$(n+d)^2<n^2+n\sqrt n$, that is, $h(2+h)<\sqrt r\le1/2$. So
$1-4h-2h^2>0$, in particular $h<1/4$ and $a^2<3/2$. Moreover
$r>4h^2a$ by $(2+h)^2>4a$, and $\kappa=h^2/r<1/(4a)$. Also $c>0$ for
$n\ge6$ since $d>1$, and for $n=4,5$ since $2d^2/n>0.36,0.34$ while
$1-d<0.15,0.07$ (Lemma~\ref{lem:rows-dlow}). Hence $0<\sigma<h$, as
$2\kappa<1$.

\begingroup
\addtolength{\abovedisplayskip}{-0.5pt}
\addtolength{\belowdisplayskip}{-0.5pt}
\step{Centring the square.}
The identity for $u\mathcal A_i$ in Section~\ref{sec:up-sections}
suggests completing a square in $u$ about $x$. The leading term
$F=nS$ puts its centre near $x$. We adjust $F$ and $\theta$ to
cancel the slope $c$ in Lemma~\ref{lem:up-sections}. For a number
$\mu\ge0$ still to be chosen, put
\[
 F=(n+L_*+\mu)S,\qquad \theta=2rL_*,\qquad
 L_*=c/2+L,\qquad L=\frac{2tF}{(v+2t)S}=\frac{t(2+\sigma+2r\mu)}\vn .
\]
The last form solves the equation for $L$, which is linear.
Put $\varepsilon_i=\mu-(cx/2)(1-G_i/(nS))$. Completing the square in $u$
gives
\begin{equation}\label{eq:up-C}
\begin{aligned}
 \frac u{i\bx}\bigl[2FT_i-\mathcal A_i-\theta(Z-Z_i)\bigr]
 ={}&\frac Z{i\bx}(u-x+r\bx\varepsilon_i)^2\\
 &+(1+2rL+\sigma x)G_i+(2\mu-2L-cx)S
 -\frac{\bx}i S\varepsilon_i^2 .
\end{aligned}
\end{equation}
Indeed, with $\Gamma_i=2tF(i-nZ_i/Z)/(v+2t)$ and
$N_i=Fk+\Gamma_i-\theta(Z-Z_i)/2$, the bracket times $u$ is
$Zu^2-2u(Z-N_i)+Z_i-2\Gamma_i
=Z(u-1+N_i/Z)^2+\{Z[2Fk-(1+\theta)(Z-Z_i)]-N_i^2\}/Z$.
Here $k=n\bx$, $2tF/(v+2t)=LS$ and $Z-Z_i=\bx[n^2S(1+x)-iG_i]$, as
$Z_i=x^2Z+i\bx G_i$. This gives $\Gamma_i=Lx\bx(nS-G_i)$ and
$N_i=nS\bx(n+\varepsilon_i)$, so $1-N_i/Z=x-r\bx\varepsilon_i$.
Moreover $2Fk-(1+\theta)(Z-Z_i)=\bx[n^2S\bx+2nS(\mu-L_*x)+(n+2L_*)xG_i]$
and $N_i^2/Z=S\bx^2(n+\varepsilon_i)^2$. The terms $n^2S\bx^2$
cancel, leaving
$\bx[2nS(\mu-L_*x-\bx\varepsilon_i)+(n+2L_*)xG_i-S\bx\varepsilon_i^2]$, and
$2nS(\mu-L_*x-\bx\varepsilon_i)=x[nS(2\mu-2L-cx)-c\bx G_i]$. Divide by
$i\bx$, using $x/i=r$ and $r(n+2L_*-c\bx)=1+2rL+\sigma x$.
So \eqref{eq:up-cut} holds if the last three terms of \eqref{eq:up-C}
have a positive sum.
Substituting $R+cx$ for $G_i$ outside $\varepsilon_i^2$ gives
$\sigma cx^2$ and
the affine part $X+xc(2rL-2h-h^2)$ with intercept $X:=R+2S\mu-2a^2L$,
by $S-rR=a^2$.
By Lemma~\ref{lem:up-sections}, whose bound enters with the positive factor
$1+2rL+\sigma x$, this sum is at least
\begin{equation}\label{eq:up-low}
 X-xc(2h+h^2-2rL)+(1+2rL)\frac{W_i}i-\frac{\bx}i S\varepsilon_i^2 ;
\end{equation}
we dropped $\sigma cx^2>0$ and $\sigma xW_i/i\ge0$.

\step{Fixing the intercept.}
Set $X=1/2-2ht$. This covers the loss from the slope while leaving
room in \eqref{eq:up-scalar}. Inserting $L$ gives the linear equation
$2D_*\mu=X-R+2a^2t(2+\sigma)/\vn$ for $\mu$, by
$\vn^2+a\vn-2a^2=ht(2a+\vn)$, and its right side is $2af$ by
$a^2=a\vn-aht$, where
\[
 D_*=a^2+\frac{rht^2(2a+\vn)}\vn,\qquad
 f=\frac1{4a}+t\Bigl[1+\sigma-\frac ha
   -ht\Bigl(\frac{2+\sigma}\vn+\frac1{2a}\Bigr)\Bigr].
\]
So $\mu=af/D_*$. We need $t/2<\mu$ and $a\mu<V:=\tfrac12+(\tfrac34-2h)t$.
In particular $\mu>0$, so $L\ge2t/\vn\ge0$ and $L_*,F,\theta>0$.

The first bound holds at zero, where $\mu=1/(4a^2)$. For $t>0$ it reads
$af/t>D_*/2$. Here $f/t$ decreases and
$D_*=a^2+rh(t^2+2at^2/\vn)$ increases with $t$, as $t/\vn$ increases, so
check $t=1$. There $(1+2h)af=\tfrac54+h+h^2+5h^3+2h^4-ra^2$, so
$(1+2h)(af-D_*/2)=\tfrac34-h-\tfrac32h^2+4h^3+2h^4-\tfrac r2(1+2h)(2+3h)$,
which is smallest at $r=1/4$, where it equals
\[
 \tfrac18\bigl\{4(1-4h-2h^2)+h(1-10h+32h^2+16h^3)\bigr\}>0 ,
\]
as $10^2<4\cdot32$.
For the second bound, $a\mu\le f$ since $D_*\ge a^2$ and
$f=\mu D_*/a>0$. Now $\sigma<h-2h^2<h/a-h^2$ by $r>4h^2$, and
$(2+\sigma)/\vn+1/(2a)\ge2/(1+2h)+1/(2a)>2-h$, the last difference
times $2a(1+2h)$ being $1-4h-2h^2+4h^3$. So the bracket in $f$ is at most
$1-h^2-ht(2-h)\le1-2ht$, and
\[
 V-f\ge V-\tfrac1{4a}-t+2ht^2=\tfrac h{4a}-(1-t)(2ht-\tfrac14)>0,
\]
since $(1-t)(2ht-\tfrac14)\le h(1-t)(2t-1)\le h/8<h/(4a)$, by $h<1/4$
and $a<2$.

\step{The scalar bound.}
As $F\ell=(n+c/2+\mu)S-2(1+rL_*+r\mu)$, adding $X/2$ to $\Xi$ cancels
$S\mu$, giving
\[
 X/2+\Xi=A_*-(1+\sigma)R/2+(2-a^2)L+2r\mu-tC/\vn,
\]
where $A_*=a^2/2-\kappa(a^2+h/2)$ and $C=(\kappa-h)(1+a/(2\vn))$.
Here $\Xi=n+1+2L_*+2r\mu+\Tu-(n+c/2+\mu)S$. Use $\Tu=\tfrac32d-tC/\vn$,
$(n+c/2)S=(n+c/2)a^2+(1+\sigma/2)R$ and
$n+1+c+\tfrac32d-(n+c/2)a^2=A_*$, by $na^2=n+2d+\kappa$,
$c=d-1+2\kappa$ and $dh=\kappa$.
By $\kappa<1/(4a)$ we have $A_*>A_\circ:=1/4+5h/8+h^2/2$ (at
$\kappa=1/(4a)$ the difference is $h^2/(8a)$). Also
$C<C_\circ:=3/8-7h/4$. Indeed
$\kappa-h<1/(4a)-h<1/4-6h/5$ by $h<1/4$, and the factor $1+a/(2\vn)$
lies in $[4/3,3/2]$ as $a\le\vn\le3a/2$. Taking the factor $4/3$ if
$\kappa<h$ and $3/2$ otherwise,
$C<\max(1/3-8h/5,\,3/8-9h/5)\le C_\circ$, as $h<5/18$.
For our $\mu$ the left side is $X/2+\Xi$ with $X=1/2-2ht$, and the
right side increases with $\mu$, also through $L$, as $a^2<2$. Thus
$\mu>t/2$ gives
\[
 \vn\Xi>\mathcal B(t):=
 \vn[A_\circ-X/2-(1+\sigma)R/2]+t[(2-a^2)(2+\sigma+rt)+r\vn-C_\circ].
\]
Here $\mathcal B(0)=a(5h/8+h^2/2)>0$ and
$\mathcal B''=-3h\vn(1+\sigma)+2h^2+2r(1-h-h^2)<0$ (use $\vn'=h$,
$R'=2\vn$, $X'=-2h$). Its three terms are at
most $-3ha$, $2h^2$ and $2(h+2h^2)(1-h-h^2)$, by $\sigma>0$ and
$\vn\ge a$, with sum $-h(1-h+6h^2+4h^3)$. At $t=1$ we have $\vn=1+2h$,
$a+\vn=2+3h$ and $\sigma+r=h+2h^2$. The first bracket is
$-1-\tfrac78h-3h^2-3h^3+\tfrac r2(2+3h)$ and
$(2-a^2)(2+\sigma+r)=2-3h-2h^2-5h^3-2h^4$, so
$8\mathcal B(1)=5-33h-54h^2-112h^3-64h^4+4(1+2h)(4+3h)r$. Lowering $r$ to
$4ah^2$ shows that $8\mathcal B(1)$ exceeds
$5-33h+10h^2+128h^3+208h^4+96h^5$. With $\zeta=1/h-4>0$ this is
\[
 h^5\bigl[5\zeta^5+67\zeta^4+282\zeta^3+8(35\zeta^2-42\zeta+36)\bigr]>0,
\]
since $42^2<4\cdot35\cdot36$. Thus $\mathcal B>0$ on $[0,1]$
by concavity. This proves \eqref{eq:up-scalar}.

\step{Controlling the square.}
The affine part is at least $\bx X$. Indeed
$ch=\kappa(1+2h)-h<a/4-h=(1-3h)/4$ by $4a\kappa<1$ and $1+2h<a^2$, and
$2rL\ge4rt/\vn\ge9h^2t$ by $r>4h^2a$ and $16a\ge9\vn$, so
$c(2h+h^2-2rL)\le ch(2+h-9ht)\le(1-3h)(2+h-9ht)/4\le X$,
as $2+h-9ht\ge2-8h>0$, by checking $t=0,1$ in the last step.
Also $S/a^2\le1+2r<1/(1-2h)$, by $R\le2ta^2$ and
$r<h+2h^2\le h/(1-2h)$, and $S/a^2\le1+2rL$ by
$R\le2t\vn\le4ta^2/\vn\le2La^2$, as $\vn\le a+h<\sqrt2\,a$.
Hence \eqref{eq:up-low} is at least
$\bx X+(1+2rL)W_i/i-\bx S\varepsilon_i^2/i$. Multiplied by
$ia^2/(\bx S)$, this exceeds
$i(1-2h)X+W_i/\bx-a^2\varepsilon_i^2$, as $X\ge1/2-2h>0$ and $W_i\ge0$.
Now $W_i\ge t^2/2$, for $i\le2$ by $1-3h>1/4$ and $1+t\ge2t^2$, for
$i\ge3$ by $U\ge3t^2$, and $1/\bx\ge1+x>1+4ih^2$ by $x=ir$. So $W_i/\bx\ge W_i+2ih^2t^2$, and
\[
 (1-2h)X+2h^2t^2=P+2h(1-t)[1-(3+t)h]\ge
 P:=\tfrac12-3h+6h^2=\tfrac18+6(\tfrac14-h)^2 .
\]
Thus the product exceeds $iP+W_i-a^2\varepsilon_i^2$. Now
$0\le G_i\le nS$, the lower bound by Lemma~\ref{lem:up-sections}, the upper
bound by $Z_i\le xZ_n\le xZ$ (Lemma~\ref{lem:vel-identities}, since the increments
of the path increase), so $-cx/2\le\varepsilon_i\le\mu$. We check both
ends. First,
$a^2(cx/2)^2\le i a^2\sigma c/4<i/8\le iP$,
using $(cx)^2=i\sigma cx$, $x<1$, $\sigma c<hc<1/4$ and $a^2<2$.
Second, $a^2\mu^2<V^2$, so it suffices that $iP+W_i\ge V^2$.
As $P>0$ and $W_i$ depends only on whether $i\le2$, we may take $i=1$
and $i=3$, lowering $U$ to its tangent $3t-1/4$ at $t=1/2$ for $i=3$. Both differences are then concave in $t$. At zero
they are $P$ and $3P-7/24\ge1/12$, at one $2h^2-h+3/16$ and
$14h^2-4h+19/48$, which are positive as $1<4\cdot2\cdot\tfrac3{16}$ and
$4^2<4\cdot14\cdot\tfrac{19}{48}$.
This proves \eqref{eq:up-cut} for every cut and hence
\eqref{eq:both} at the upper wall. Together with the lower-wall
estimate and the small cases this proves Proposition~\ref{prop:velocity}.
The continuation argument in Section~\ref{sec:ind} now gives
Theorem~\ref{thm:corner}, completing the proof of Theorem~\ref{prices}.
\qed

\endgroup
\clearpage
\section*{References}
\addcontentsline{toc}{section}{References}
\begingroup
\small\linespread{1.055}\selectfont
\raggedright

\entry{arm}Armstrong, M. (1999).
\href{https://doi.org/10.1111/1467-937X.00082}{Price discrimination by a
many-product firm}. \emph{Review of Economic Studies} 66, 151--168.

\entry{bilw}Babaioff, M., N. Immorlica, B. Lucier and S. M. Weinberg (2020).
\href{https://doi.org/10.1145/3398745}{A simple and approximately optimal
mechanism for an additive buyer}. \emph{Journal of the ACM} 67, article 24.

\entry{bnr}Babaioff, M., N. Nisan and A. Rubinstein (2018).
\href{https://doi.org/10.1145/3219166.3219188}{Optimal deterministic
mechanisms for an additive buyer}. \emph{Proceedings of the 19th ACM
Conference on Economics and Computation}, 429.

\entry{bb}Bakos, Y. and E. Brynjolfsson (1999).
\href{https://doi.org/10.1287/mnsc.45.12.1613}{Bundling information goods:
Pricing, profits, and efficiency}. \emph{Management Science} 45, 1613--1630.

\entry{bm24}Bikhchandani, S. and D. Mishra (2024).
\href{https://doi.org/10.1016/j.jet.2024.105923}{Rank-preserving
multidimensional mechanisms: An equivalence between identical-object
and heterogeneous-object models}.
\emph{Journal of Economic Theory} 222, 105923.

\entry{cz}Che, Y.-K. and W. Zhong (2025).
\href{https://doi.org/10.1093/restud/rdae107}{Robustly optimal mechanisms
for selling multiple goods}. \emph{Review of Economic Studies} 92, 2923--2951.

\entry{cr}Chen, Y. and M. H. Riordan (2013).
\href{https://doi.org/10.1111/j.1468-2354.2012.00725.x}{Profitability of
product bundling}. \emph{International Economic Review} 54, 35--57.

\entry{ddt13}Daskalakis, C., A. Deckelbaum and C. Tzamos (2013).
\href{https://doi.org/10.1145/2482540.2482593}{Mechanism design via
optimal transport}. \emph{Proceedings of the 14th ACM Conference on
Electronic Commerce}, 269--286.

\entry{ddt17}Daskalakis, C., A. Deckelbaum and C. Tzamos (2017).
\href{https://doi.org/10.3982/ECTA12618}{Strong duality for a
multiple-good monopolist}. \emph{Econometrica} 85, 735--767.

\entry{deb}Deb, R. and A.-K. Roesler (2024).
\href{https://doi.org/10.1093/restud/rdad100}{Multi-dimensional screening:
Buyer-optimal learning and informational robustness}.
\emph{Review of Economic Studies} 91, 2744--2770.

\entry{fang}Fang, Y. (2026).
\href{https://doi.org/10.5281/zenodo.24549555}{Revenue optimality of the
straight-jacket auction for independent uniform goods}.
Preprint, Zenodo, version 1, 26 November.

\entry{fii}Frick, M., R. Iijima and Y. Ishii (2026).
\href{https://doi.org/10.3982/ECTA23622}{Multidimensional screening with
precise seller information}. \emph{Econometrica} 94, 35--70.

\entry{gh}Ghili, S. (2023).
\href{https://doi.org/10.1257/aeri.20220056}{A characterization for optimal
bundling of products with nonadditive values}.
\emph{American Economic Review: Insights} 5, 311--326.

\entry{g15}Giannakopoulos, Y. (2015).
\href{https://doi.org/10.1016/j.tcs.2015.03.010}{Bounding the optimal
revenue of selling multiple goods}. \emph{Theoretical Computer Science}
581, 83--96.

\entry{gk}Giannakopoulos, Y. and E. Koutsoupias (2018).
\href{https://doi.org/10.1137/16M1072218}{Duality and optimality of
auctions for uniform distributions}. \emph{SIAM Journal on Computing}
47, 121--165.

\entry{hh}Haghpanah, N. and J. Hartline (2021).
\href{https://doi.org/10.1093/restud/rdaa053}{When is pure bundling optimal?}
\emph{Review of Economic Studies} 88, 1127--1156.

\entry{hall}Hall, P. (1935).
\href{https://doi.org/10.1112/jlms/s1-10.37.26}{On representatives
of subsets}. \emph{Journal of the London Mathematical Society} 10, 26--30.

\entry{hn}Hart, S. and N. Nisan (2017).
\href{https://doi.org/10.1016/j.jet.2017.09.001}{Approximate revenue
maximization with multiple items}. \emph{Journal of Economic Theory}
172, 313--347.

\entry{jks}Joswig, M., M. Klimm and S. Spitz (2022).
\href{https://doi.org/10.1137/21M1441286}{Generalized permutahedra
and optimal auctions}. \emph{SIAM Journal on Applied Algebra and
Geometry} 6, 711--739.

\entry{kw}Kwak, C. (2026).
\href{https://doi.org/10.1093/restud/rdag073}{When is separate sales optimal?}
\emph{Review of Economic Studies}, advance article rdag073.

\entry{les}Leskel\"a, L. (2010).
\href{https://doi.org/10.1007/s10959-009-0216-8}{Stochastic relations
of random variables and processes}. \emph{Journal of Theoretical
Probability} 23, 523--546.

\entry{mv6}Manelli, A. M. and D. R. Vincent (2006).
\href{https://doi.org/10.1016/j.jet.2005.08.007}{Bundling as an
optimal selling mechanism for a multiple-good monopolist}.
\emph{Journal of Economic Theory} 127, 1--35.

\entry{mc}McAfee, R. P., J. McMillan and M. D. Whinston (1989).
\href{https://doi.org/10.2307/2937852}{Multiproduct monopoly, commodity
bundling, and correlation of values}. \emph{Quarterly Journal of Economics}
104, 371--383.

\entry{pav}Pavlov, G. (2011).
\href{https://doi.org/10.2202/1935-1704.1664}{Optimal mechanism for
selling two goods}. \emph{The B.E. Journal of Theoretical Economics}
11, article 3.

\entry{roc85}Rochet, J.-C. (1985).
\href{https://doi.org/10.1016/0304-4068(85)90015-1}{The taxation
principle and multi-time Hamilton--Jacobi equations}.
\emph{Journal of Mathematical Economics} 14, 113--128.

\entry{roc87}Rochet, J.-C. (1987).
\href{https://doi.org/10.1016/0304-4068(87)90007-3}{A necessary and
sufficient condition for rationalizability in a quasi-linear context}.
\emph{Journal of Mathematical Economics} 16, 191--200.

\entry{str}Strassen, V. (1965).
\href{https://doi.org/10.1214/aoms/1177700153}{The existence of probability
measures with given marginals}. \emph{Annals of Mathematical Statistics}
36, 423--439.

\entry{th1}Thelen, C. (2026a).
\href{https://doi.org/10.5281/zenodo.23855862}{Prefix admissibility,
bounded calibrations, and optimal size-based menus for uniform values}.
Preprint, Zenodo, version 1, 1 November.

\entry{th2}Thelen, C. (2026b).
\href{https://doi.org/10.5281/zenodo.24628245}{Optimal size-based menus
for every number of independent uniform goods}.
Preprint, Zenodo, version 2, 28 November. \href{https://doi.org/10.5281/zenodo.24715184}{Version 2.2}, 1 December.

\entry{tsn}Thirumulanathan, D., R. Sundaresan and Y. Narahari (2019).
\href{https://doi.org/10.1016/j.jmateco.2019.01.004}{Optimal mechanisms
for selling two items to a single buyer having uniformly distributed
valuations}. \emph{Journal of Mathematical Economics} 82, 1--30.

\entry{ya}Yang, F. (2025).
\href{https://doi.org/10.1257/aer.20230455}{Nested bundling}.
\emph{American Economic Review} 115, 2970--3013.\par
\endgroup
\end{document}